# The Value of Energy Cooperation in Renewable Energy Systems in Western Africa

Shitab Ishmam,[1,2] Christoph Winkler[1,2,*], Jochen Linßen[1], Detlef Stolten[2], Heidi Heinrichs[1,3]

[1]Forschungszentrum Jülich GmbH, Institute of Climate and Energy Systems – Jülich Systems Analysis (ICE-2), 52425 Jülich, Germany
[2]RWTH Aachen University, Chair for Fuel Cells, Faculty of Mechanical Engineering, 52062 Aachen, Germany
[3]University Siegen, Chair for Energy Systems Analysis, Department of Mechanical Engineering, 57076 Siegen, Germany

*Correspondence: c.winkler@fz-juelich.de

## SUMMARY

Western Africa's electricity demand could triple by 2050, and the region is widely seen as a future exporter of green hydrogen. Yet it remains unclear whether coordinated regional planning is cheaper than national planning, where cost-optimal infrastructure would be built, and who would pay for it. We co-optimize electricity and hydrogen generation, storage, and transmission for 2050 at sub-national resolution across 15 West African countries. Cross-border cooperation lowers annual system costs by about 9 billion EUR, nearly halves battery storage needs, and secures 80% of these savings at 65% of the cost-optimal cross-border transmission capacity. It does so by shifting generation and hydrogen production from coastal economies to Niger and Mali, leaving Niger to host infrastructure worth more than 20 times its historical power-investment capacity. Allocating costs along energy flows keeps every country below its stand-alone cost, showing that regional integration needs cost-sharing institutions as much as transmission lines.

## KEYWORDS

renewable energy integration, African energy transition, hydrogen economy, transnational power pools, integrated grid extension

## INTRODUCTION

The energy transition in Western Africa encapsulates the dual challenge of expanding access to reliable and affordable energy while reducing greenhouse gas emissions and environmental impacts[1]. The region, home to about 450 million people across 15 countries[2], is projected to experience rapid population and economic growth over the coming decades, driving substantial increases in residential and industrial energy demand[3,4]. Recent projections indicate that, by 2050, electricity consumption in the region could triple compared to 2020 levels[3,4], while green hydrogen demand is expected to emerge as a strategic priority for both domestic use and international export[5]. Yet the current energy system remains fragmented and underdeveloped, heavily reliant on fossil fuels[6] and constrained by limited infrastructure and insufficient cross-border electricity exchange[7,8].

Whether Western Africa can meet its growing energy demand affordably depends heavily on whether countries plan and build their electricity and hydrogen systems in isolation or in coordination with their neighbors. If regional cooperation can substantially lower the cost of meeting this demand, as it has been shown in other world regions, such as Europe[9] and Southern Africa[10], then planning national systems in isolation is not a neutral choice, it is a choice that makes the region's energy transition more expensive than it needs to be. Establishing whether this holds for Western Africa, and at what cost and to whom, is the motivation for this study. At the same time, cooperation creates interdependence: a cost-optimal regional system may rely on generation located in countries that currently face political instability, notably Mali and Niger, so its value has to be weighed against the risks of cross-border dependence.

Existing analyses of renewable energy transitions in the region fall short of answering this question. Country-level studies dominate the literature, on Nigeria[11–14], Ghana[15] and Cape Verde[16], and other individual states, and typically represent each country as a single node, unable to capture the sub-national resource heterogeneity that determines where a regionally optimal system would actually be built[17]. These studies typically abstract away key system features, such as geographic diversity in resource potential, grid congestion, and interconnection infrastructure. Moreover, the role of green hydrogen as an integral component of a renewable energy system, both as a domestic balancing tool and an export vector, remains insufficiently examined. Few existing analyses explicitly explore how varying levels of regional energy cooperation affect renewable energy deployment and overall system costs[8,18,19]. While some works incorporate interconnections between countries, most, including multi-country or power-pool-scale studies[20–23], rely on simplified representations of cross-border transmission. They typically impose fixed, exogenous interconnector capacities instead of co-optimizing them with generation, storage, and conversion infrastructure, and often ignore intra-regional disparities in resource endowments and demand profiles. Additionally, despite Africa's vast potential for solar, wind, and hydropower[24], the complementarity of these resources across borders and seasons is rarely quantified in a cost-optimized framework[19,25]. Even fewer studies assess the infrastructure implications of coupling electricity and hydrogen networks, which have so far been studied mainly for Europe[26–28], or analyze trade-offs between domestic supply self-sufficiency and regional specialization in energy exports. Finally, virtually no study examines how the costs and benefits of cooperation are distributed across participating countries, although this distribution, rather than aggregate savings, determines whether countries are willing to cooperate. As a result, no existing study shows, at sub-national resolution, where a cost-optimal Western African system would place its generation and hydrogen infrastructure, or how the costs of that infrastructure would fall across the countries expected to host it.

To close this gap, we develop a high-resolution energy system model of Western Africa within the ETHOS.FINE optimization framework[29,30], co-optimizing electricity generation, storage, transmission, and hydrogen production and export infrastructure at sub-national (GADM Level 1) spatial resolution[31] and hourly temporal resolution for a 2050 planning horizon. The model accounts for spatially and temporally resolved renewable generation potential and incorporates local land eligibility constraints informed by domestic stakeholder input. Of the seven demand configurations examined under this framework, we focus the main text on three of increasing complexity: an electricity-only scenario that isolates the cooperation mechanism in its simplest form, an intermediate scenario adding domestic hydrogen demand, and a comprehensive scenario that further adds large-scale liquefied hydrogen export. We use the latter as the reference scenario because it is the only configuration that supplies all three demand types jointly and thus serves as the benchmark for the simpler ones; the remaining four configurations are reported in the Supplementary Information. Each configuration is assessed under cross-border transmission constraints ranging from 0% (no cross-border exchange) to 100% (unconstrained regional grid integration). We assess the cost and infrastructure implications of regional cooperation, focusing on system-wide investment needs, the spatial distribution of renewable energy technologies, and the trade-offs between localized energy systems and transnational coordination. We show that cross-border cooperation substantially lowers system costs across all three configurations, but only by relocating renewable generation and hydrogen production away from the coastal economies where it would be built under national planning toward the Sahelian interior, a reallocation that, under standard cost accounting, would leave Niger financing infrastructure far beyond its means. Beyond aggregate costs, we quantify how infrastructure costs are distributed across countries and test two institutional responses: a cap on export-driven generation expansion and an energy flow-based cost compensation scheme. Our results demonstrate the critical importance of enabling electricity and hydrogen trade across borders, not only to reduce costs but also to better utilize variable renewable resources, reduce curtailment, and minimize the need for expensive storage, and we close by discussing what this cost reallocation implies for how regional cooperation should be planned and evaluated.

# RESULTS

## *80% of the cooperation benefit is realized at 65% of the cost-optimal cross-border transmission capacity*

Expanding cross-border electricity and hydrogen transmission significantly reduces overall system costs for achieving a renewable energy supply in Western Africa, but this reduction occurs in a distinctly non-linear fashion. **Figure 1** illustrates the optimized total annual system costs for investment and operation as a function of the permissible cross-border transmission volume, expressed as a percentage of the cost-optimal transmission capacity. Only cross-border interconnectors are constrained; transmission within each country remains available at every constraint level, at least at the capacity of the cost-optimal solution (see Methods). The cost benefit of cooperation ($\Delta C$) is evaluated by subtracting the total annual cost of the system at 100% transmission from the total annual cost of the system at the last feasible point. The gray hatched area indicates the boundary beyond which the system becomes infeasible. This occurs when the energy system is unable to meet the energy demand in one or more sub-national regions (GADM Level 1, the spatial resolution of the model), highlighting a critical limitation in the system's capacity to balance supply and demand under the given transmission constraints. Three important points on the curve are the last feasible point (in this case 10%), the point at which at least 80% of the cost benefit of cooperation is achieved (in this case 65%) and the optimal grid expansion point (100%).

As cross-border transmission constraints tighten, total annual system costs initially rise steadily, but rise sharply once transmission capacity falls below approximately 40% of the optimal level, as shown in **Figure 1**. This non-linear increase is primarily driven by rising investments in open-field photovoltaics and battery storage, needed to balance renewable energy supply and demand locally under highly constrained transmission. The most critical transmission constraint is around 10%, below which the Western African energy system becomes technically infeasible: at very low transmission levels, at least one country's domestic renewable resource potential, constrained by land eligibility rather than demand alone, is insufficient to meet its own demand in isolation. Notably, approximately 80% of the total cost savings achievable through regional cooperation are already realized at about 65% of the optimal transmission capacity, highlighting significant but diminishing returns beyond this threshold.

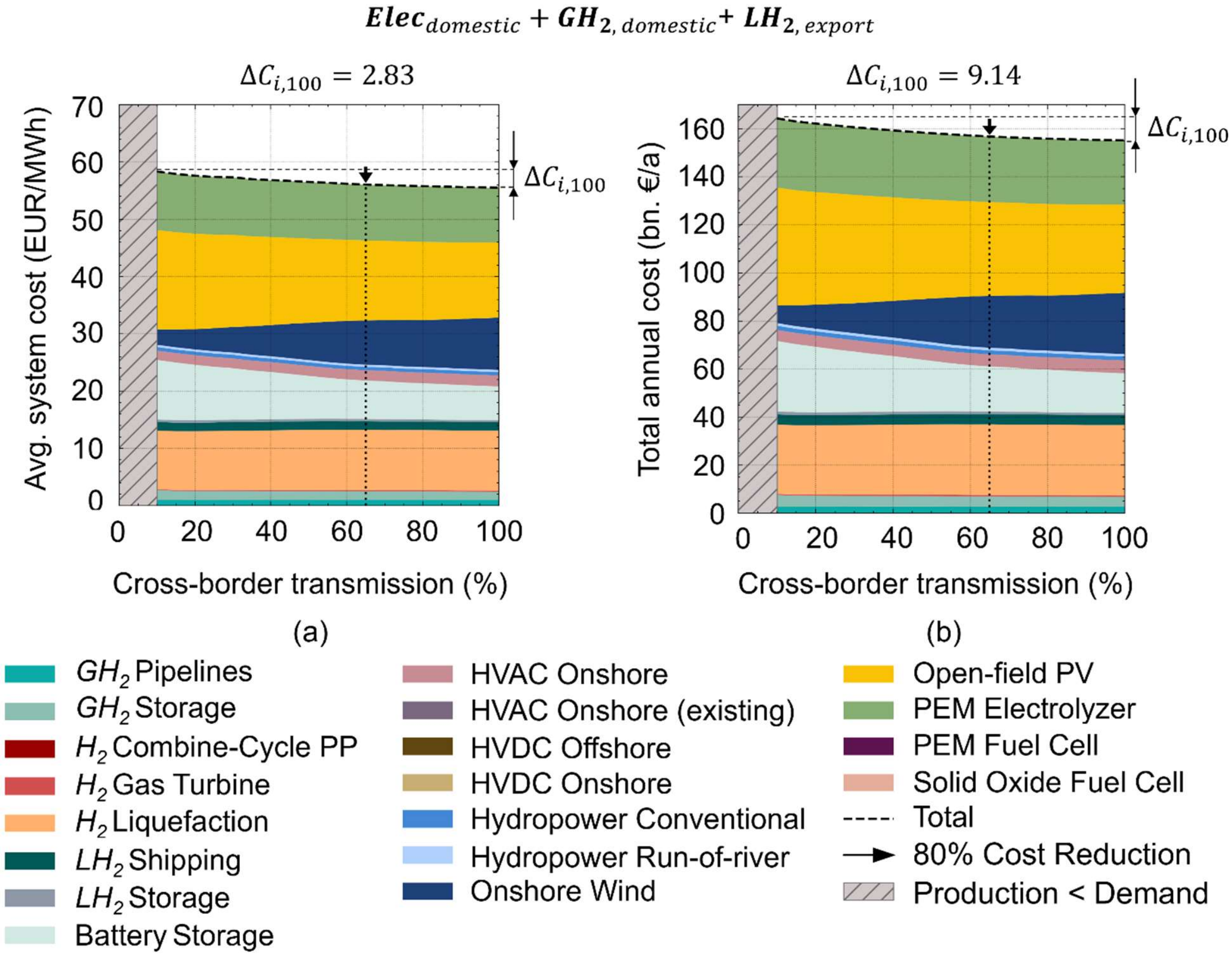

***Figure 1.*** *Optimized total annual system costs for the reference scenario ($Elec_{domestic} + GH_{2,domestic} + LH_{2,export}$) in Western Africa, shown as (a) average cost per unit of energy produced (EUR/MWh) and (b) absolute annual cost (billion EUR/a), as a function of the permissible cross-border transmission capacity, expressed as a percentage of the cost-optimal (unconstrained) transmission capacity. The cost benefit of cooperation, ΔC, is defined as the difference between the total annual system cost at the last technically feasible transmission level and at 100% (cost-optimal) transmission. The gray hatched region indicates transmission levels at which the system becomes infeasible for at least one country's energy demand.*

In the cost-optimal case, total annual system costs amount to 156 bn EUR/a (55.7 EUR/MWh), compared with 165 bn EUR/a (58.5 EUR/MWh) at the last feasible transmission level (10%), a cooperation benefit of about 9 bn EUR/a. Wind power and open-field photovoltaic installations contribute approximately 5–16% and 24–30% of overall system cost, respectively, depending on available transmission capacity. In absolute terms, the onshore wind cost share rises approximately linearly with interconnection volume, from 7.47 bn EUR/a to 25.5 bn EUR/a, while the open-field PV share falls in proportion, from 48.9 bn EUR/a to 36.7 bn EUR/a; from about 30% of total cost at the last feasible transmission level to just under one-quarter at full cooperation. The declining contributions of open-field photovoltaics, battery storage, and $GH_2$ storage with increasing transmission volume drive the nonlinear decrease in overall system costs: battery storage costs fall from about 18% of total annual costs under constrained transmission to 11% at full cooperation, while hydrogen storage remains largely unaffected by transmission availability (~1% for liquid, ~3% for gaseous hydrogen storage across all levels). Table S1 summarizes the cost components at these three key points.

In the reference scenario, the total electricity grid volume at full cooperation reaches approximately 160 TWkm, corresponding to new build of approximately 141 TWkm on top of the existing grid of 18.2 TWkm — roughly nine times the existing infrastructure, of which 46 TWkm is cross-border capacity. This nine-times expansion factor is comparable to findings in Europe, where achieving fully optimal cross-border transmission requires a transmission volume roughly nine times greater than current capacity, albeit without a hydrogen grid[9]. A compromise grid of approximately 149 TWkm, with cross-border capacity limited to 65% of its cost-optimal level, already secures 80% of the available cost savings, at an average system cost of 56 EUR/MWh.

Much of this transmission expansion is attributable specifically to export demand rather than domestic needs: the electricity-only scenario ($Elec_{domestic}$) requires a total electricity grid of approximately 89 TWkm at full cooperation, corresponding to approximately 71 TWkm of new build, while the scenario with added domestic hydrogen demand ($Elec_{domestic}$+$GH_{2,domestic}$) requires a similar total of approximately 92 TWkm, with approximately 73 TWkm of new build, both substantially below the reference scenario's approximately 141 TWkm of new build. A compromise grid securing 80% of the available cost savings requires only approximately 87 and 88 TWkm respectively in these two scenarios, compared to approximately 149 TWkm in the reference scenario, confirming that systems without hydrogen export obligations can capture most cooperation benefits with a substantially smaller grid.

## *Cost-optimal infrastructure relocates from coastal economies to the Sahelian interior*

Beyond aggregate cost savings, regional cooperation fundamentally reshapes where infrastructure is built. At 0% cross-border transmission, Nigeria exhibits the highest infrastructure investment costs, of approximately 100 billion EUR annually, driven primarily by large-scale investments in electricity generation and hydrogen production. As transmission constraints are relaxed, Nigeria's infrastructure investments decline significantly, falling to approximately 52 billion EUR at 65% transmission and to around 30 billion EUR at full cooperation, reflecting increasing reliance on regional electricity trade and shared renewable energy infrastructure.

In contrast, Mali and Niger show relatively low infrastructure investment costs under isolated conditions, approximately 2 billion EUR annually or less. With increasing cross-border transmission, investment levels rise substantially, particularly in Niger, where infrastructure costs reach approximately 42 billion EUR at 65% transmission and 62 billion EUR at full cooperation, corresponding to Niger's emerging role as a regional electricity and hydrogen export hub. Other countries display more moderate trends: in Senegal, infrastructure investments remain relatively stable across transmission levels, while coastal countries such as Ghana and Côte d'Ivoire experience reductions of approximately 65–80% in infrastructure investment costs as transmission expands, due to increased reliance on imports and reduced need for domestic generation expansion (see Supplementary **Figure S1** for the full country-level cost breakdown).

This cost reallocation mirrors an equally stark shift in installed capacity (**Figure 2**). At 0% transmission, production is forced to be fully localized, with solar PV and electrolyzer capacity concentrated almost entirely in Nigeria (832 GW PV, 261 GW PEM) and Senegal (330 GW PV, 180 GW PEM); liquefaction capacity for hydrogen exports, although the model can choose among all 12 candidate export ports, is installed exclusively at the Port of Apapa, Nigeria, and Port of Dakar, Senegal, with battery storage co-located at the same two countries. As transmission opens to 65% (the point corresponding to 80% of the maximum regional cooperation benefit) the system redistributes substantially toward the Sahelian interior: Niger alone accounts for 27% of regional PV capacity (277 GW) and virtually all new onshore wind deployment (111 GW), while its electrolyzer capacity (135 GW) overtakes Nigeria's (104 GW); together, Niger and Senegal account for 70% of regional electrolyzer capacity at this transmission level. At 100% transmission, the Sahelian concentration intensifies further: Niger consolidates as the dominant production hub, hosting 49% of regional PV capacity (473 GW) and 53% of regional electrolyzer capacity (224 GW), while Nigeria's share of both declines sharply. Within Niger, this concentration is itself sub-nationally concentrated, mainly in Agadez and Zinder, which together host approximately 400 GW and 186 GW of combined wind and PV capacity, respectively, and over 200 GW of electrolysis between them, while Mali's Timbuktu region emerges as a secondary Sahelian hub. Battery storage follows the same trajectory, migrating from Nigeria to Niger (417 GWh, 47% of the regional total). This reallocation stands in contrast to the region's demand and population centers, which remain concentrated in the southern half of the region: the cost-optimal cooperative system directs new investment not toward where demand is greatest, but toward the specific sub-national regions, concentrated in Niger and Mali, where renewable resource quality and eligible land jointly support the lowest-cost generation.

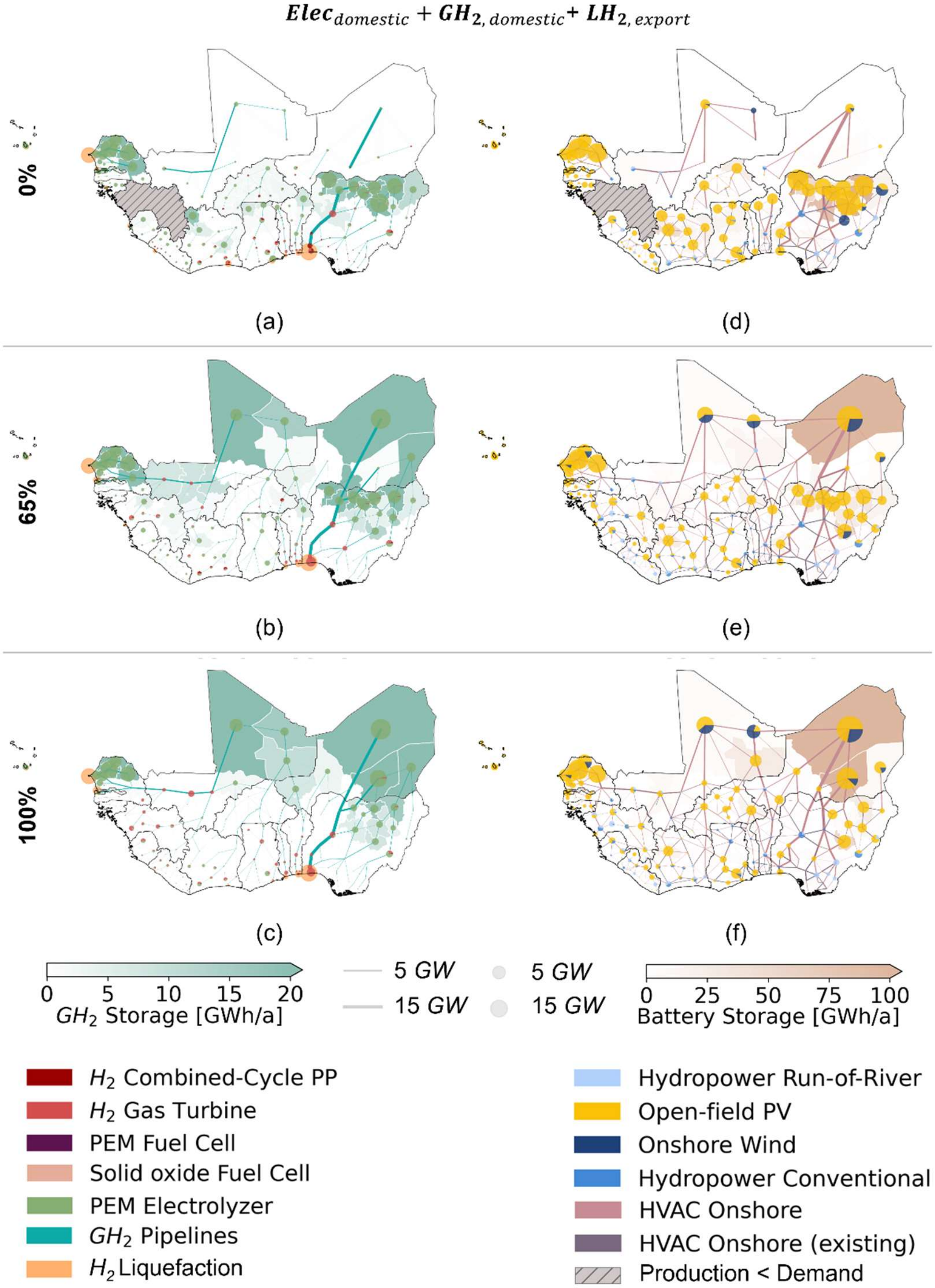

***Figure 2.** Spatial distribution of installed hydrogen and power infrastructure across Western Africa under the reference scenario. Reference scenario ($Elec_{domestic} + GH_{2,domestic} + LH_{2,export}$): domestic electricity and hydrogen demand plus liquefied hydrogen export. Panels show installed capacities for hydrogen infrastructure components (a–c) and power infrastructure components (d–f) at 0%, 65% (the transmission level at which 80% of the cooperation benefit is realized), and 100% cross-border transmission. Circle areas are proportional to total installed capacity within each sub-national (GADM Level 1) region; transmission line widths correspond to optimized net transfer capacity. As transmission expands, generation and electrolysis capacity relocate from the coastal hubs of Nigeria and Senegal toward the Sahelian interior, concentrating in Niger's Agadez and Zinder regions and Mali's Timbuktu region. Sub-national regions referred to in the text are labelled in Figure S2.*

This spatial reallocation is not contingent on hydrogen export demand. In the electricity-only scenario ($Elec_{domestic}$), the same broad shift from coastal to Sahelian production occurs (Figure S3), but the identity of the dominant hub changes: Niger's Zinder region, rather than Agadez, becomes the primary production center as transmission opens, reaching approximately 249 GW of photovoltaic capacity and 0.82 TWh of battery storage at full cooperation, while Agadez grows only modestly, to approximately 49 GW, since its advantage in the reference scenario stems specifically from pairing strong wind resources with electrolyzer load that this scenario does not include. Battery storage remains the system's primary balancing mechanism throughout, and the regional battery fleet contracts by only approximately 15% under cooperation, compared to 48% in the reference scenario, since, without hydrogen demand, the system builds only limited hydrogen storage (52 GWh at 0% transmission, declining to close to zero at full cooperation), which cannot take over a larger share of the balancing role.

Adding domestic hydrogen demand (in the scenario: $Elec_{domestic}$ + $GH_{2,domestic}$) separates electricity generation and hydrogen production between two regions of Niger, a pattern absent from both single-component scenarios (Figure S4). At the transmission level securing 80% of the cooperation benefit, Zinder hosts most of the photovoltaic capacity (approximately 173 GW), which mainly supplies electricity to neighboring countries, whereas most electrolysis (approximately 10 GW) is located in Agadez, where the combination of wind and solar resources makes it the preferred electrolyzer site. As in the electricity-only scenario, the regional battery fleet contracts by only approximately 16% under cooperation, confirming that this modest contraction, rather than the reference scenario's 48%, is a structural feature of domestic-only demand configurations.

### *Complementary wind resources and a north-south cost gradient explain the reallocation*

In Western Africa, there are typically several distinct wind regions due to synoptic spatial scales of approximately 1,000 to 2,500 kilometers, which correlate weather patterns across the area. The northern sections of the region generally experience higher wind speeds. Region-wide transmission enables effective power balancing between nations in both the northern and southern areas, thereby enhancing the utilization of energy produced by wind turbines. As a result, the cost share of onshore wind energy increases with the volume of transmission, a trend also shared in previous studies of cooperation in Europe such as those by Schlachtberger et al.[9]. In contrast, solar photovoltaic generation benefits less from this spatial smoothing effect, primarily because its main variability comes from the day-night cycle, which impacts all of Western Africa almost simultaneously. Nevertheless, transmission allows for the complete utilization of sites with better capacity factors via cross-border exchange, further boosting overall system efficiency.

This resource geography is directly visible in the nodal marginal costs of electricity and hydrogen (**Figure 3** and **Figure 4**), representing the system cost of supplying one additional unit of electricity or hydrogen at a given node and hour. At 0% transmission, the electricity marginal cost map reveals a pronounced north-south gradient across the region. Sahelian nodes, most prominently Agadez, Timbuktu, and the Senegalese interior regions of Louga and Matam, exhibit the lowest annual mean marginal electricity costs, ranging from approximately 44 to 45 EUR/MWh; their duration curves collapse toward zero for the majority of the year, indicating widespread curtailment of surplus solar generation that cannot be transmitted southward under isolated conditions. Coastal and southern nodes face persistently higher marginal costs: Lagos exhibits an annual mean of approximately 56 EUR/MWh and Abidjan approximately 59 EUR/MWh, with duration curves remaining elevated for much of the year. This north-south electricity cost gradient provides the underlying cost-side rationale for the shift of electrolysis and generation infrastructure toward the Sahelian interior as cross-border transmission constraints are relaxed.

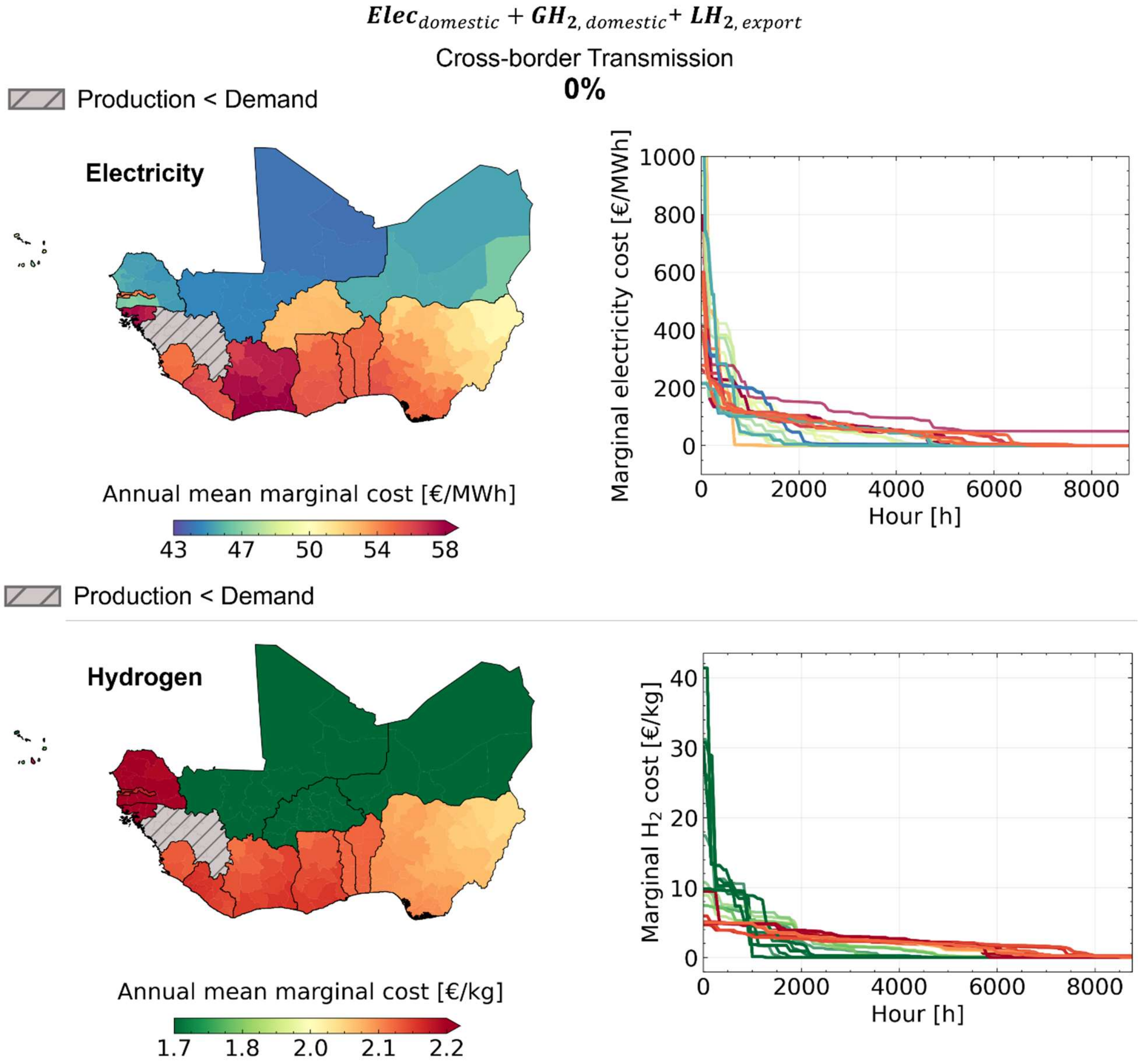

***Figure 3. Nodal marginal costs of electricity and hydrogen at 0% cross-border transmission.*** *Reference scenario (*$Elec_{domestic} + GH_{2,domestic} + LH_{2,export}$*). Marginal costs represent the system cost of supplying one additional unit of electricity (top) or hydrogen (bottom) at a given node and hour. Under full isolation, a pronounced north-south gradient emerges: Sahelian nodes show the lowest marginal costs due to surplus renewable generation that cannot be exported, while coastal nodes remain persistently more expensive. Maps show annual means; electrolyzers operate mainly in hours with much lower marginal electricity costs. Guinea, whose isolated system is infeasible at 0% transmission, is not shown.*

The hydrogen marginal cost map is consistent with this pattern: Sahelian nodes exhibit the lowest mean marginal hydrogen costs because their small, domestic-only electrolyzer fleets can, at 0% transmission, run primarily on surplus renewable generation. Agadez (1.55 EUR/kg) and Timbuktu (1.67 EUR/kg) are the lowest-cost hydrogen nodes in the region at 0% transmission, while coastal nodes such as Lagos (2.08 EUR/kg), Abidjan (2.15 EUR/kg), and the Senegalese coast (2.19 to 2.21 EUR/kg) face higher marginal hydrogen costs. Senegal stands out because its marginal electricity costs are similar to those in Mali and Niger (about 45 EUR/MWh on annual average), while its marginal hydrogen costs are considerably higher. This is not a spatial effect, as hydrogen marginal costs are nearly uniform across the country, including at the Dakar port node, but a consequence of scale: Senegal's much larger electrolyzer fleet produces almost exclusively for export via the Port of Dakar and cannot be confined to hours of surplus generation, so the marginal electricity cost weighted by its electrolyzers' hourly operation, which is not shown in the maps, is about 21 EUR/MWh, compared with 12–13 EUR/MWh in Mali and Niger. Marginal costs describe the cost of an additional unit at a given node and hour and are not levelized costs of electricity or hydrogen; liquefaction costs are not included. Even at 0% cross-border transmission, intra-country pipeline connectivity is available, so each country can balance hydrogen supply internally; the strong north-south hydrogen cost differential therefore reflects the absence of inter-country pipeline connections specifically, not a lack of domestic infrastructure.

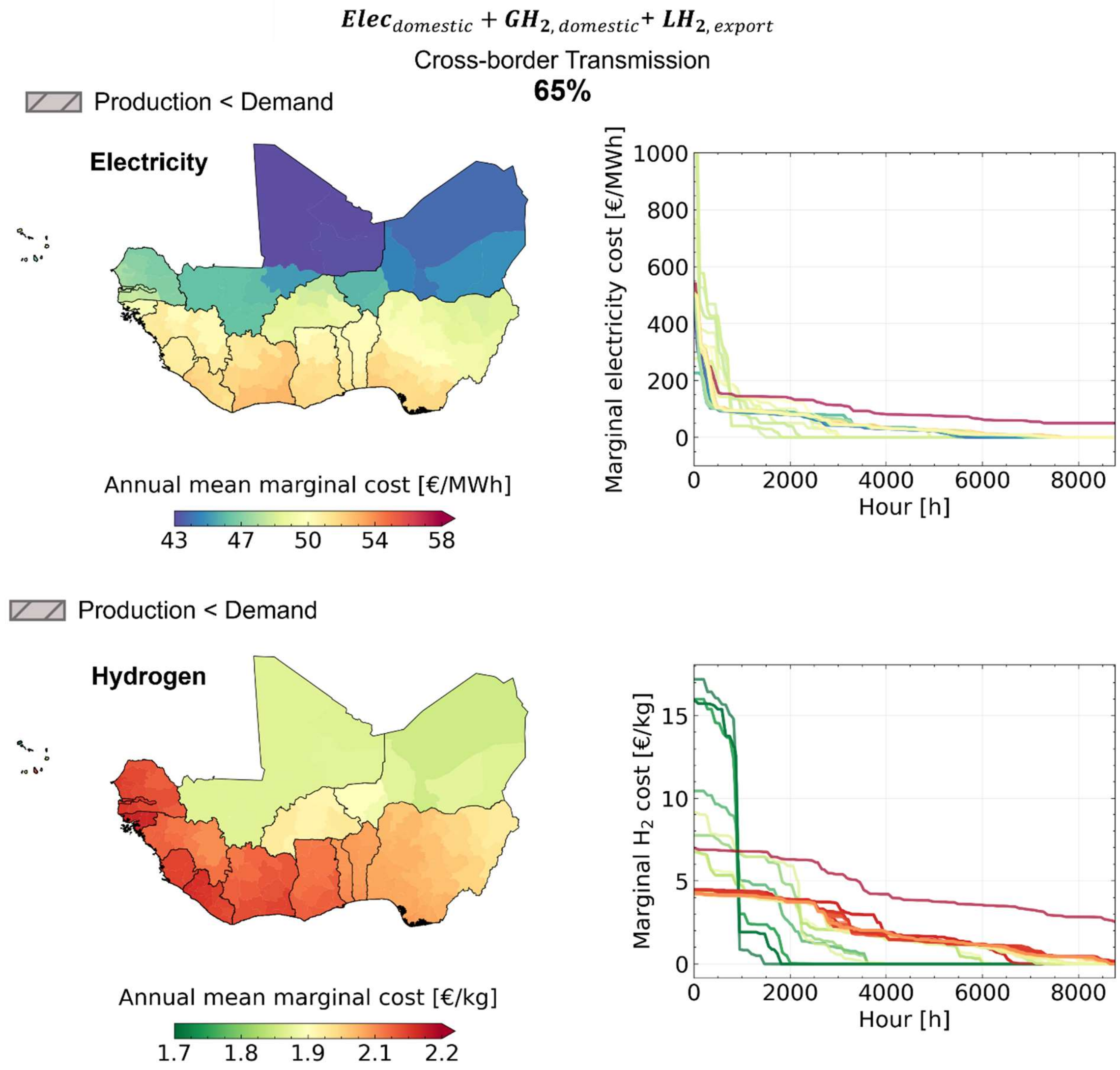

***Figure 4**. **Nodal marginal costs of electricity and hydrogen at 65% cross-border transmission (the level at which 80% of the cooperation benefit is realized).** Reference scenario ($Elec_{domestic}$ + $GH_{2,domestic}$ + $LH_{2,export}$). As transmission expands, the north-south marginal-cost gradient shown in **Figure 3** compresses, reflecting reduced curtailment at Sahelian nodes and reduced scarcity at coastal nodes as electricity and hydrogen flow between them.*

As cross-border transmission opens to 65% (**Figure 4**), both cost geographies shift in a manner consistent with the infrastructure redistribution described above. The north-south electricity cost gradient compresses as surplus Sahelian generation can now be transmitted toward coastal demand centers, reducing curtailment at inland nodes and alleviating scarcity at coastal ones. Correspondingly, the hydrogen marginal cost differential narrows: Agadez rises to 1.88 EUR/kg and Timbuktu to 1.90 EUR/kg, while Lagos declines to 2.05 EUR/kg and Abidjan to 2.13 EUR/kg. The rise at the Sahelian nodes reflects the same scale effect as in Senegal at 0%: Niger's electrolyzer fleet grows to 135 GW to supply neighboring countries and the export terminals, so only about 64% of its electricity input falls in hours with marginal electricity costs below 5 EUR/MWh, and its operation-weighted electricity cost rises to about 18 EUR/MWh. This convergence reflects the emergence of a spatially integrated supply chain in which production concentrates where marginal electricity costs are lowest, hydrogen is transported southward via inter-country pipelines, and marginal costs at coastal nodes decline as access to cheaper inland production is established.

### ***Regional cooperation shifts the generation mix toward wind, reducing battery storage needs and curtailment***

As cross-border transmission expands, the regional generation mix shifts decisively toward onshore wind. Wind's cost share rises from approximately 5% to 16% of total system cost, while open-field PV's share falls from approximately 30% to 24% (**Figure 1**). This is mirrored in installed capacity: regional onshore wind capacity grows nearly seven-fold, from 29 GW at 0% transmission (excluding Guinea, for which no feasible isolated system exists under our modeling assumptions; this applies to all regional capacity totals at 0% transmission) to 201 GW at full cooperation, while open-field PV capacity declines from 1,339 GW to 965 GW. Correspondingly, wind's share of combined solar-and-wind installed capacity rises from approximately 2% at 0% transmission to approximately 17% at full cooperation.

*This diversification is beneficial on several grounds beyond cost. Onshore wind turbines have a considerably smaller physical land footprint per unit of installed capacity than open-field PV installations, as land between turbines can remain in agricultural or pastoral use. The shift also reduces the system's dependence on a single generation technology: under isolation, the system relies overwhelmingly on open-field PV, whereas cooperation allows wind which is less correlated with PV's day-night variability and benefits from spatial smoothing across the region's distinct wind regimes (Section “*

Complementary wind resources and a north-south cost gradient explain the reallocation”) to take on a substantially larger role in balancing supply and demand. It also diversifies technology supply chains: China accounts for more than 80% of global manufacturing capacity in all main stages of PV production, whereas wind turbine manufacturing is spread across more suppliers, although Chinese manufacturers are gaining market share there as well[32,33].

At the sub-national level (**Figure 2**), this reallocation is concentrated in specific regions. Niger accounts for more than half of all new onshore wind deployment at 65% transmission (111 GW), concentrated at the country's Agadez node, which becomes the dominant production hub in combination with its PV and electrolysis capacity (~378 GW combined PV and wind, ~131 GW electrolysis); Niger's Zinder region and Mali's Timbuktu and Kidal regions emerge as secondary hubs as transmission expands further. Conversely, electrolyzer and generation capacity declines most strongly in Nigeria's northern cluster: Bauchi, Sokoto, Yobe, and Katsina, which dominate electrolyzer deployment at 0% transmission, lose most of their capacity as transmission opens, with only Katsina (~20 GW) and Sokoto (~9 GW) remaining active secondary nodes at 65% transmission before falling to negligible levels at full cooperation. Battery storage follows the same geography: installed battery capacity in Nigeria falls from 1,170 GWh at 0% transmission to 153 GWh at full cooperation, while Niger's battery capacity rises from 13 GWh to 417 GWh over the same range.

This shift toward wind reduces the region's reliance on battery storage for balancing. Battery storage costs in the reference scenario comprise approximately 18% of total system cost at the last feasible transmission level (10%), equivalent to approximately 29.33 billion EUR/a, declining to 10.5% (approximately 16.43 billion EUR/a) at full cooperation , an absolute reduction of approximately 44%. At the regional level, installed battery storage capacity declines correspondingly, from 1,692 GWh at 0% transmission to 882 GWh at full cooperation, a reduction of approximately 48%[1].

The same shift also reduces curtailment. Open-field PV curtailment falls from 236 TWh (8.1% of available PV generation) at 0% transmission to 106 TWh (4.9%) at full cooperation, a 55% reduction, as expanded transmission allows excess solar generation to be exported rather than curtailed. Onshore wind curtailment moves in the opposite direction, rising from a negligible 2 TWh (2.3% of available wind generation) to 30 TWh (4.4%) as wind deployment concentrates in the Sahelian interior, though it remains far smaller in absolute terms than PV curtailment throughout.

Together, these results highlight a key system design trade-off: in the absence of cross-border infrastructure, national systems must overbuild battery storage and rely disproportionately on open-field PV to compensate for limited flexibility, whereas cross-border trade allows the system to draw on wind resources concentrated in a few Sahelian nodes and share balancing capacity spatially rather than replicate it locally in every country.

---

[1] The 0% transmission figure excludes Guinea, for which no feasible isolated energy system exists under the modelling assumptions applied here. Guinea's inclusion would likely increase the 0% baseline, implying that the reported 48% reduction is a conservative estimate of the cooperation-driven contraction in regional battery requirements.

### *Regional cooperation lowers per-unit production costs for resource-rich exporters, but concentrates overall infrastructure investment in Niger and Senegal*

While overall infrastructure investment costs (see Supplementary Figure S1 for the full country-level cost breakdown) indicate where assets are installed, they do not capture how intensively these assets are utilized. National energy ministries and regulators often judge their power sector by the average cost of domestically produced electricity rather than by regional system costs. To show how cooperation affects this national metric, we analyze average electricity production costs alongside absolute investment costs in the reference scenario. Average electricity production costs are defined as the weighted-average annualized cost of installed electricity generation technologies, divided by the total domestic electricity generation of those technologies in a given country. To support interpretation, average production costs are analyzed jointly with the electricity generation-to-consumption ratio, defined as the ratio of domestically generated electricity to electricity consumed within the given country: values below unity indicate net importing behavior, whereas values above unity indicate net exporting behavior.

In the reference scenario, weighted-average electricity production costs across most countries fall within a range of approximately 18–30 EUR/MWh as shown in **Figure 5**.

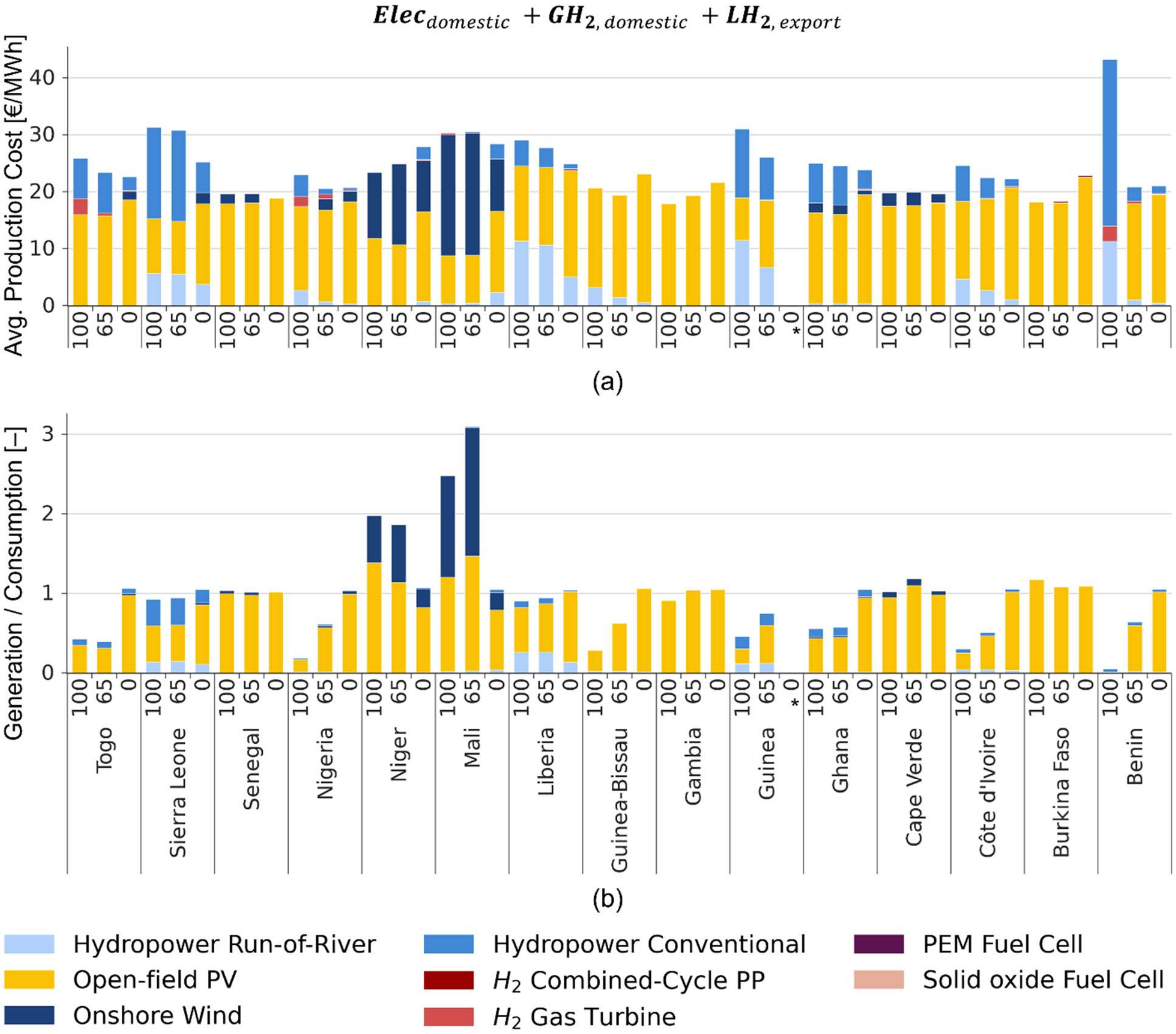

***Figure 5** Per-country weighted-average electricity production costs (a) and electricity generation-to-consumption ratios (b), reference scenario ($Elec_{domestic}$ + $GH_{2,domestic}$ + $LH_{2,export}$), at 0%, 65% (80% cooperation benefit), and*

*100% cross-border transmission.*

*** Note: Domestic electricity consumption refers to total electricity consumption within the country, including electricity used by components such as electrolyzers for hydrogen production; it does not include electricity that is exported to other countries. Electricity used domestically for hydrogen production that is subsequently exported as hydrogen is therefore counted as domestic consumption in the generation-to-consumption ratio.*

Several countries emerge as net electricity exporters. In Mali, the electricity generation-to-consumption ratio increases from approximately 1 at low levels of cooperation to approximately 3 at 65% and 2.5 at full cross-border transmission; average production costs increase only marginally over the same range, from approximately 28 to 30 EUR/MWh. In Niger, generation-to-consumption ratios likewise increase substantially, reaching values close to 2 at full cooperation, while average production costs fall from approximately 28 EUR/MWh at 0% transmission to approximately 23 EUR/MWh at 100% transmission, alongside expanded deployment of low-cost photovoltaic and onshore wind capacity. Senegal exhibits a different pattern: although it supplies a large share of the hydrogen exports, its generation-to-consumption ratio remains close to 1 and its average production cost stays at approximately 19–20 EUR/MWh at all transmission levels, because the electricity it generates for export is consumed domestically by electrolyzers and its export-driven expansion consists mainly of low-cost PV.

A number of countries move toward net electricity import behavior instead. Benin, Togo, and Nigeria exhibit generation-to-consumption ratios below 0.5 at high transmission levels. In these countries, hydrogen combined-cycle power plants contribute to the generation mix, reconverting hydrogen delivered by pipeline from the inland production hubs into dispatchable electricity at coastal demand centers.

In the electricity-only scenario ($\mathrm{Elec_{domestic}}$), Senegal emerges as a clear example of export-driven cost escalation (Figure S5): its electricity generation-to-consumption ratio increases from approximately 1 in the isolated case to nearly 2 under full cooperation, reflecting its transition into a net exporting country, while average production costs rise from approximately 24–25 EUR/MWh to approximately 38 EUR/MWh over the same range. A similar pattern is observed in Mali, whose generation-to-consumption ratio increases from approximately 1 to nearly 5 under full cooperation, driven by onshore wind capacity growing from below 1 GW to more than 5 GW, though average production costs rise only modestly, from approximately 33 to approximately 34 EUR/MWh. Liberia shows a comparable expansion in generation capacity, from approximately 1 GW to around 8 GW, with its generation-to-consumption ratio rising from 1 to approximately 3, while its weighted-average production cost remains nearly constant.

Adding domestic hydrogen demand ($\mathrm{Elec_{domestic}}$ + $\mathrm{GH_{2,domestic}}$) moderates this effect rather than compounding it (Figure S6). In this scenario, Senegal's average production cost reaches approximately 35 EUR/MWh at full cooperation, compared to approximately 38 EUR/MWh in the electricity-only case, a less pronounced increase despite similar wind expansion, reflecting the additional deployment of approximately 7 GW of open-field photovoltaics in Senegal relative to the electricity-only case. Mali does not exhibit a production cost increase at all in this scenario, in contrast to the electricity-only case where costs rise modestly from approximately 33 to approximately 34 EUR/MWh; the underlying reason is analogous: domestic hydrogen demand stimulates the deployment of approximately 10 GW of additional open-field photovoltaics in Mali, shifting the generation mix toward lower-cost technology. In both cases, because photovoltaics carry a lower annualized capital cost than onshore wind, the expanded generation mix lowers the weighted-average production cost, partially offsetting the accounting effect that export-driven capacity buildout would otherwise produce.

This import-side mechanism is the mirror image of the export-driven pattern described above: in the electricity-only scenario (Figure S5), the generation-to-consumption ratios of Benin and Togo fall from close to 1 at 0% transmission to below 0.5 at full cooperation, while their average production costs rise, sharply in Benin (from approximately 23 to 67 EUR/MWh) and slightly in Togo (from approximately 23 to 25 EUR/MWh), because the remaining domestic capacity is increasingly dominated by hydropower retained for balancing.

These per-unit cost trends stand in contrast to absolute infrastructure investment costs. In the reference scenario at 65% cross-border transmission, Niger's location-based infrastructure investment cost reaches approximately 41.7 bn EUR/a, and Senegal's reaches approximately 42.5 bn EUR/a, both of the same order as Nigeria's location-based cost of approximately 52.3 bn EUR/a at the same transmission level, despite Nigeria's far larger domestic electricity demand.

# DISCUSSION

## *Sub-national co-optimization reveals where cooperation gains arise and who pays for them*

This analysis sits at the intersection of two bodies of literature that have largely developed in parallel: single-country energy system modeling for Sub-Saharan Africa, and regional, multi-country studies of transmission expansion and cooperation. Single-country analyses identify solar PV, onshore wind, and hydropower as the primary drivers of a cost-effective renewable transition, with battery storage as the essential balancing mechanism at the national scale. What such analyses cannot reveal is how the cost of meeting national demand changes when cross-border resource complementarity becomes available: the spatial shift documented here, from generation anchored in Nigeria and Senegal under isolated conditions to a system dominated by Niger and Mali under full regional cooperation, is structurally invisible to a national-scope model. A study bounded by Nigeria's borders would never identify Agadez as an optimal production hub, nor would it reveal that the most cost-effective way to serve southern electricity and hydrogen demand involves routing energy through landlocked Sahelian territory.

Regional, multi-country studies have confirmed the directional value of interconnection, transmission expansion reduces required generation and storage capacity and lowers average system costs, with cost estimates ranging from approximately 64 to 85 EUR/MWh for West African power systems in the 2020–2030 period[8,18,19]. Our result of 55.7 EUR/MWh under full cooperation in the 2050 reference scenario is broadly consistent with this trajectory, and suggests that a fully renewable system including hydrogen infrastructure could reach cost levels comparable to or below the lower end of those projections, likely because hydrogen infrastructure introduces a flexibility resource (electrolyzers absorbing surplus generation, gaseous hydrogen storage providing low-cost seasonal balancing) that prior studies did not model.

Beyond confirming these aggregate gains, our results add three insights that earlier studies could not provide. First, the cooperation benefit is strongly non-linear: 80% of it is captured at 65% of the cost-optimal cross-border capacity, which gives planners a quantitative target for staged interconnector expansion instead of a binary choice between isolation and full integration. Second, the cooperative optimum is not a scaled-up version of a nationally planned system: generation, electrolysis, and battery storage move from coastal Nigeria and Senegal to a few Sahelian regions (Agadez, Zinder, and Timbuktu), while hydrogen export infrastructure dampens the value of transmission because liquefaction, at about 29 bn EUR/a, is unaffected by the grid. Third, and most consequential for policy, the countries whose participation creates most of the savings are those that appear most burdened under standard cost accounting, whereas most of the savings accrue to importing countries and, in export scenarios, to European hydrogen buyers.

Two further distinctions set this work apart. First, studies that model each country as a single node, including the European cooperation study of Schlachtberger et al.[9], do not represent within-country transmission constraints, and so implicitly assume each country can balance its own generation freely across its entire territory at no transmission cost. This produces a cheaper isolated-case baseline than would emerge from a model with explicit within-country grid constraints, compressing the apparent cost gap between isolation and full cooperation. The sub-national resolution used here, which captures within-country network constraints at GADM Level 1, thus produces a more realistic estimate of the cooperation benefit. Second, this work introduces a dimension largely absent from the regional African energy literature: the distribution of infrastructure costs across countries, and the degree to which this distribution can become decoupled from the distribution of system benefits. Prior regional studies characterize cooperation primarily in aggregate terms; we show that the same aggregate gains can coincide with sharply increasing infrastructure burdens in specific countries, with direct implications for the political feasibility of regional cooperation.

## *Cost sharing, not grid expansion alone, determines whether cooperation is financeable*

The infrastructure investment costs reported in the results (Niger: ~41.7 bn EUR/a; Senegal: ~42.5 bn EUR/a in the reference scenario at 65% transmission) raise a genuine affordability question when compared against each country's historical financing capacity. Niger historically spends approximately 1.6% of GDP on power infrastructure[7], implying a sustainable annual investment capacity of approximately 2 bn USD/yr (approximately 1.85 bn EUR/yr) at its projected 2050 economic base[4], roughly 23 times smaller than its location-based infrastructure cost under cooperation. Senegal's historical spending rate of approximately 2.2% of GDP[7] and projected 2050 GDP[4] imply a sustainable investment capacity of approximately 3.6 bn USD/yr (approximately 3.3 bn EUR/yr), roughly 13 times smaller than its location-based cost. Financing this burden domestically is implausible under any realistic investment framework, even accounting for substantial projected economic growth. Because GDP measured at purchasing power parity overstates financing capacity at market exchange rates, these ratios can be considered conservative. This financing gap is sensitive to scenario design: even in the least infrastructure-intensive configuration examined, the electricity-only scenario at the transmission level securing 80% of the cooperation benefit, Niger's location-based infrastructure cost of approximately 21.8 bn EUR/a is already roughly 12 times a sustainable domestic financing rate, compared to more than 20 times in the reference scenario.

We tested two institutional approaches to this mismatch, an energy flow-based cost compensation scheme and a capacity constraint; their methods are described in the Methods section, full per-country results are given in Note S2 of the Supplementary Information, and Figure 6 compares the stand-alone and compensated per-unit costs per country and the resulting cost of exported hydrogen; the corresponding absolute costs per country are shown in Figure S19. Energy flow-based cost compensation reassigns financial responsibility for infrastructure according to each country's role as net provider or net beneficiary of regional energy flows, rather than by where that infrastructure is physically located, with each country's adjusted cost capped at its stand-alone level. Such a mechanism is needed because trade is highly concentrated: in the reference scenario at 65% transmission, Niger supplies about 928 TWh/a (electricity equivalent) to Nigeria, and even without export demand, Niger’s supply to Nigeria (about 359 TWh/a) dominates regional exchange. Applied to the reference scenario, this reverses the location-based picture: Niger's adjusted cost falls to approximately 0.5 bn EUR/a and Senegal's to approximately 2.5 bn EUR/a, both comfortably within their sustainable investment capacities, while Nigeria, which pays for its imports from Niger but is itself compensated by European importers for its export infrastructure, ends up at approximately 43.9 bn EUR/a, below both its location-based cost (52.3 bn EUR/a) and its stand-alone cost (47.0 bn EUR/a), although still about 1.4 times its sustainable investment capacity of approximately 31.5 bn EUR/yr (34 bn USD/yr), a far smaller gap than Niger faces under location-based accounting. Compensation does not erase the cooperation benefit. Total regional costs are unchanged, and because the cooperative system is cheaper than the sum of the stand-alone national systems, every country with a feasible stand-alone baseline ends up below its isolated cost. In the reference scenario, the per-unit cost of meeting domestic demand falls relative to isolation by 41% in Niger, 21% in Burkina Faso, 14% in Côte d’Ivoire, 13% in Mali, 8% in Senegal, and 7% in Nigeria, and European importers save about 4.5 bn EUR/a (107 instead of 112 EUR/MWh of delivered hydrogen).

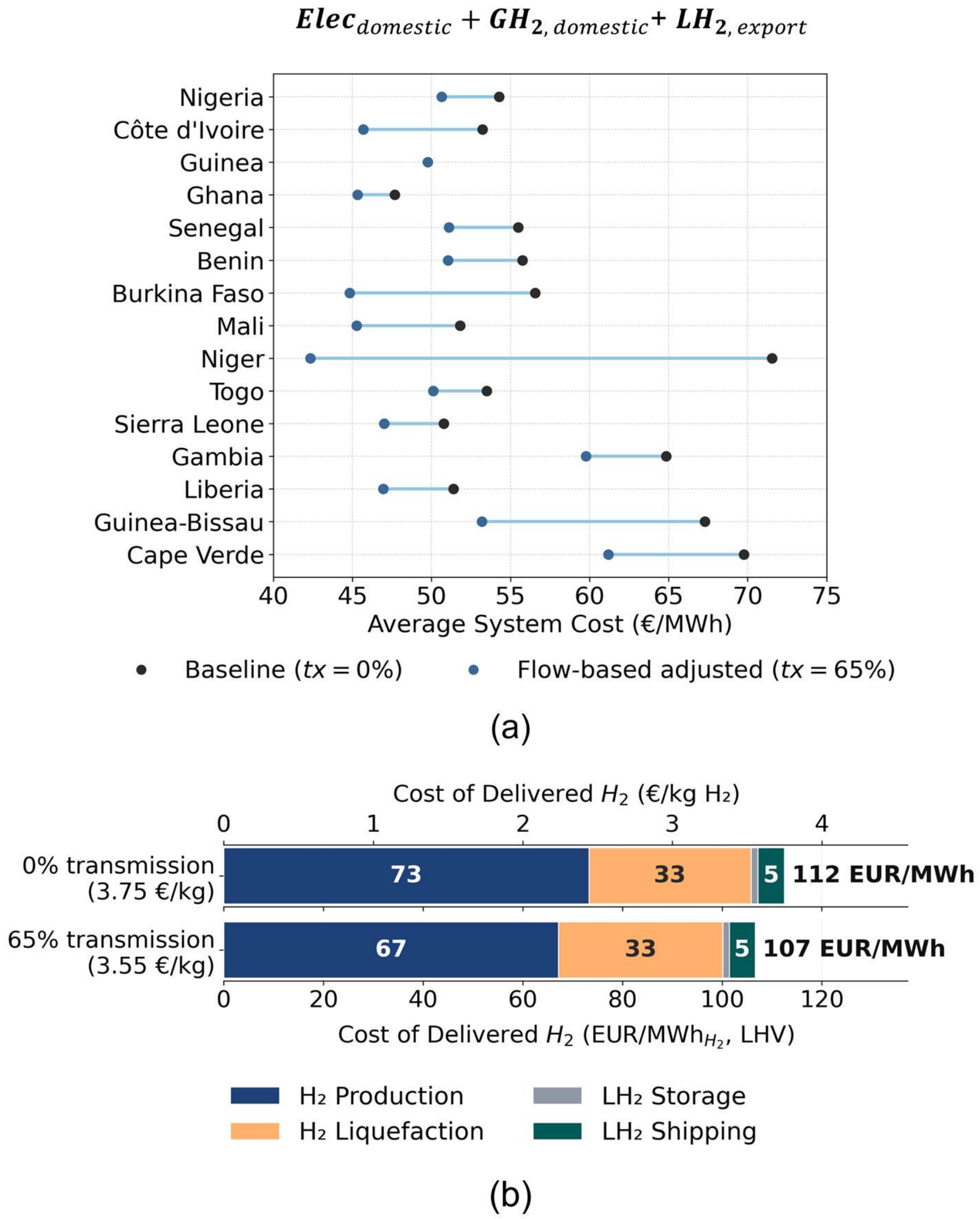

*Figure 6. Energy flow-based cost compensation in the reference scenario (Elec + GH2 + LH2) at 65% cross-border transmission. (a) Per-unit cost of meeting domestic electricity demand (EUR/MWh) per country, comparing the no-cooperation baseline (0%) and the flow-based adjusted cost. Guinea is shown without a baseline because its isolated system is infeasible at 0% transmission. (b) Per-unit cost of hydrogen delivered to the Hamburg import port (EUR/MWh H2, LHV), decomposed into upstream production and transmission costs and downstream liquefaction, storage, and shipping costs, at 0% and 65% cross-border transmission.*

Alternatively, a capacity-constrained configuration limits each country's generation capacity to its isolated-case level, directly preventing the export-driven capacity expansion that creates the distributional imbalance in the first place, without requiring any cross-country cost transfer. This keeps investment levels close to the isolated-case pattern, but at an efficiency cost: regional system costs under this configuration remain close to the isolated-case total (in the electricity-only scenario ~61 bn EUR/a versus ~63.4 bn EUR/a in isolation and ~58 bn EUR/a under unconstrained cooperation, so that more than half of the cooperation benefit is forfeited; in the reference scenario, the constraint adds ~6 bn EUR/a).

The two approaches are best seen as complements suited to different stages of institutional development. The capacity constraint only requires national planning instruments, such as generation licensing caps or grid connection limits, and no cross-border transfers, making it a pragmatic starting point while trust and institutions are built. Flow-based compensation preserves the full cooperation benefit but requires a multilateral transfer mechanism. Such a mechanism could build on existing institutions in three ways: (i) a regional infrastructure fund capitalized by importing countries in proportion to their adjusted cost obligations; (ii) an extension of the settlement system of the ECOWAS Regional Electricity Market, operated by the West African Power Pool (WAPP), which settles cross-border trade between utilities through a dedicated clearing bank, to include net financial transfers alongside physical energy accounts; and (iii) for hydrogen exports, offtake agreements with European buyers that embed compensation obligations and allocate a share of export revenues to the countries hosting upstream infrastructure[34,35].

A remaining challenge is construction-phase financing. Infrastructure must be built before compensation flows start, so host countries such as Niger need upfront capital well beyond their steady-state obligations. Long-term power purchase and hydrogen offtake contracts with creditworthy counterparties, for example under the European Union’s Global Gateway initiative, combined with concessional finance from the African Development Bank and the World Bank’s International Development Association and instruments such as Just Energy Transition Partnerships, like the one agreed with Senegal in 2023, could turn future compensation flows into revenue streams[35,36]. These are questions of institutional design and financing sequencing rather than fundamental affordability barriers.

Realizing any of these configurations also depends on institutional and financing conditions that this model does not capture. Large-scale grid expansion of the kind identified here may face challenges beyond technical and economic feasibility: land ownership disputes can complicate securing land for infrastructure projects, as tenure systems often involve overlapping customary and legal rights, requiring intricate negotiations with local communities and authorities; a shortage of skilled labor for transmission line installation and grid optimization may necessitate substantial investment in training; and despite growing international funding for renewable energy, many African countries struggle to attract essential capital due to perceived political and economic risks.

### *Cooperation also reduces battery, critical-mineral, and land requirements*

The cost savings documented in the results appear modest when compared to total system costs (about 6% in the reference scenario), but they do not capture a set of resource and land-use co-benefits that cooperation simultaneously delivers, and that are not reflected in system cost metrics. Increasing cross-border transmission systematically reduces regional battery storage requirements, by nearly half in the reference scenario, with direct implications for demand for critical minerals such as lithium and cobalt, whose supply chains are increasingly subject to geopolitical risk and resource constraints[37]. At the same time, cooperation enables greater utilization of onshore wind resources concentrated in the Sahelian interior, partially substituting open-field PV: regional wind capacity grows from 29 GW (excluding Guinea at 0% transmission) to 201 GW as transmission expands, while PV declines from 1,339 GW to 965 GW. Wind turbines have a substantially smaller direct land footprint per unit of installed capacity than open-field PV installations, since only the turbine foundation, access roads, and supporting infrastructure are permanently disturbed[38], with the land between turbines remaining available for agriculture or pastoral use; this technology shift therefore reduces the aggregate disturbed-land requirements of a fully renewable regional system. The two technologies also differ in labor requirements. Globally, solar PV employed about 4.9 million people in 2022 and wind about 1.4 million, although these figures are dominated by manufacturing[39]. For deployment in the region, PV construction relies to a larger extent on general construction labor, whereas wind installation and maintenance require fewer but more specialized technicians, so a wind-heavier cooperative system would shift training needs toward specialized skills in the Sahelian hubs. The cost savings from cooperation should therefore be understood as a lower bound on its total value: the non-monetary co-benefits of reduced critical mineral demand, lower land disturbance, and more efficient utilization of the region's wind resource endowment reinforce the case for regional integration beyond what cost figures alone convey.

### *Regional interdependence requires risk-sharing arrangements*

The cost-optimal cooperative system concentrates generation in Niger and Mali, two countries that have experienced military coups since 2020 and, together with Burkina Faso, formally left ECOWAS in January 2025 to form the Alliance of Sahel States, while continuing to participate in WAPP projects such as the North Core interconnector[40,41]. Coastal countries are unlikely to accept a dependence on these suppliers for a large share of their electricity and hydrogen. Our results point to three ways of limiting this exposure without forfeiting most of the benefit. First, because 80% of the cooperation benefit is obtained at 65% of the cost-optimal cross-border capacity, interconnectors to individual neighbors can be capped while still capturing most of the gains. Second, the capacity-constrained configuration shows that limiting each country’s generation to its self-sufficient level preserves domestic supply security while retaining part of the benefit; it could be applied selectively to strategically sensitive corridors. Third, domestic green hydrogen supply is almost insensitive to cross-border transmission (in the domestic-hydrogen-only scenario, costs differ by only 0.25 bn EUR/a between isolation and full cooperation), so hydrogen storage and reconversion capacity at coastal demand centers can serve as a strategic reserve. Interdependence can also be made more symmetric: the Sahelian production hubs are among the most water-stressed regions of the continent, and desalinated water supplied from the coast would make them dependent on their coastal neighbors in turn. Real projects face these risks already: the 330 kV North Core interconnector linking Nigeria, Niger, Benin, and Burkina Faso, which follows the main corridors identified here, has been delayed by security challenges, financing freezes, and the COVID-19 pandemic[41], but remains under construction with continued participation of Niger and Burkina Faso.

## Limitations of the study

The findings presented here are subject to a set of modeling assumptions that bound the scope of our conclusions. First, a single weighted average cost of capital is applied to all technologies in all countries. In practice, the cost of capital for the same physical infrastructure can differ by several percentage points between countries in Sub-Saharan Africa, with higher perceived political and institutional risk translating directly into higher annualized capital costs[42–44]. The model already captures part of the geographic response that differentiated financing costs would produce through a different mechanism, since at low transmission levels infrastructure concentrates in coastal economies such as Nigeria and Senegal, which generally face more favorable investment conditions, rather than in the Sahelian interior; the uniform financing assumption therefore most consequentially affects the cost-optimal geography under full regional cooperation, where differentiated financing costs could moderate the degree of spatial concentration in Niger and Mali relative to better-rated coastal economies. Differentiated financing costs would also change the per-unit costs and the size of the compensation transfers discussed above.

Second, the analysis does not represent water supply constraints. Electrolyzer deployment at the scale identified in the reference scenario, 224 GW of PEM capacity in Niger alone under full cooperation, implies substantial water demand in a region where water availability is already constrained in many areas. The Sahelian production corridors identified as cost-optimal, centered on Agadez and Zinder in Niger and Timbuktu and Kidal in Mali, are among the most water-stressed sub-national regions on the continent[45]. However, the cost implications of this constraint are more limited than the physical scarcity figures alone might suggest: Winkler et al.[45] find that seawater desalination, including pipeline transport costs, adds at most approximately 1% to the levelized cost of hydrogen, even in inland locations where water transport distances are most unfavorable. The primary challenge is therefore infrastructural rather than economic, concerning the feasibility of transnational water pipeline construction rather than the cost of the water itself. Oversizing desalination and water transport capacity could at the same time improve local water access in the Sahelian production regions, turning the constraint into a co-benefit.

Third, the hydrogen export volume assumed in this study, 893 TWh/a to Europe, corresponding to roughly half to two-thirds of the European Union’s projected industrial hydrogen demand in 2050[46], reflects a scenario assumption used to size export-oriented infrastructure, not a market forecast of actual future demand; the true distribution of West African hydrogen exports across destination markets remains uncertain.

Fourth, the optimization is static: it identifies a cost-optimal 2050 end state but not the investment pathway towards it, so phased deployment, stranded-asset risks, and the financeability of the 2025–2050 transition are not assessed. The annualized costs compared with GDP above therefore indicate whether the fully built system is affordable to sustain, not whether its construction can be financed.

## Conclusions

This study reveals a cost-optimal geography for a fully renewable Western African energy system fundamentally different from the region's current population-weighted, coastal-centered infrastructure landscape. Regional cooperation substantially reduces total system costs, with the benefit rising nonlinearly as transmission constraints tighten; 80% of the maximum cooperation benefit is recoverable at approximately 65% of optimal transmission capacity, confirming that intermediate grid configurations can secure the large majority of available economic returns without requiring complete interconnection. The corridors that carry the largest flows in all configurations analyzed, from Niger to Nigeria and Benin and from Mali to Burkina Faso, are candidates for no-regret investment. As transmission expands, generation and hydrogen production infrastructure migrates from coastal economies toward the Sahelian interior, with Niger and Mali consolidating as dominant production hubs, a spatial restructuring that is invisible to nationally scoped models and underscores the necessity of regional, sub-nationally resolved co-optimization for infrastructure investment planning.

Beyond direct cost savings, regional cooperation delivers co-benefits not captured by system cost figures alone: battery storage requirements decline by up to 48% as transmission expands, with direct implications for critical mineral demand, while a shift from open-field photovoltaics toward Sahelian wind reduces the aggregate disturbed-land footprint of the system. These aggregate gains, however, are accompanied by a distributional asymmetry that aggregate metrics conceal: under standard location-based cost accounting, the countries whose participation is most essential to regional cost-optimality, Niger foremost among them, would bear infrastructure investment burdens far exceeding their historical financing capacity. This tension between technical and economic feasibility on one hand, and political and financial feasibility on the other, is the central challenge that any effort to realize this cooperative system will need to address. Our results show that this tension can be resolved: allocating infrastructure costs along energy flows keeps every country’s costs below its stand-alone level while preserving the full cooperation benefit, and it could be implemented through a regional infrastructure fund, the settlement system of the West African Power Pool, or hydrogen offtake contracts. Where such institutions are not yet in place, capping generation at self-sufficient levels offers a nationally implementable, if costlier, first step, and limiting the share of supply from any single exporter can reduce exposure to political risk.

# METHODS

## *Energy Systems Model Setup*

The open-source Python software package ETHOS.FINE[29,30] is used as the framework for the development of the energy system models in this work, providing the ability to develop energy system models with user-defined spatial and temporal resolutions and to identify cost-optimal system designs subject to technical, economic, and environmental constraints. The framework is implemented in Python, leveraging Pyomo as the mathematical modeling language and Gurobi as the optimization solver.

Figure 7 provides a schematic overview of the methodology used to design a cost-optimized hydrogen-based energy system. The approach integrates three key parts: input data, linear optimization, and output data. The input data includes generation time-series for renewable energy sources such as open-field PV, onshore wind, and existing hydropower, alongside demand time-series for local electricity, green hydrogen, and hydrogen export. Additionally, technoeconomic parameters are defined for generation, transmission, conversion, and storage technologies, incorporating technical and economic characteristics such as efficiencies, costs, and regional eligibility (whether a technology can be sited in a given node). The linear optimization process minimizes the total system costs while balancing supply and demand under user-defined technical, economic and environmental constraints. This framework provides a systematic approach to designing hydrogen-based energy systems, ensuring an economically and technically efficient pathway to renewable energy integration.

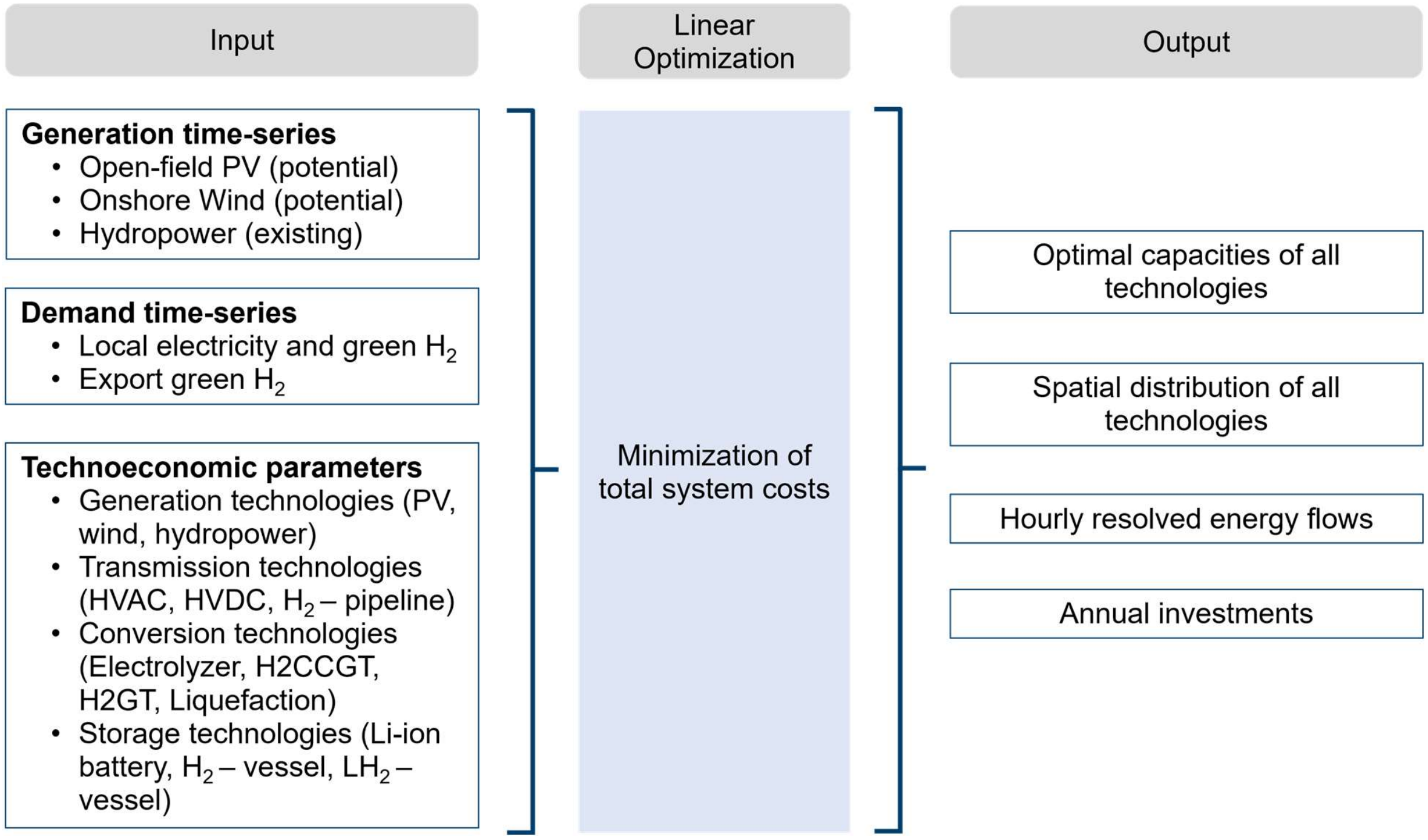

*Figure 7 Schematic of input and output data for a cost-optimized design of the energy system*

The object-oriented optimization framework models energy systems using five core component classes: source, conversion, storage, transmission, and sink. These components are represented on a regionally and temporally resolved basis within a linear optimization program. Regions are modeled as nodes, with commodity flows between regions represented as edges connecting these nodes through transmission components. Commodity conversion and storage are incorporated at the nodes using balance equations, ensuring consistency in energy flows.

Each component is initialized with technical and economic parameters. Technical parameters include properties such as efficiencies, regional eligibility (i.e., whether a technology may be built in a given region, for example hydropower only at existing sites and liquefaction only at port nodes), and maximum operation rates. Economic parameters specify details like capital expenditure (CAPEX) and operating expenditure (OPEX). Region-specific parameters can also be defined, enabling localized customization of the optimization. The framework optimizes the expansion and operation of these components for each modeled region, minimizing the total annual cost (TAC) of the system. This process determines the cost-optimal technology portfolio for the selected system design. A detailed description of the objective functions and constraints introduced by each component class is provided in Welder et al.[47].

To build the energy system model for Western Africa, the spatial scope of the region must be defined first. Previous modeling approaches discussed in the Introduction have often used the existing power grid as the basis for spatial resolution, creating Voronoi polygons around high-voltage grid points under the assumption that these nodes represent the primary consumption locations. However, this method is unsuitable for the regions under study due to the uneven development of power grids across countries and the significant proportion of the population that lacks access to electricity. These "latent" demand centers would not be captured adequately by focusing solely on high-voltage grid nodes. A more consistent and inclusive approach involves using administrative boundaries defined by local authorities, which provide a reliable and standardized spatial framework. The Global Administrative Areas (GADM) database[31] from the University of California, Berkeley offers a consistent classification of national and sub-national boundaries. For this study, the spatial resolution is set to administrative level 1 (GID_1), the sub-national administrative unit defined by the GADM dataset, ensuring compatibility across the entire study region. This resulted in 198 nodes in Western Africa (186 GADM Level 1 regions and 12 dedicated port nodes representing selected export harbors).

All underlying renewable generation and demand time series are compiled at native hourly resolution (8,760 time steps per year), essential for capturing the variability and volatility of renewable energy sources[48]. To keep the resulting optimization problem, with 198 nodes, seven demand configurations, and 21 transmission levels per configuration, computationally tractable, these hourly time series are aggregated for the optimization itself using time series aggregation (TSAM)[49–51] into 25 typical days with 12 intra-day segments. The number of typical days and segments was selected through systematic root-mean-square-error analysis across all input time series, balancing computational feasibility against the loss of temporal detail, such that the aggregated resolution retains the essential variability of the original hourly data.

### *Exogenous energy demand assumptions*

To assess the spatial distribution of future electricity and hydrogen demand across major consumer sectors—household, commercial, industrial, and transport—we draw on projections from the Net Zero 2050 scenario of the NGFS Scenario Database[4]. These sector-specific projections, provided at the national level, form the foundation for estimating regional energy needs.

Given the lack of spatially disaggregated demand data in many African countries, a top-down disaggregation approach was employed. National-level demand was allocated to subnational (GID_1) regions using sector-specific distribution keys, selected to approximate regional consumption patterns while maintaining consistency with available data. This methodology enables a spatially differentiated representation of energy demand, which is critical for evaluating the benefits of regional cooperation in energy planning. The distribution key applied to each sector is described below.

- Household and Commercial Sectors: Regional allocation was based on a weighted combination of population distribution[52] and night-time light intensity[53], capturing both demographic and economic activity indicators.
- Industrial Sector: Demand was distributed using regional shares of $CO_2$ emissions from manufacturing, derived from the EDGAR[54] database. Emissions from the following activities were considered: chemical production, non-metallic minerals, iron and steel, non-ferrous metals, and combustion-related manufacturing processes.
- Transport Sector: Demand was allocated using regional road network density[55], incorporating all road classifications (highways to local roads), as a proxy for transport energy needs.

Each sector’s demand was mapped separately according to its relevant indicator, and regional totals were computed by aggregating demand across sectors.

Due to the absence of regionally specific load curves for most African countries, national-level load profiles were applied uniformly across regions. These load curves were sourced from a combination of literature and stakeholder workshops under the H2Atlas Africa Project. Data from Adeoye et al.[56] were used for Western Africa. All profiles, originally corresponding to years between 2015 and 2020, were standardized to Coordinated Universal Time (UTC).

To project demand to 2050, the temporal shape of the power load curves was assumed to remain constant, with regional demand scaled proportionally to match sectoral growth projections. This assumption reflects the persistence of daily and seasonal usage patterns across consumer sectors. For hydrogen, a flat load profile was assumed due to its flexible production and storage characteristics, and the absence of strong intraday demand variation in its primary consumption sectors—industry and transport.

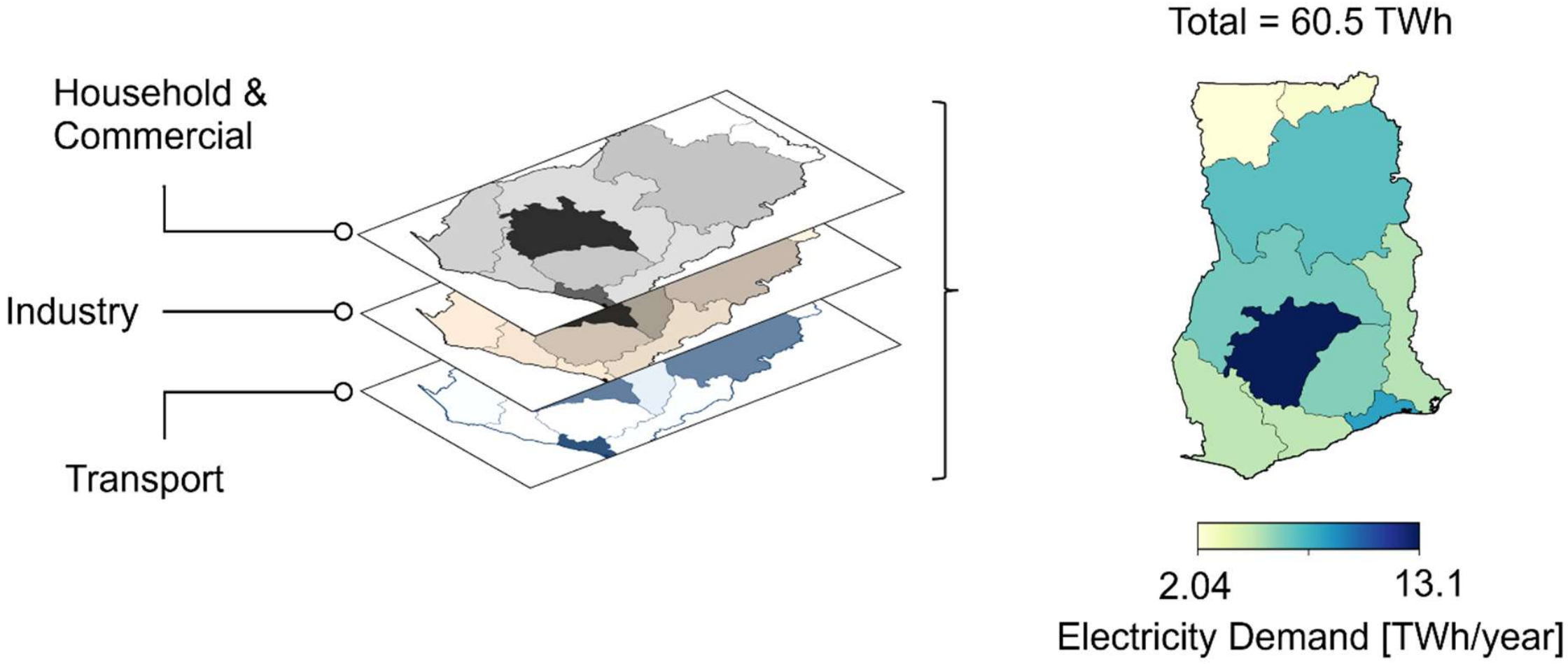

*Figure 8 Top-down disaggregation of national 2050 electricity demand to GADM Level 1 regions, illustrated for Ghana. Household and commercial demand is allocated using population and night-time light intensity, industrial demand using manufacturing $CO_2$ emissions, and transport demand using road density; the sectoral layers are summed to regional totals (right).*

### *Technology and cost assumptions*

This study is based on technology and cost projections for the year 2050, consistent with long-term decarbonization objectives and net-zero targets. The techno-economic assumptions span a broad range of technologies involved in electricity generation, hydrogen production and conversion, storage systems (both short- and long-term), and transmission infrastructure for both electricity and hydrogen. For overnight capital costs, utility-scale open-field photovoltaic systems are assumed at 320 €/kWe, while lithium-ion battery systems are projected at 131.33 €/kW[57–59]. Onshore wind installations are estimated at 1,000 €/kW[57,60,61]. For hydrogen-related technologies, proton exchange membrane (PEM) electrolyzers are assumed at 350 €/kWe. Solid oxide fuel cells (SOFC) and PEM fuel cells are projected at 1,000 €/kWe and 1,210 €/kWe, respectively[58,59,62]. A complete, referenced list of techno-economic parameters, including assumed conversion efficiencies and system performance characteristics, is provided in Tables S4–S6 of the Supplementary Information.

### *Energy supply, conversion and storage*

The renewable electricity supply in this model includes onshore wind power, open-field photovoltaic (PV) systems, and hydropower plants, specifically those based on existing run-of-river and reservoir systems. These technologies were chosen to support a scenario that relies entirely on renewable energy, excluding all fossil fuels and biomass. The decision to exclude biomass is based on concerns regarding its limited availability in certain regions, land-use conflicts, and competition with food production. Additionally, only currently operational hydropower plants were included due to environmental sensitivities, susceptibility to climate variability, and the ecological impacts associated with new large-scale hydro projects[10].

The theoretical maximum potentials for wind and solar technologies were determined through a comprehensive land eligibility analysis[63] developed during the H2Atlas-Africa project (https://www.h2atlas.de/en/) and described in detail in Ishmam et al.[64] and Winkler et al.[45]. This analysis applied 33 geospatial constraints, which encompassed topographical, environmental, social, and economic factors, to identify suitable land for the deployment of renewable energy. To ensure that the findings were regionally relevant, stakeholder input was integrated through dedicated workshops with local communities, national agencies, and international partners.

Hourly time series and spatially resolved cost estimates were generated using the RESKit toolkit[65,66], which utilized historical weather data from ERA5. These datasets formed the foundation for location-specific profiles of solar irradiance and wind speeds across Sub-Saharan Africa. The resulting layers of renewable energy potential are both spatially and temporally detailed and served as essential inputs for the energy system model. Additional methodological details and data validation can be found in Ishmam et al. (2024)[64] and Winkler et al. (2025)[45].

Hydrogen conversion is modeled via polymer electrolyte membrane (PEM) electrolyzers, selected over alkaline electrolyzers for their higher efficiency, compact design, and faster response time, better suited to integration with variable renewable supply. Reconversion to electricity is represented via hydrogen gas turbines, hydrogen combined-cycle power plants, PEM fuel cells, and solid oxide fuel cells[58,59,62], allowing the model to select the most cost-effective dispatchable technology at each node; PEM and solid oxide fuel cells offer higher efficiency at higher investment and operating cost relative to gas turbines and combined-cycle plants. Energy storage is represented via three technologies: lithium-ion batteries for short-duration balancing (roundtrip efficiency 90.25%, 15-year lifetime), and gaseous and liquid hydrogen storage for longer-duration balancing[57–59], the former offering lower investment cost and longer lifetime (40 years) at the expense of round-trip efficiency due to reconversion losses.

### *Transmission networks*

The model represents inter-regional energy exchange via three transmission modes:

i. **electricity grids** for long-distance power transfer,
ii. **onshore hydrogen pipelines** for gaseous hydrogen transport, and
iii. **$LH_2$ shipping** for intercontinental hydrogen trade.

Existing electricity transmission grid data was derived from OpenStreetMap (OSM) geospatial data[67], which was filtered and processed into a topological high-voltage network. Substations were treated as network nodes and transmission lines as edges, with attributes such as voltage level and conductor configuration informing existing capacity estimates. The alternating current (AC) grid was aggregated to regional nodes, preserving major interconnections between West African countries. Transmission expansion was modeled both along existing and non-existing corridors and potential new connections were identified from spatial adjacency (straight-line distances between region centroids multiplied by a detour factor of 1.25). Both high-voltage alternating current (HVAC) and high-voltage direct current (HVDC) technologies were included, with HVDC links incurring a fixed converter loss but no line losses.

Hydrogen transmission between regions was modeled via dedicated onshore pipelines. Potential routes followed regional adjacency, with lengths adjusted by a detour factor of 1.4 to approximate realistic routing constraints. Only new pipelines were considered; retrofitting of natural gas pipelines was excluded due to uncertain suitability and data availability. Pipeline capacity could be expanded freely in the optimization, subject to cost and routing constraints.

Liquid hydrogen ($LH_2$) shipping was included to represent offshore and long-distance hydrogen trade. Major export ports were identified for each coastal country based on existing container handling capacity (one port per country, 12 in total); the model decides endogenously at which of these ports liquefaction and export capacity are built. Shipping distances from these ports to the Port of Hamburg, used as a representative European import hub, determine shipping costs. An export demand of 893 TWh/a (LHV) is imposed at Hamburg in all export scenarios. $LH_2$ carriers were assumed to operate with hydrogen-fueled engines, incorporating loading/unloading times and boil-off losses.

Full techno-economic parameters, cost assumptions, and routing adjustments for all transmission modes are provided in the Supplemental Information (Tables S7–S9).

### *Scenarios Modeled*

In order to explore the impact of different energy demands on the energy systems design, seven different scenarios of demand are modeled. The scenarios are designed based on the possible combinations of domestic electricity demand, domestic hydrogen demand, and export hydrogen demand supply. Figure 9 summarizes the scenarios modeled and introduces the shorthand names used throughout the article.

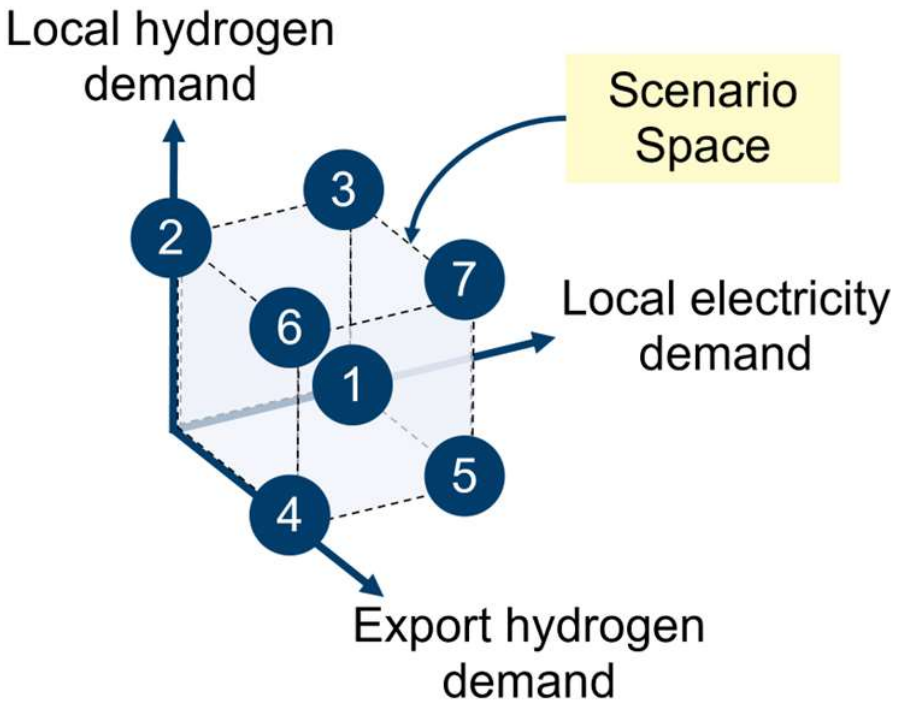

(a)

| Scenario Name | | Demand Supplied |
| --- | --- | --- |
| $\boldsymbol{Elec}_{domestic}$ | 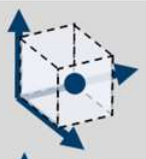 | Local electricity demand |
| $\boldsymbol{GH}_{\mathbf{2},domestic}$ | 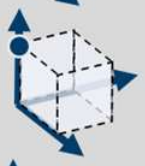 | Local hydrogen demand |
| $\boldsymbol{Elec}_{domestic}+\boldsymbol{GH}_{\mathbf{2},domestic}$ | 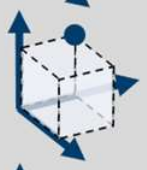 | Local electricity and hydrogen demand |
| $\boldsymbol{LH}_{\mathbf{2},export}$ | 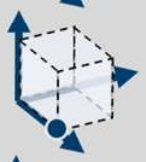 | Export hydrogen demand |
| $\boldsymbol{GH}_{\mathbf{2},domestic}+\boldsymbol{LH}_{\mathbf{2},export}$ | 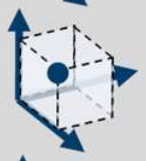 | Local hydrogen and export hydrogen demand |
| $\boldsymbol{Elec}_{domestic}+\boldsymbol{LH}_{\mathbf{2},export}$ | 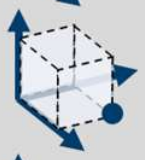 | Local electricity and export hydrogen demand |
| $\boldsymbol{Elec}_{domestic}+\boldsymbol{GH}_{\mathbf{2},domestic}+\boldsymbol{LH}_{\mathbf{2},export}$ | 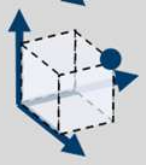 | Local electricity, local hydrogen and export hydrogen demand |

(b)

*Figure 9 Overview of modeled scenarios. (a) Scenario space spanned by domestic electricity, domestic hydrogen, and export hydrogen demand. (b) Scenario names, their position in the scenario space, and the demand supplied in each scenario.*

The seven scenarios span the full range from purely domestic configurations, in which a country's energy system serves only its own population, to fully export-oriented configurations in which international hydrogen demand drives the majority of infrastructure deployment. The combinatorial structure allows the contribution of each demand component to be isolated: comparing Scenario 1 and Scenario 3, for instance, isolates the effect of adding domestic hydrogen demand to an electricity-only system, while comparing Scenario 4 and Scenario 7 reveals the additional infrastructure burden imposed by domestic demand obligations on an export-oriented system. All seven scenarios were optimized. The main text focuses on Scenarios 1, 3, and 7, which add one demand component at a time to domestic electricity supply and together capture the mechanisms observed across all configurations; results for the remaining four scenarios are summarized in Note S1 of the Supplementary Information.

Domestic hydrogen demand adds only a modest increment to overall system scale: total annual electricity demand amounts to approximately 1,137,689 GWh, while domestic hydrogen demand corresponds to approximately 77,392 GWh, less than 10% of electricity demand, so the electricity system remains the dominant driver of infrastructure deployment and regional specialization in Scenario 3, as in the electricity-only Scenario 1.

### ***Cross-border transmission constraints and cost allocation***

Within each scenario, the value of cooperation is evaluated by systematically varying cross-border transmission. First, the scenario is solved without any cross-border constraint; the resulting cost-optimal interconnector capacities define the 100% cooperation level. Second, the permissible capacity of every cross-border link is reduced in steps of 5% of this optimum down to 0%, and the model is re-optimized at each step. Only cross-border links are constrained. Within-country transmission capacity is fixed at the level obtained in the unconstrained solution and serves as a lower bound at all constraint levels, with further domestic expansion still allowed; cost differences between constraint levels therefore reflect changes in cross-border integration rather than simultaneous restructuring of domestic grids. As a consequence, the 0% case represents the absence of cross-border exchange rather than full autarky, and in export scenarios, hydrogen exports to Europe continue at all levels. Because constraint levels are defined relative to each scenario’s own optimum, absolute interconnector capacities at a given percentage are not comparable across scenarios. The cost benefit of cooperation ($\Delta C$) is the difference in total annual system cost between the last feasible constraint level and the unconstrained case.

**Capacity-constrained configuration.** To test whether export-driven capacity expansion can be avoided by system design, a capacity-constrained variant caps each country's installable electricity generation capacity at the level obtained at 0% cross-border transmission in the same scenario, while transmission, storage, and other flexibility options remain unconstrained. The variant is solved at 100% cross-border transmission and compared with the isolated and the unconstrained cooperative solutions; per-country results are given in Note S2 of the Supplementary Information.

**Energy flow-based cost compensation.** Under location-based accounting, the annualized cost of every asset is attributed to the country in which it is installed. Flow-based compensation instead lets financial responsibility follow energy flows, so that importing countries bear part of the cost of the infrastructure that supplies them; it leaves the optimized system unchanged and acts only on cost attribution. The procedure starts from each country's location-based system cost, which includes generation, storage, electrolysis, and conversion assets. Electrolyzers are treated as generation-side assets, and hydrogen flows enter the bilateral flow matrix as electricity equivalents, so that both carriers are treated consistently. The allocation uses gross directed annual flows between country pairs rather than net flows, so that transit countries, which receive energy from one neighbor and forward part of it to another, pass on the corresponding cost contributions.

Costs are allocated iteratively. For each country, the cost basis is its own location-based cost plus the costs inherited from its suppliers, priced at each supplier's export cost rate. Dividing this cost basis by the energy available in the country (domestic generation plus imports) yields a blended unit cost, which is capped at the country's unit cost at 0% cross-border transmission. The part of the cost basis not recovered from domestic demand at this capped unit cost is passed on to importing countries as the country's export cost rate, which enters its trading partners' cost bases in the next iteration; the procedure is repeated until export cost rates converge. Total regional cost is conserved. Because the cooperative system is cheaper than the sum of the isolated national systems, the cap can be met for all countries simultaneously, so that no country's adjusted cost exceeds its stand-alone cost. Guinea, which has no feasible system at 0% cross-border transmission, enters the procedure without a cap. A simpler allocation in proportion to domestic demand was also tested but leaves countries with below-average stand-alone unit costs worse off than in isolation, and was therefore not used.

Compensation is evaluated at the transmission level at which 80% of the cooperation benefit is realized, i.e., 55% cross-border transmission in the electricity-only scenario and 65% in the two hydrogen scenarios. In the reference scenario, hydrogen exports to Europe continue at 0% cross-border transmission, so its isolated solution includes export-serving infrastructure and cannot serve as a domestic baseline. The domestic cost baseline, generation, and demand are therefore taken from the scenario with added domestic hydrogen demand at 0% cross-border transmission, and the European import node enters the procedure as an additional sink without a cap.

Sustainable national investment capacity is estimated by applying each country’s historical share of GDP spent on power infrastructure[7] to its projected 2050 GDP (USD2010, purchasing power parity) under the NGFS Net Zero 2050 scenario[4]. For comparison with model costs, USD values are converted to EUR at 1.08 USD/EUR, the approximate average exchange rate of 2023–2024; because the GDP projections are expressed in purchasing power parity terms, the resulting ratios are approximate.

# RESOURCE AVAILABILITY

## *Lead contact*

Requests for further information and resources should be directed to and will be fulfilled by the corresponding author, Christoph Winkler (c.winkler@fz-juelich.de).

## *Materials availability*

This study did not generate new unique materials.

## *Data and code availability*

- The renewable energy potential and land eligibility datasets underlying this study are documented and publicly available via Ishmam et al.[64] and Winkler et al.[45]. Demand time-series data are sourced from Adeoye et al.[56] and are available directly from the original publication; redistribution of these files is restricted by the original source's terms.
- The ETHOS.FINE model instances used in this study (147 optimized instances covering all seven demand scenarios and 21 cross-border transmission levels), including the processed input data required for model setup and the corresponding optimization results, have been deposited on Zenodo under a CC BY 4.0 license and are publicly available as of the date of publication: https://doi.org/10.5281/zenodo.25194710.
- The source code of the ETHOS.FINE framework is available on GitHub[29,30]. For this study, version 2.3.2 was used.
- This paper does not report original code.
- Any additional information required to reanalyze the data reported in this paper is available from the lead contact upon request.

## ACKNOWLEDGMENTS

This work received primary support from the Helmholtz Association through the Joint Initiative "Energy System 2050: A Contribution of the Research Field Energy" and the program "Energy System Design". Additionally, parts of this work were supported by the H2Atlas-Africa project (03EW0001), funded by the German Federal Ministry of Research, Technology, and Space (BMFTR).

## AUTHOR CONTRIBUTIONS

Conceptualization, S.I. and H.H.; Methodology, S.I.; Software, S.I.; Validation, S.I. and H.H.; Formal Analysis, S.I.; Investigation, S.I.; Data Curation, S.I.; Writing – Original Draft, S.I.; Writing – Review & Editing, S.I., H.H., and C.W.; Visualization, S.I.; Supervision, H.H.; Funding Acquisition, H.H., D.S., and J.L.

## DECLARATION OF INTERESTS

The authors declare no competing interests.

## DECLARATION OF GENERATIVE AI AND AI-ASSISTED TECHNOLOGIES

During the preparation of this work, the author(s) used Grammarly and DeepLWrite to perform grammar checks and improve sentence structure. Claude (Anthropic) was used to assist in revising the manuscript text in response to co-author comments. Additionally, GitHub Copilot and Claude Code were used to suggest code improvements during the development of the model. Following the use of these tools, the author(s) reviewed and edited the content as needed and take(s) full responsibility for the final content of the publication.

## SUPPLEMENTAL INFORMATION

**Document S1. Notes S1–S2, Figures S1–S19, and Tables S1–S9**

# REFERENCES

1. Falchetta, G., Pachauri, S., Parkinson, S. & Byers, E. A high-resolution gridded dataset to assess electrification in sub-Saharan Africa. *Sci. Data* **6**, 110 (2019).
2. UN DESA. *World Population Prospects 2024: Summary of Results*. (2024).
3. Richters, O. *et al.* NGFS Climate Scenarios Database: Technical Documentation V3. 1. (2022).
4. Richters, O. *et al.* NGFS Climate Scenarios Data Set. Zenodo https://doi.org/10.5281/zenodo.7085758 (2022).
5. Economic Community of West African States (ECOWAS) & ECOWAS Centre for Renewable Energy and Energy Efficiency (ECREEE). *ECOWAS Green Hydrogen Policy and Strategy Framework*. https://wascal.org (2023).
6. United Nations Statistics Division. UNSD – Energy Balance. (2020).
7. Eberhard, A., Rosnes, O., Shkaratan, M. & Vennemo, H. *Africa’s Power Infrastructure: Investment, Integration, Efficiency*. (World Bank, Washington, DC, 2011). doi:10.1596/978-0-8213-8455-8.
8. Adeoye, O. & Spataru, C. Sustainable development of the West African Power Pool: Increasing solar energy integration and regional electricity trade. *Energy Sustain. Dev.* **45**, 124–134 (2018).
9. Schlachtberger, D. P., Brown, T., Schramm, S. & Greiner, M. The benefits of cooperation in a highly renewable European electricity network. *Energy* **134**, 469–481 (2017).
10. Chowdhury, A. F. M. K. *et al.* Enabling a low-carbon electricity system for Southern Africa. *Joule* **6**, 1826–1844 (2022).
11. Tambari, I. T., Dioha, M. O. & Failler, P. Renewable energy scenarios for sustainable electricity supply in Nigeria. *Energy Clim. Change* **1**, 100017 (2020).
12. Agyei-Sakyi, M., Shao, Y., Amos, O. & Marymargaret, A. Determinants of Electricity Consumption and Volatility-Driven Innovative Roadmaps to One Hundred Percent Renewables for Top Consuming Nations in Africa. *Sustainability* **13**, 6239 (2021).
13. Akuru, U. B., Onukwube, I. E., Okoro, O. I. & Obe, E. S. Towards 100% renewable energy in Nigeria. *Renew. Sustain. Energy Rev.* **71**, 943–953 (2017).
14. Oyewo, A. S., Aghahosseini, A., Bogdanov, D. & Breyer, C. Pathways to a fully sustainable electricity supply for Nigeria in the mid-term future. *Energy Convers. Manag.* **178**, 44–64 (2018).
15. Mensah, T. N. O., Oyewo, A. S. & Breyer, C. The role of biomass in sub-Saharan Africa’s fully renewable power sector – The case of Ghana. *Renew. Energy* **173**, 297–317 (2021).

16. Pombo, D. V., Martinez-Rico, J. & Marczinkowski, H. M. Towards 100% renewable islands in 2040 via generation expansion planning: The case of São Vicente, Cape Verde. *Appl. Energy* **315**, 118869 (2022).

17. Khalili, S. & Breyer, C. Review on 100% Renewable Energy System Analyses—A Bibliometric Perspective. *IEEE Access* **10**, 125792–125834 (2022).

18. Oyewo, A. S., Aghahosseini, A., Ram, M. & Breyer, C. Transition towards decarbonised power systems and its socio-economic impacts in West Africa. *Renew. Energy* **154**, 1092–1112 (2020).

19. Sterl, S. *et al.* Smart renewable electricity portfolios in West Africa. *Nat. Sustain.* **3**, 710–719 (2020).

20. Bussar, C. *et al.* Optimal Allocation and Capacity of Energy Storage Systems in a Future European Power System with 100% Renewable Energy Generation. *Energy Procedia* **46**, 40–47 (2014).

21. Bussar, C. *et al.* Large-scale integration of renewable energies and impact on storage demand in a European renewable power system of 2050—Sensitivity study. *J. Energy Storage* **6**, 1–10 (2016).

22. Sterl, S., Fadly, D., Liersch, S., Koch, H. & Thiery, W. Linking solar and wind power in eastern Africa with operation of the Grand Ethiopian Renaissance Dam. *Nat. Energy* **6**, 407–418 (2021).

23. Oyewo, A. S., Bogdanov, D., Aghahosseini, A., Mensah, T. N. O. & Breyer, C. Contextualizing the scope, scale, and speed of energy pathways toward sustainable development in Africa. *iScience* **25**, 104965 (2022).

24. Mulugetta, Y. *et al.* Africa needs context-relevant evidence to shape its clean energy future. *Nat. Energy* **7**, 1015–1022 (2022).

25. Wu, G. C. *et al.* Strategic siting and regional grid interconnections key to low-carbon futures in African countries. *Proc. Natl. Acad. Sci. U. S. A.* **114**, E3004–E3012 (2017).

26. Neumann, F., Zeyen, E., Victoria, M. & Brown, T. The potential role of a hydrogen network in Europe. *Joule* **7**, 1793–1817 (2023).

27. Brown, T., Schlachtberger, D., Kies, A., Schramm, S. & Greiner, M. Synergies of sector coupling and transmission reinforcement in a cost-optimised, highly renewable European energy system. *Energy* **160**, 720–739 (2018).

28. Caglayan, D. G. A robust design of a renewable European energy system encompassing a hydrogen infrastructure.

29. Klütz, T. *et al.* Ethos. fine: A framework for integrated energy system assessment. *J. Open Source Softw.* **10**, 6274 (2025).

30. FINE. FZJ-IEK3-VSA/FINE: 2.3.2. (2024).

31. Hijmans, R., Garcia, N. & Wieczorek, J. GADM: database of global administrative areas, version 3.6. *GADM Maps Data* (2018).
32. International Energy Agency (IEA). *Special Report on Solar PV Global Supply Chains*. https://www.iea.org/reports/solar-pv-global-supply-chains (2022) doi:10.1787/9e8b0121-en.
33. Global Wind Energy Council (GWEC). *Global Wind Report 2026*. https://www.gwec.net/reports/globalwindreport (2026).
34. Economic Community of West African States (ECOWAS) & West African Power Pool (WAPP). WAPP Signs Contract with Banque Atlantique to Establish the Clearing Bank for the Regional Electricity Market. (2026).
35. European Commission. *EU–Africa: Global Gateway Investment Package*. https://international-partnerships.ec.europa.eu/policies/global-gateway/initiatives-sub-saharan-africa/eu-africa-global-gateway-investment-package_en (2022).
36. Government of the Republic of Senegal & International Partners Group (France, Germany, United Kingdom, Canada, and European Union). Political Declaration on a Just Energy Transition Partnership with Senegal. (2023).
37. Kim, T.-Y. *et al.* The role of critical minerals in clean energy transitions. *Int. Energy Agency Wash. DC USA* 70–71 (2021).
38. Saunders, P. J. *Land Use Requirements of Solar and Wind Power Generation: Understanding a Decade of Academic Research*. https://innovationreform.org/wp-content/uploads/2023/11/1909-Energy-Reform-Land-Use-Requirements_digital.pdf (2020).
39. International Renewable Energy Agency (IRENA) & International Labour Organization (ILO). *Renewable Energy and Jobs: Annual Review 2023*. https://www.irena.org/Publications/2023/Sep/Renewable-energy-and-jobs-Annual-review-2023 (2023).
40. ECOWAS Commission. Press Statement: Withdrawal of Burkina Faso, the Republic of Mali and the Republic of Niger from ECOWAS. (2025).
41. World Bank. *Restructuring Paper on a Proposed Project Restructuring of North Core/Dorsale Nord Regional Power Interconnector Project (P162933)*. (2025).
42. International Monetary Fund. *Regional Economic Outlook, October 2019, Sub-Saharan Africa*. (International Monetary Fund, Washington, D.C, 2019). doi:10.5089/9781513514055.086.
43. *African Economic Outlook 2019*. (African Development Bank, Abidjan, 2019).

44. Agutu, C., Egli, F., Williams, N. J., Schmidt, T. S. & Steffen, B. Accounting for finance in electrification models for sub-Saharan Africa. *Nat. Energy* **7**, 631–641 (2022).

45. Winkler, C. *et al.* Participatory mapping of local green hydrogen cost-potentials in Sub-Saharan Africa. *Int. J. Hydrog. Energy* **112**, 289–321 (2025).

46. European Commission. Directorate General for Energy. & Fraunhofer Institute for Systems and Innovation Research. *METIS 3, Study S5: The Impact of Industry Transition on a CO2 Neutral European Energy System.* (Publications Office, LU, 2023).

47. Welder, L. *et al.* Spatio-temporal optimization of a future energy system for power-to-hydrogen applications in Germany. *Energy* **158**, 1130–1149 (2018).

48. Haydt, G., Leal, V., Pina, A. & Silva, C. A. The relevance of the energy resource dynamics in the mid/long-term energy planning models. *Renew. Energy* **36**, 3068–3074 (2011).

49. Hoffmann, M., Kotzur, L. & Stolten, D. The Pareto-optimal temporal aggregation of energy system models. *Appl. Energy* **315**, 119029 (2022).

50. Hoffmann, M. A. C. Temporal aggregation methods for energy system modeling.

51. Kotzur, L., Markewitz, P., Robinius, M. & Stolten, D. Impact of different time series aggregation methods on optimal energy system design. *Renew. Energy* **117**, 474–487 (2018).

52. Bondarenko, M., Kerr, D., Sorichetta, A., Tatem, A., & WorldPop. Census/projection-disaggregated gridded population datasets, adjusted to match the corresponding UNPD 2020 estimates, for 51 countries across sub-Saharan Africa using building footprints. (2020).

53. Elvidge, C. D., Zhizhin, M., Ghosh, T., Hsu, F.-C. & Taneja, J. Annual Time Series of Global VIIRS Nighttime Lights Derived from Monthly Averages: 2012 to 2019. *Remote Sens.* **13**, (2021).

54. Crippa, M., Guizzardi, D., Muntean, M., Schaaf, E. & Oreggioni, G. EDGAR v5.0 Global Air Pollutant Emissions. http://data.europa.eu/89h/377801af-b094-4943-8fdc-f79a7c0c2d19 (2019).

55. Meijer, J. R., Huijbregts, M. A. J., Schotten, K. C. G. J. & Schipper, A. M. Global patterns of current and future road infrastructure. *Environ. Res. Lett.* **13**, 064006 (2018).

56. Adeoye, O. & Spataru, C. Modelling and forecasting hourly electricity demand in West African countries. *Appl. Energy* **242**, 311–333 (2019).

57. Caglayan, D., Heinrichs, H. U., Robinius, M. & Stolten, D. *Robust Design of a Future 100% Renewable European Energy Supply System with Hydrogen Infrastructure*. https://www.preprints.org/manuscript/202010.0417/v1 (2020) doi:10.20944/preprints202010.0417.v1.

58. Groß, T. M., Kukla, P. & Stolten, D. Multiregionales Energiesystemmodell mit Fokus auf Infrastrukturen. (Forschungszentrum Jülich GmbH, Zentralbibliothek, Verlag, 2023).

59. Reuß, M. *et al.* Seasonal storage and alternative carriers: A flexible hydrogen supply chain model. *Appl. Energy* **200**, 290–302 (2017).

60. Ryberg, D. S. *et al.* The future of European onshore wind energy potential: Detailed distribution and simulation of advanced turbine designs. *Energy* **182**, 1222–1238 (2019).

61. IRENA. *Renewable Power Generation Costs in 2020*. https://www.irena.org/publications/2021/Jun/Renewable-Power-Costs-in-2020 (2021).

62. Welder, L., Stolten, D. & Görner, K. *Optimizing Cross-Linked Infrastructure for Future Energy Systems*. (2022).

63. Ryberg, D. S., Robinius, M. & Stolten, D. Evaluating Land Eligibility Constraints of Renewable Energy Sources in Europe. *Energies* **11**, 1246 (2018).

64. Ishmam, S. *et al.* Mapping local green hydrogen cost-potentials by a multidisciplinary approach. *Int. J. Hydrog. Energy* **87**, 1155–1170 (2024).

65. Ryberg, D. S. *et al.* The future of European onshore wind energy potential: Detailed distribution and simulation of advanced turbine designs. *Energy* **182**, 1222–1238 (2019).

66. RESKit. FZJ-IEK3-VSA/reskit: 0.3.0. GitHub (2024).

67. OpenStreetMap contributors. Planet dump retrieved from https://planet.osm.org. (2021).

## SCIENCE FOR SOCIETY

West African governments aim to expand electricity supply rapidly while decarbonizing, and several see green hydrogen exports to Europe as an economic opportunity. A key planning question is whether each country should build its own renewable energy system or cooperate with its neighbors through shared power lines and hydrogen pipelines. Using a detailed model of 15 West African countries in 2050, we find that cooperation saves about 9 billion euros per year and roughly halves the need for batteries, which reduces demand for critical minerals such as lithium and cobalt. Most of this saving can be captured with about two-thirds of the fully optimal cross-border grid, so interconnectors can be built step by step.

Cooperation changes where infrastructure is built: solar and wind parks and hydrogen production move from coastal countries such as Nigeria and Senegal to sunny and windy parts of Niger and Mali. Under current accounting rules, Niger would have to pay for infrastructure worth more than 20 times what it has historically invested in its power sector, although most of the energy is used by its neighbors and by European importers. We show that assigning costs according to who uses the energy can leave every country better off than going it alone. Regional institutions such as the West African Power Pool, and hydrogen buyers in Europe, can use these results to design fair cost-sharing agreements. Such agreements, together with measures that limit dependence on individual suppliers, matter as much for a successful energy transition in the region as the power lines themselves.

## HIGHLIGHTS

- Cross-border cooperation lowers Western Africa's 2050 system costs by ~9 bn EUR/year
- 80% of the cooperation benefit is reached at 65% of optimal cross-border capacity
- Generation and hydrogen production shift from coastal states to Niger and Mali
- Cross-border wind–solar balancing cuts battery storage needs by up to half

# Supplementary: The Value of Energy Cooperation in Renewable Energy Systems in Western Africa

Shitab Ishmam,[1,2] Christoph Winkler[1,2]*, Jochen Linßen[1], Detlef Stolten[2], Heidi Heinrichs[1,3]

[1]Forschungszentrum Jülich GmbH, Institute of Climate and Energy Systems – Jülich Systems Analysis (ICE-2), 52425 Jülich, Germany
[2]RWTH Aachen University, Chair for Fuel Cells, Faculty of Mechanical Engineering, 52062 Aachen, Germany
[3]University Siegen, Chair for Energy Systems Analysis, Department of Mechanical Engineering, 57076 Siegen, Germany

*Correspondence: c.winkler@fz-juelich.de

## ***Reference scenario: system costs and grid volumes***

*Table S1 Optimized total system costs for three different levels of cross-border transmission constraints in Western Africa (reference scenario; 10% is the most constrained feasible cross-border transmission level)*

| | Total annual cost (bn EUR/a) | | | Average system cost (EUR/MWh) | | |
|---|---|---|---|---|---|---|
| Cross-border transmission (%) | **10** | **65** | **100** | **10** | **65** | **100** |
| $GH_2$ pipelines | 2.85 | 2.91 | 2.87 | 1.01 | 1.04 | 1.03 |
| $GH_2$ storage | 4.87 | 4.15 | 4.02 | 1.73 | 1.48 | 1.44 |
| $H_2$ combined-cycle power plant | 0.00 | 0.01 | 0.00 | 0.00 | 0.00 | 0.00 |
| $H_2$ gas turbine | 0.36 | 0.62 | 0.55 | 0.13 | 0.22 | 0.20 |
| $H_2$ liquefaction | 28.9 | 29.4 | 29.4 | 10.3 | 10.5 | 10.5 |
| $LH_2$ shipping | 4.69 | 4.66 | 4.65 | 1.67 | 1.66 | 1.66 |
| $LH_2$ storage | 1.22 | 1.15 | 0.88 | 0.43 | 0.41 | 0.32 |
| Battery storage | 29.3 | 18.7 | 16.4 | 10.4 | 6.69 | 5.87 |
| HVAC onshore | 4.60 | 5.03 | 5.39 | 1.63 | 1.80 | 1.93 |
| HVAC onshore (existing) | 0.00 | 0.00 | 0.01 | 0.00 | 0.00 | 0.00 |
| HVDC offshore | 0.01 | 0.01 | 0.01 | 0.00 | 0.00 | 0.00 |
| HVDC onshore | 0.00 | 0.00 | 0.00 | 0.00 | 0.00 | 0.00 |
| Hydropower, conventional | 1.74 | 1.64 | 1.61 | 0.62 | 0.59 | 0.57 |
| Hydropower, run-of-river | 1.11 | 1.09 | 1.07 | 0.39 | 0.39 | 0.38 |
| Onshore wind | 7.47 | 21.6 | 25.5 | 2.65 | 7.71 | 9.10 |
| Open-field PV | 48.9 | 39.1 | 36.7 | 17.4 | 14.0 | 13.1 |
| PEM electrolyzer | 28.7 | 27.2 | 26.7 | 10.2 | 9.72 | 9.54 |
| PEM fuel cell | 0.00 | 0.00 | 0.00 | 0.00 | 0.00 | 0.00 |
| Solid oxide fuel cell | 0.01 | 0.00 | 0.00 | 0.00 | 0.00 | 0.00 |
| **Total** | **164.79** | **157.26** | **155.66** | **58.52** | **56.19** | **55.66** |

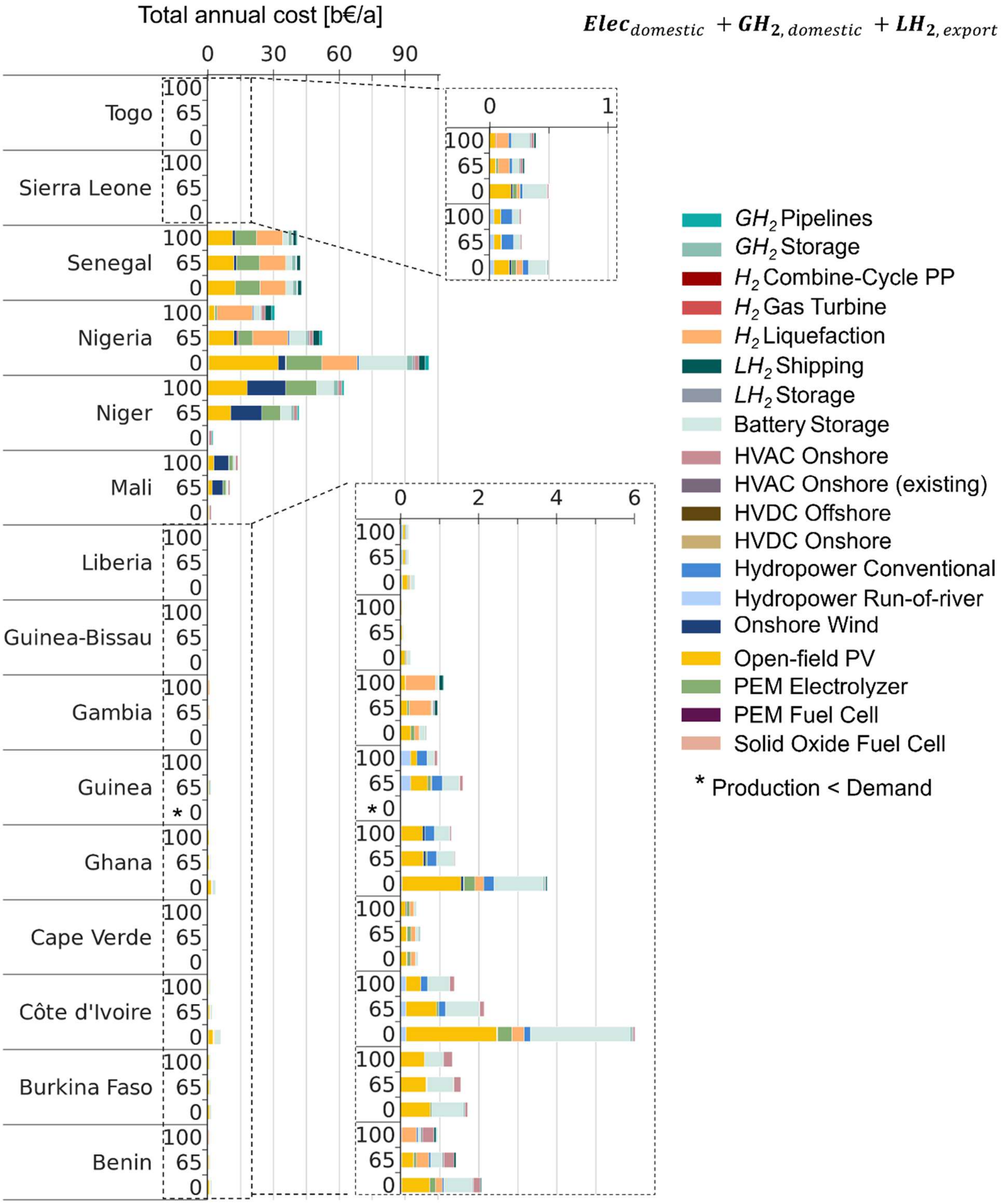

**Figure S1. Total annual infrastructure investment costs per country in Western Africa.** Reference scenario ($\mathrm{Elec}_{domestic} + \mathrm{GH}_{2,domestic} + \mathrm{LH}_{2,export}$), shown at 0%, 65% (80% cooperation benefit), and 100% cross-border transmission, broken down by system component.

Table S2 summarizes the transmission volumes behind the cost results in Table S1. At full cooperation, the electricity grid reaches approximately 160 TWkm, roughly nine times the existing grid volume of 18.2 TWkm, of which approximately 46 TWkm is cross-border capacity; the compromise grid at 65% cross-border transmission (approximately 149 TWkm) already secures 80% of the cooperation benefit. Gaseous hydrogen pipeline volumes remain nearly constant across transmission levels (approximately 173–176 TWkm).

*Table S2. Total transmission volumes for electricity and hydrogen grids at three levels of cross-border transmission constraints for Western Africa (Reference Scenario). 10% is the most constrained feasible cross-border transmission level; volumes count each physical link once*

| | Transmission Constraints | | |
|---|---|---|---|
| | **10%** | **65%** | **100%** |
| Cross-border Electricity Grid (TWkm) | 4.60 | 29.88 | 45.97 |
| Electricity Grid (total, incl. cross-border) (TWkm) | 136.6 | 149.0 | 159.5 |
| Electricity Grid (Existing) (TWkm) | 16.2 | 17.4 | 18.2 |
| Hydrogen Pipelines (total) ($TW_{H2,LHV}$km) | 172.7 | 176.2 | 173.7 |

### *Spatial distribution of infrastructure and per-unit production costs*

Figures S2–S6 complement the spatial and per-country results of the main text. Figure S2 labels the sub-national regions referred to in the main text, Figures S3 and S4 show the installed infrastructure in the electricity-only scenario and in the scenario with added domestic hydrogen demand, and Figures S5 and S6 show the corresponding per-country average electricity production costs.

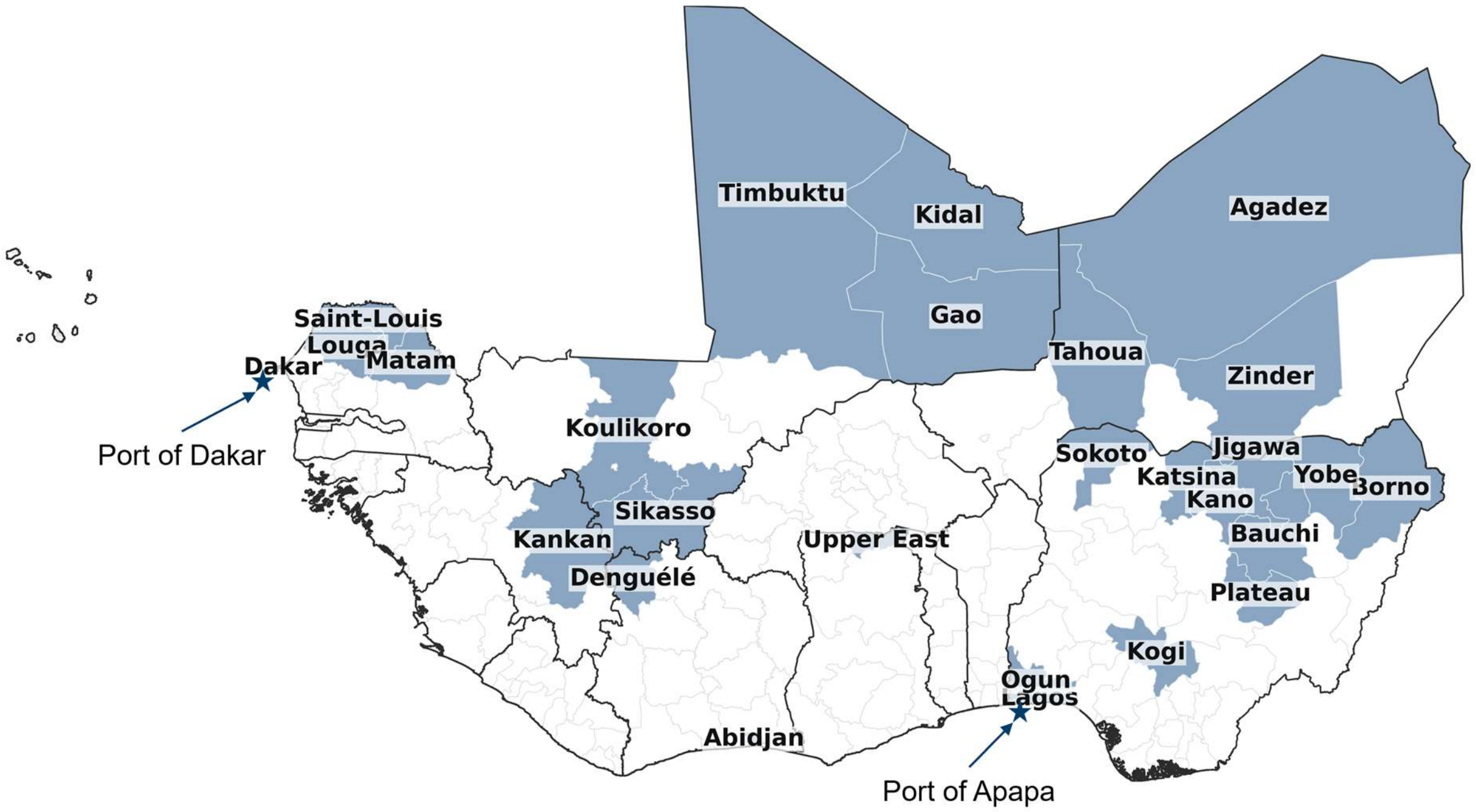

**Figure S2.** Sub-national (GADM Level 1) regions referred to in the main text. Stars mark the ports of Dakar (Senegal) and Apapa (Nigeria), which host the liquefaction and export terminals in the reference scenario.

In the electricity-only scenario (Figure S3), generation shifts from the coastal countries to Niger as cross-border transmission opens. At full cooperation, Niger's Zinder region becomes the main production center, with approximately 249 GW of photovoltaic capacity and 0.82 TWh of battery storage, while Agadez grows only to approximately 49 GW, because the pairing of wind resources with electrolyzer load that favors it in the reference scenario is absent.

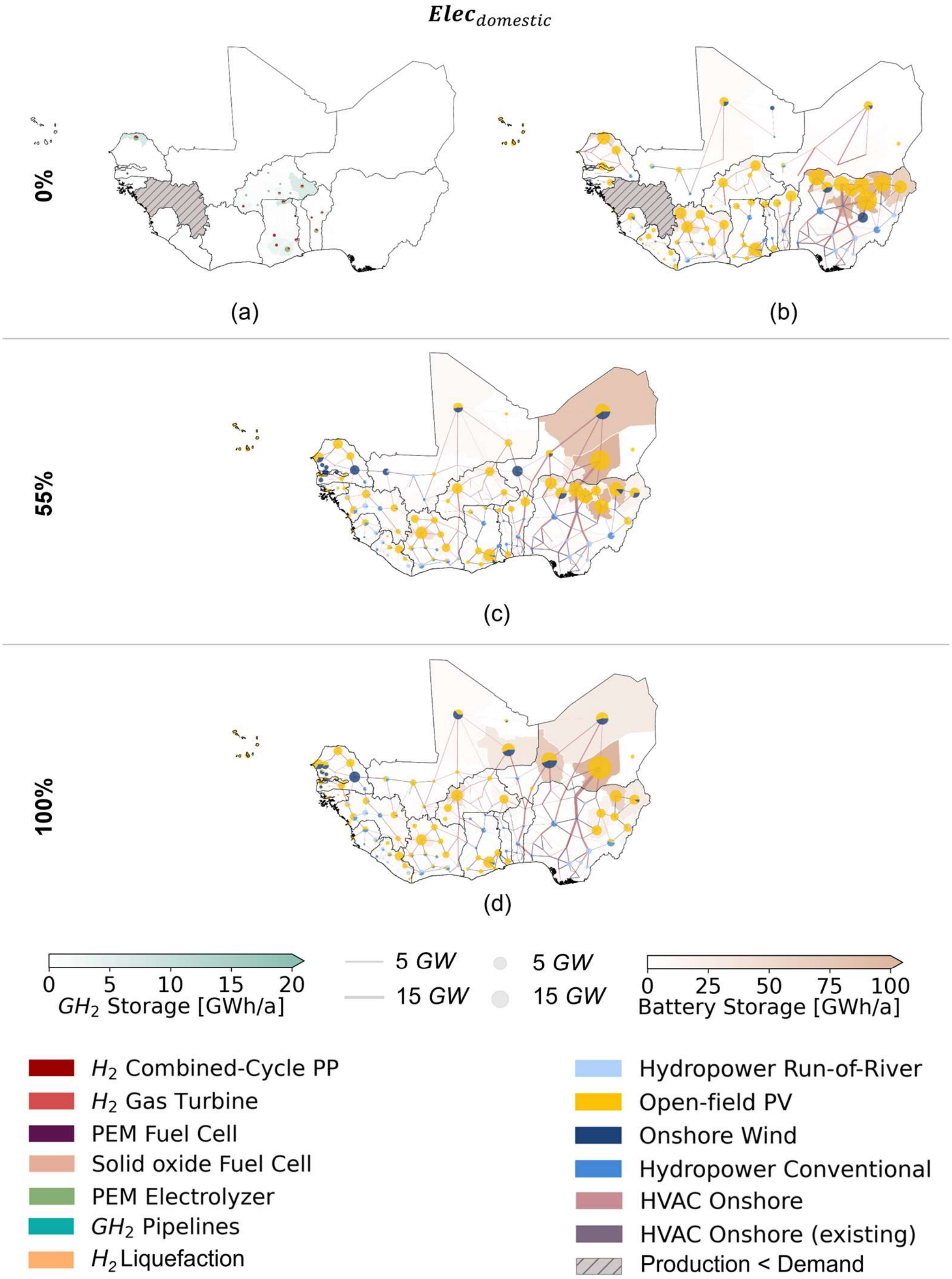

**Figure S3.** Spatial distribution of installed infrastructure in the electricity-only scenario (Elec domestic) at 0%, 55% (the transmission level at which 80% of the cooperation benefit is realized), and 100% cross-border transmission. Panel (a) shows hydrogen infrastructure at 0%; panels (b–d) show power infrastructure. Circle areas are proportional to installed capacity per sub-national region, and line widths correspond to optimized transfer capacity. Hatched areas mark countries whose isolated system cannot meet demand at 0% transmission.

With added domestic hydrogen demand (Figure S4), electricity generation and hydrogen production separate between two regions of Niger. At 65% cross-border transmission, Zinder hosts most of the photovoltaic capacity (approximately 173 GW), which mainly supplies neighboring countries, whereas most electrolysis (approximately 10 GW) is located in Agadez, where wind and solar resources combine.

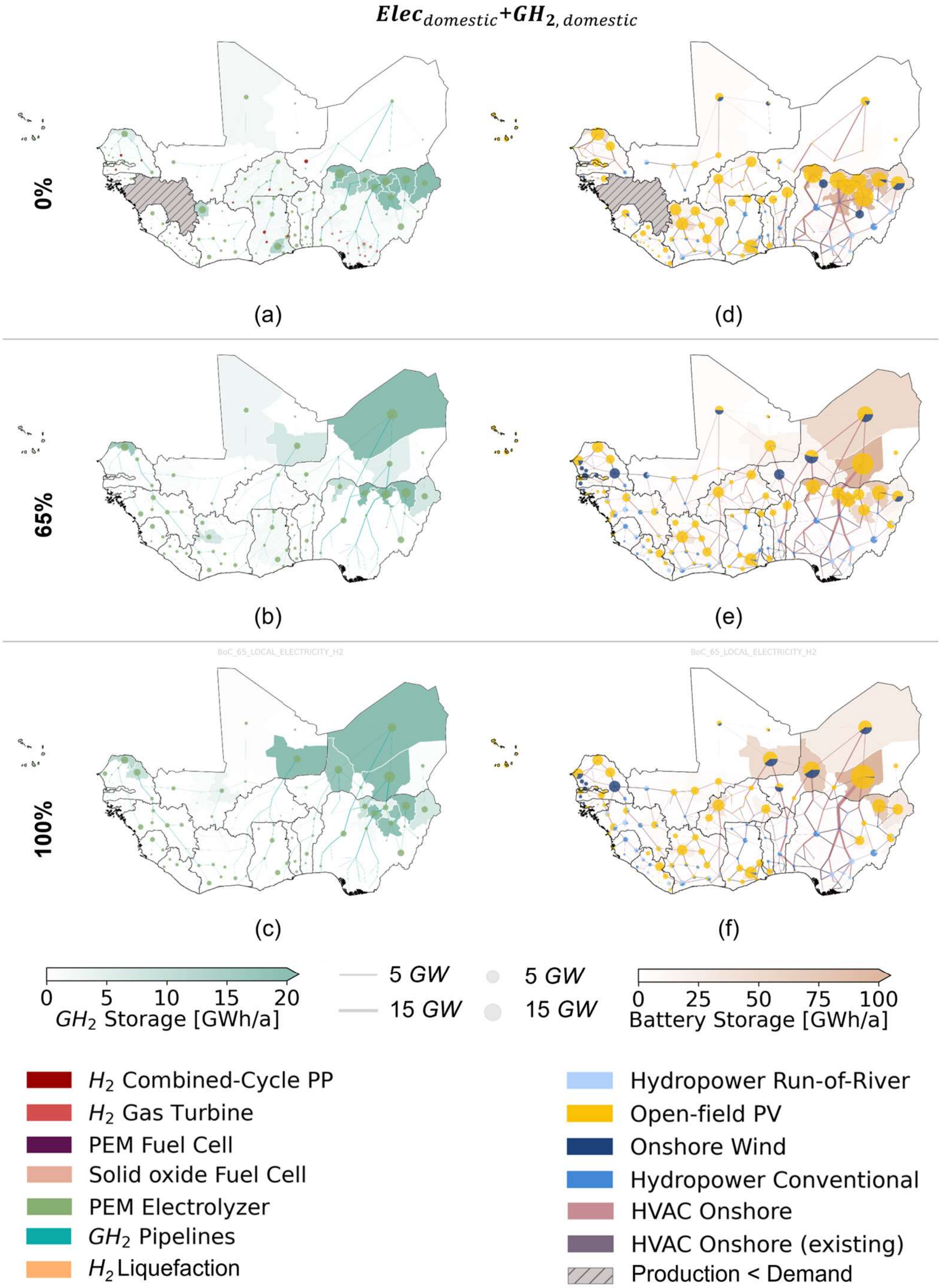

**Figure S4.** Spatial distribution of installed hydrogen (a–c) and power (d–f) infrastructure in the scenario with domestic electricity and hydrogen demand (Elec domestic + GH2, domestic) at 0%, 65% (80% of the cooperation benefit), and 100% cross-border transmission. Layout and symbols as in Figure 2 of the main text.

In the electricity-only scenario (Figure S5), export-oriented countries record higher average production costs as cooperation increases, because the export-serving assets are attributed to them: Senegal's average production cost rises from approximately 25 to 38 EUR/MWh and Mali's from approximately 33 to 34 EUR/MWh. On the import side, Benin's cost rises from approximately 23 to 67 EUR/MWh at full cooperation, as its remaining domestic capacity is dominated by hydropower retained for balancing, while Togo's rises only slightly, from approximately 23 to 25 EUR/MWh.

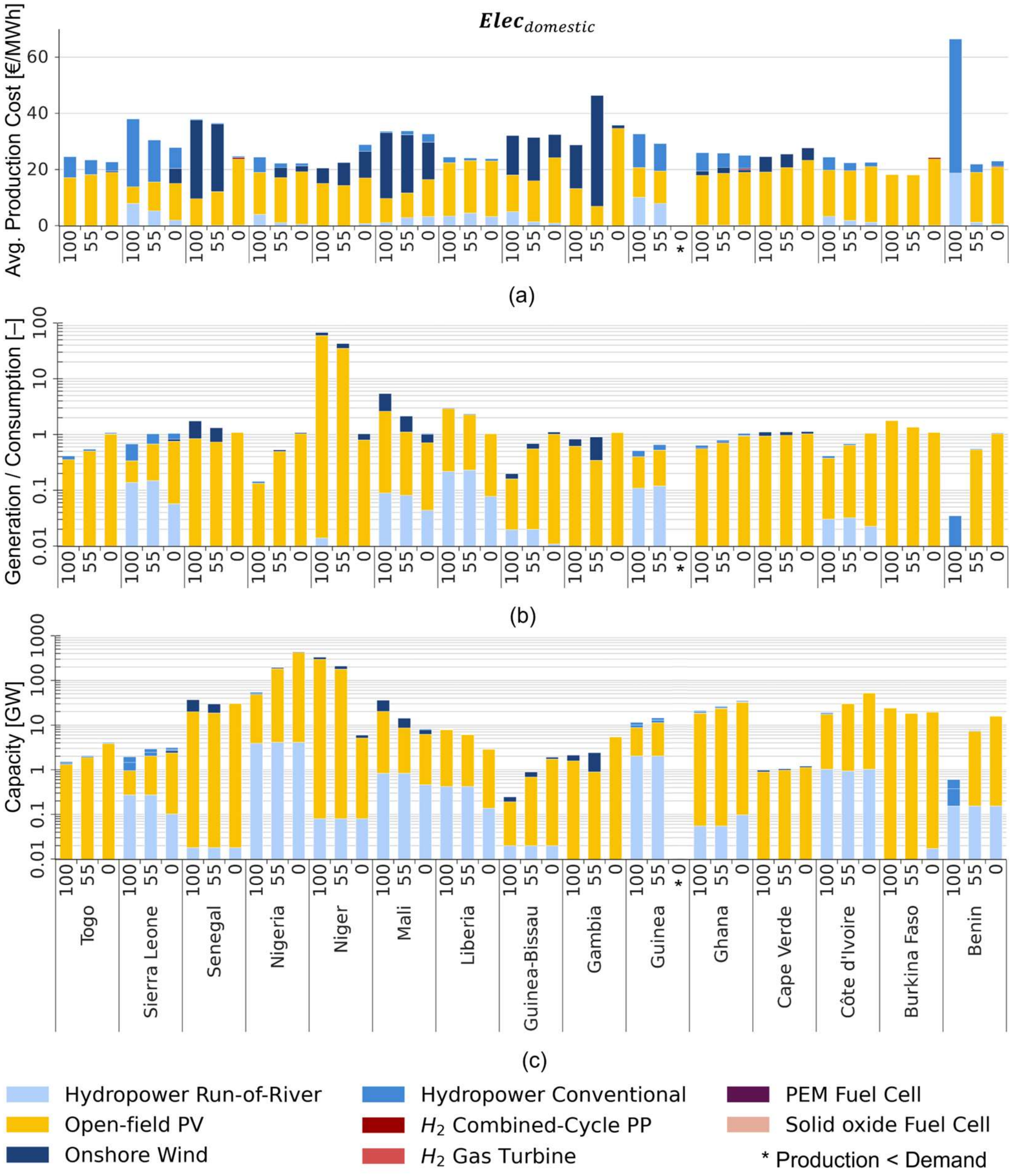

**Figure S5.** Electricity-only scenario: per-country weighted-average electricity production costs (a), electricity generation-to-consumption ratios (b), and installed generation capacity (c) at 0%, 55% (80% of the cooperation benefit), and 100% cross-border transmission. Guinea's isolated system is infeasible at 0% transmission (production < demand).

With added domestic hydrogen demand (Figure S6), Senegal's average production cost reaches approximately 35 EUR/MWh at full cooperation, compared with approximately 38 EUR/MWh in the electricity-only scenario, because domestic electrolysis adds about 7 GW of low-cost photovoltaics in Senegal (about 10 GW in Mali). Mali shows no production cost increase in this scenario.

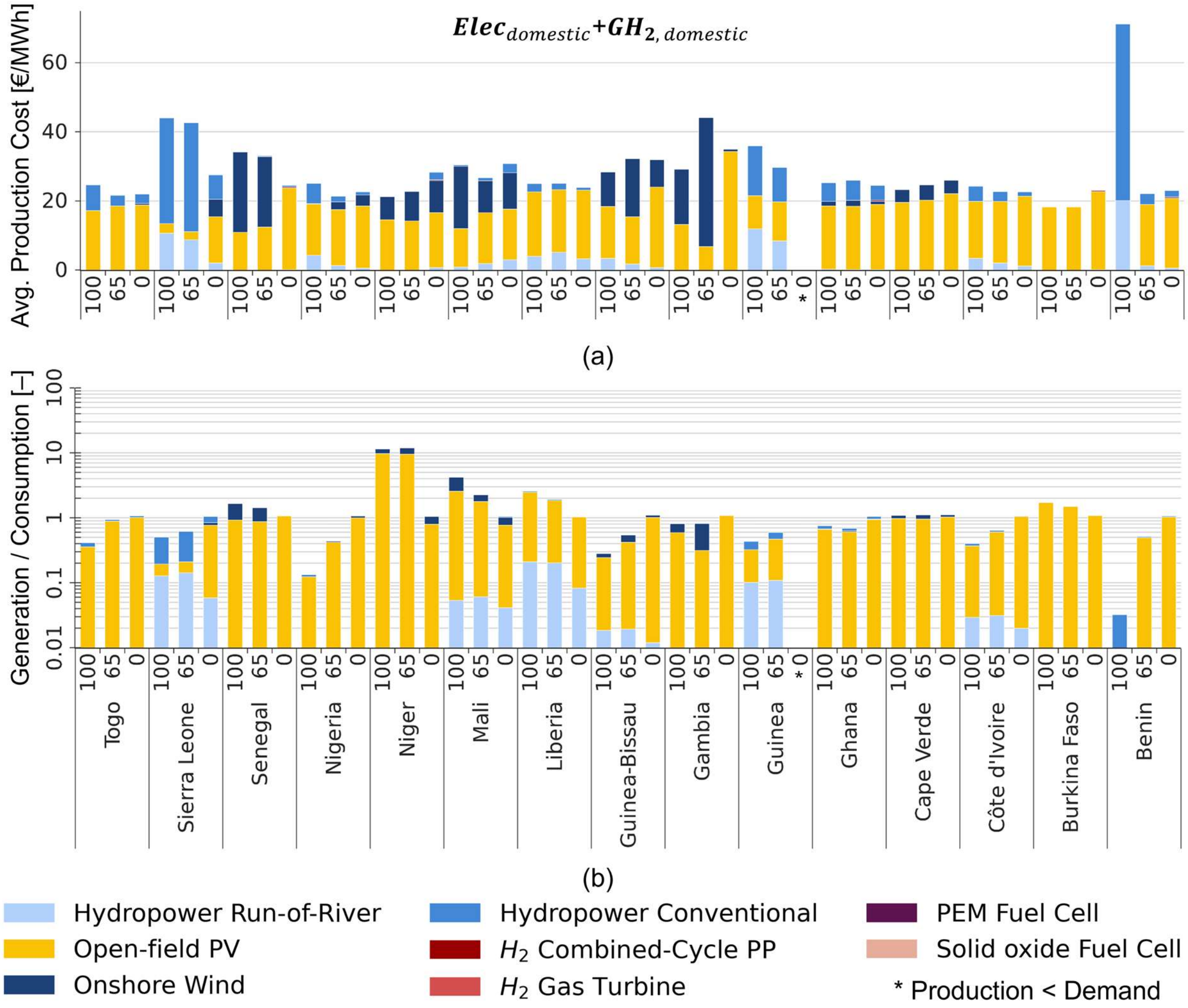

**Figure S6.** Scenario with domestic electricity and hydrogen demand: per-country weighted-average electricity production costs (a) and electricity generation-to-consumption ratios (b) at 0%, 65% (80% of the cooperation benefit), and 100% cross-border transmission.

## *Note S1. Total system costs across all demand scenarios*

Figures S7 and S8 show total system costs as a function of cross-border transmission for the six scenarios not shown in Figure 1 of the main text, in absolute terms and per unit of energy, and Table S3 summarizes the cooperation benefit for all seven scenarios. In every scenario, most of the benefit is realized at moderate transmission levels (approximately 55–70% of the cost-optimal cross-border capacity). The benefit is largest in scenarios that include domestic electricity demand (5.0 bn EUR/a in the electricity-only scenario and 10.7 bn EUR/a when hydrogen exports are added) and small in the hydrogen-only scenarios (0.25–2.9 bn EUR/a), whose costs are dominated by electrolysis, hydrogen storage, and liquefaction, which cross-border transmission hardly reduces.

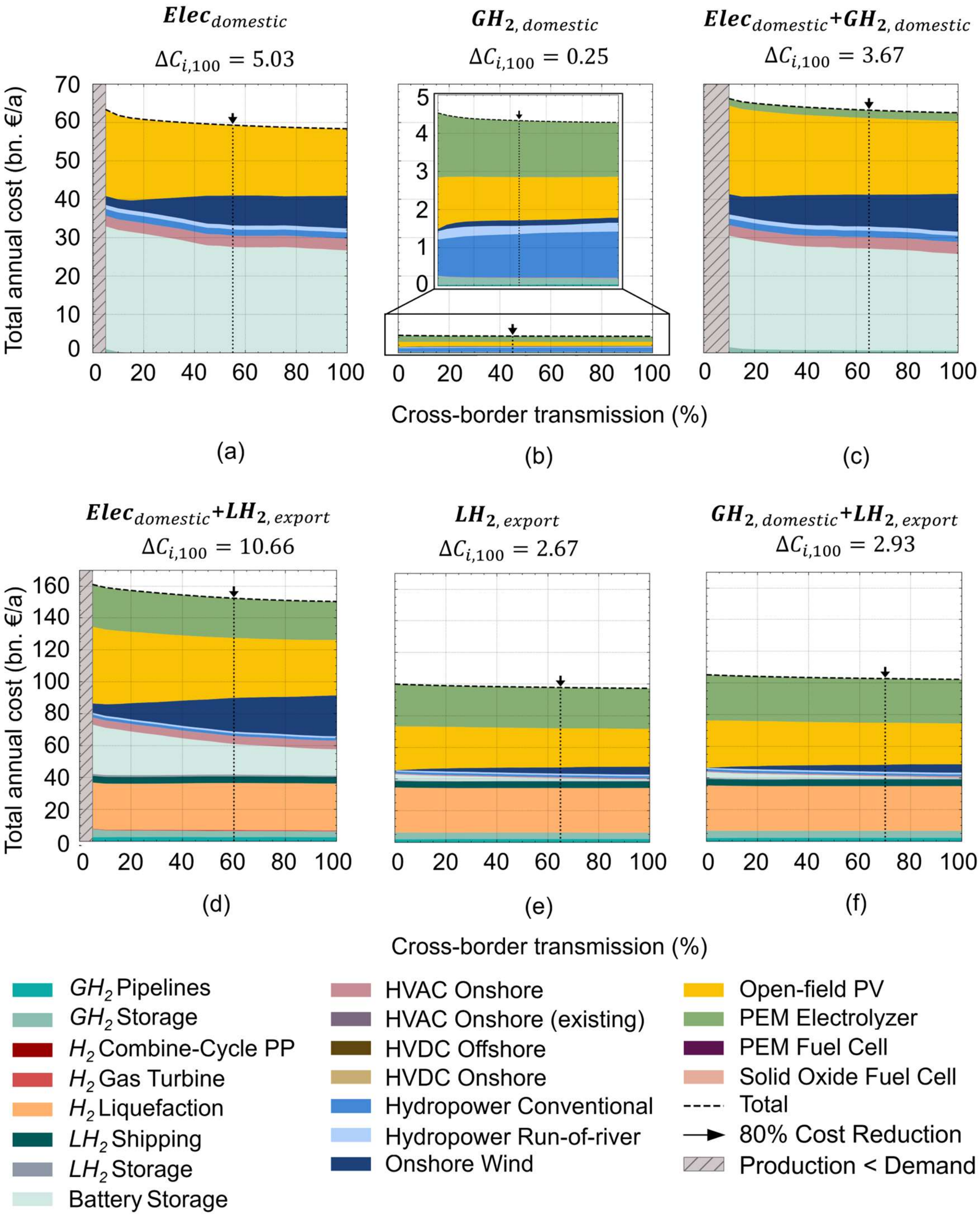

*Figure S7. Optimized total annual system costs (bn EUR/a) as a function of the permissible cross-border transmission capacity for (a) $Elec_{domestic}$ (electricity-only), (b) $GH_{2,domestic}$, (c) $Elec_{domestic}$ + $GH_{2,domestic}$, (d) $Elec_{domestic}$ + $LH_{2,export}$, (e) $LH_{2,export}$, and (f) $GH_{2,domestic}$ + $LH_{2,export}$.*

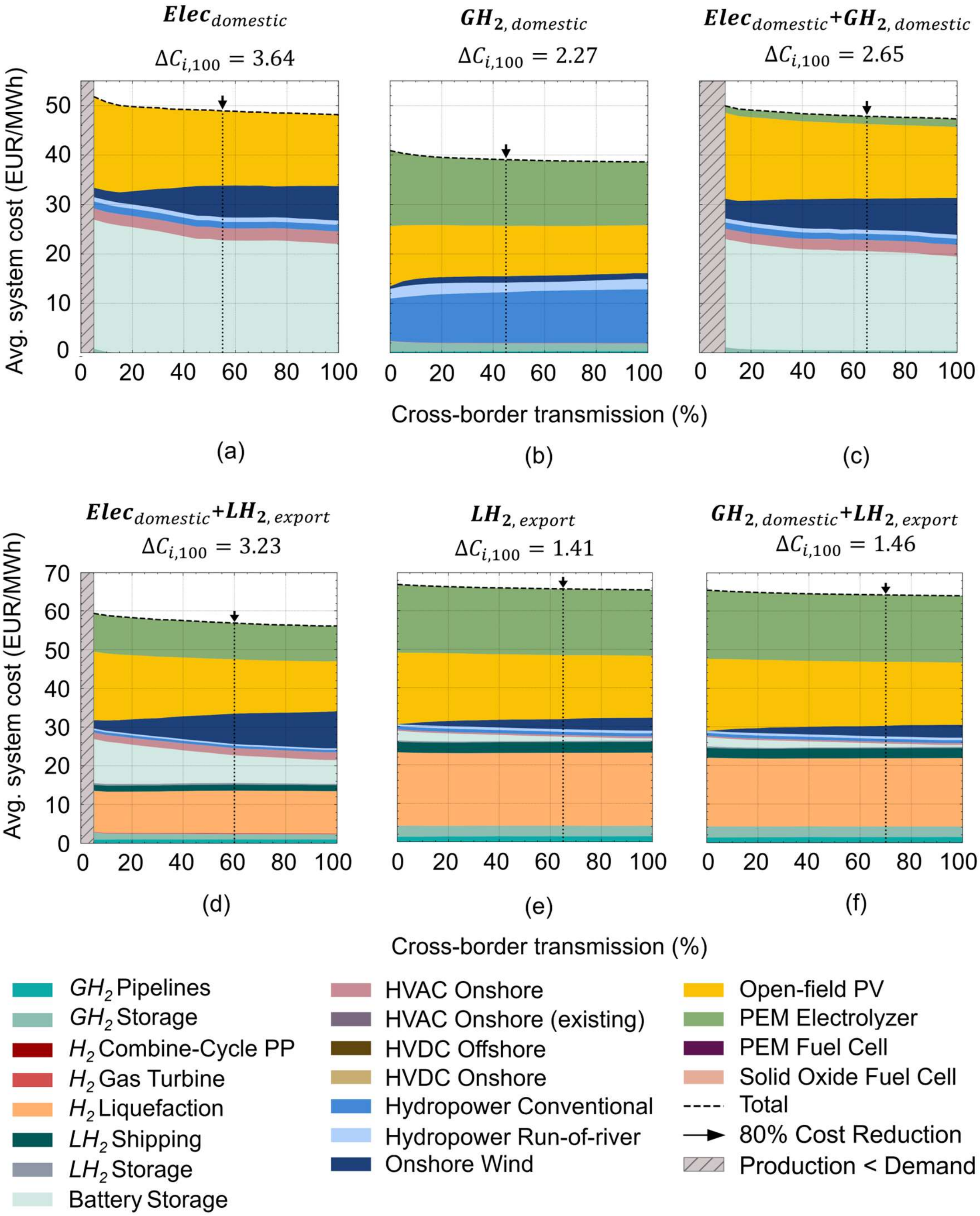

*Figure S8. Optimized total annual system costs per unit of energy produced (EUR/MWh) as a function of the permissible cross-border transmission capacity for (a) $Elec_{domestic}$ (electricity-only), (b) $GH_{2,domestic}$, (c) $Elec_{domestic}$ + $GH_{2,domestic}$, (d) $Elec_{domestic}$ + $LH_{2,export}$, (e) $LH_{2,export}$, and (f) $GH_{2,domestic}$ + $LH_{2,export}$.*

### Table S3. Summary of cost outcomes across all seven scenarios

| Scenario | Cost at lowest feasible transmission (bn EUR/a) | Cost at 100% transmission (bn EUR/a) | Absolute reduction (bn EUR/a) | Approx. 80%-benefit threshold |
| --- | --- | --- | --- | --- |
| $Elec_{domestic}$ (electricity-only) | 63.4 (5%) | 58.3 | 5.0 | ~55% |
| $GH_{2,domestic}$ | 4.53 (0%) | 4.28 | 0.25 | n/a (flat curve) |
| $Elec_{domestic}$ + $GH_{2,domestic}$ | 66.0 (10%) | 62.4 | 3.6 | ~65% |
| $LH_{2,export}$ | 99.9 (0%) | 97.2 | 2.7 | ~65% |
| $Elec_{domestic}$ + $LH_{2,export}$ | 161.2 (5%) | 150.5 | 10.7 | ~60% |
| $GH_{2,domestic}$ + $LH_{2,export}$ | 105.1 (0%) | 102.2 | 2.9 | ~70% |
| $Elec_{domestic}$ + $GH_{2,domestic}$ + $LH_{2,export}$ (reference) | 164.8 (10%) | 155.7 | 9.1 | ~65% |

Values in parentheses give the most constrained feasible cross-border transmission level, which differs between scenarios. The 80%-benefit threshold is the cross-border transmission level at which 80% of the cooperation benefit is realized.

# Note S2. Capacity constraint and energy flow-based cost compensation

This note gives the per-country results of the two approaches discussed in the main text (section “Cost sharing, not grid expansion alone, determines whether cooperation is financeable”); both methods are described in the Methods section of the main text. Results are shown for the electricity-only scenario and the reference scenario. The scenario with added domestic hydrogen demand shows the same patterns as the electricity-only scenario and is summarized in one paragraph per approach.

## *Note S2.1. Capacity-constrained configuration*

This configuration caps each country's installable generation capacity at its level at 0% cross-border transmission, while transmission, storage, and other flexibility options remain unconstrained (see Methods). We first show its effect in the electricity-only scenario and then in the reference scenario, comparing the isolated (0%), unconstrained (100_U), and capacity-constrained (100_C) cases.

### Electricity-only scenario

Under unconstrained cooperation, countries that expand generation for export record higher average production costs, because the export-serving assets are attributed to them (Figure S9). In the electricity-only scenario, Senegal's generation-to-consumption ratio rises to nearly 2 and its average production cost from about 25 to 38 EUR/MWh, and Mali's ratio rises to about 5. Capping generation capacity at the isolated-case level keeps these ratios close to unity and average production costs near their isolated-case values, whereas Niger and Burkina Faso lose part of the cost reductions they gained from export-driven deployment of low-cost renewables.

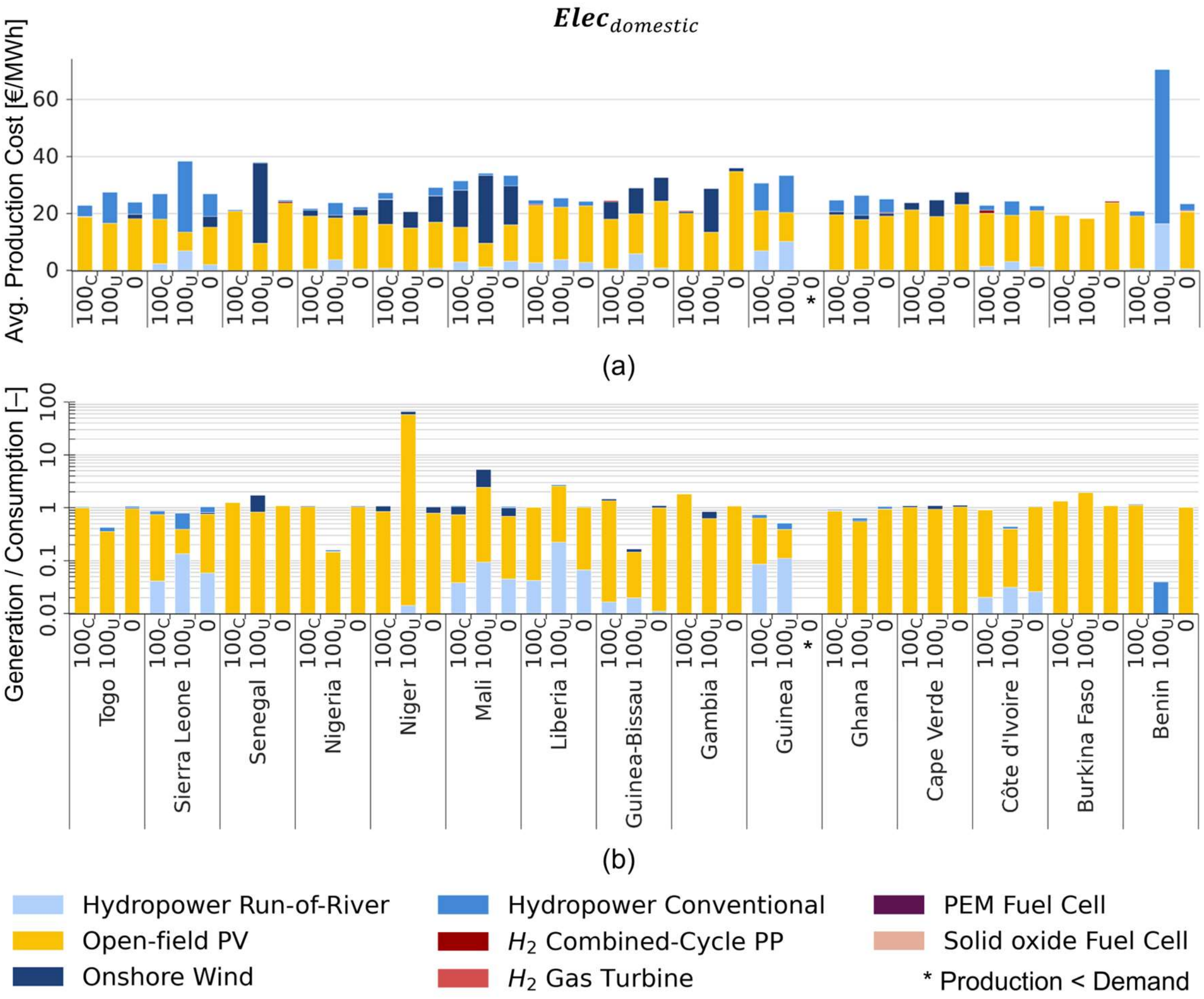

*Figure S9. Electricity-only scenario: per-country weighted-average electricity production costs (EUR/MWh) and electricity generation-to-consumption ratios for the isolated (0%), unconstrained cooperation (100_U), and capacity-constrained cooperation (100_C) cases.*

The constraint raises regional system costs from about 58 bn EUR/a under unconstrained cooperation to about 61 bn EUR/a, compared with 63.4 bn EUR/a at the most constrained feasible transmission level, so that the cooperation benefit falls from about 5 to about 2 bn EUR/a. Per-country investment returns to levels close to the isolated case, without the investment peaks in Mali and Niger (Figure S10). Onshore wind investment falls by about 6.4 bn EUR/a and is replaced mainly by open-field PV (+5.1 bn EUR/a) and battery storage (+4.5 bn EUR/a), largely in previously import-dependent countries such as Benin, Togo, and Sierra Leone (Figure S11).

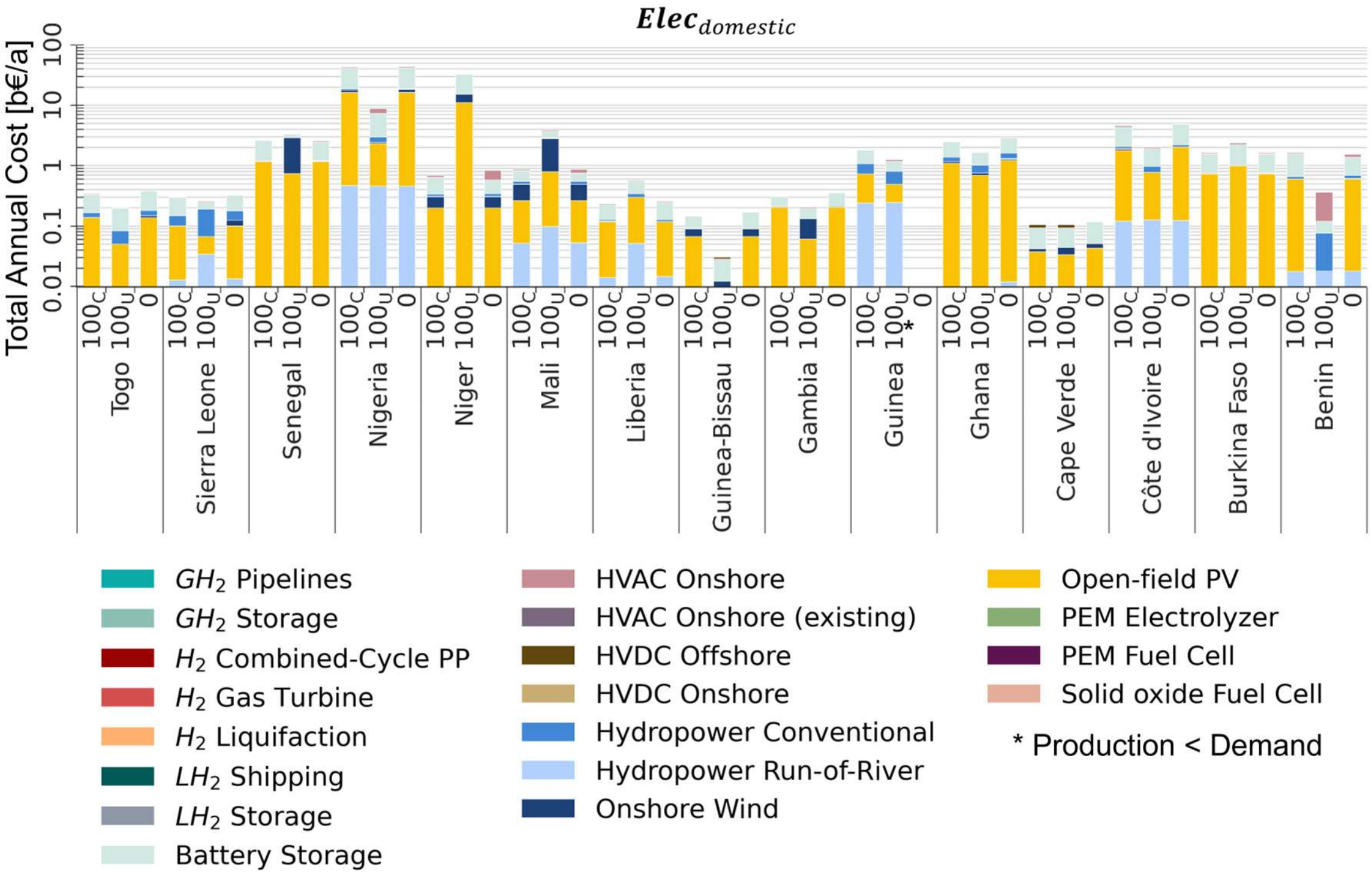

*Figure S10. Electricity-only scenario: total annual infrastructure investment costs per country (bn EUR/a) for the isolated (0%), unconstrained cooperation (100_U), and capacity-constrained cooperation (100_C) cases, broken down by system component.*

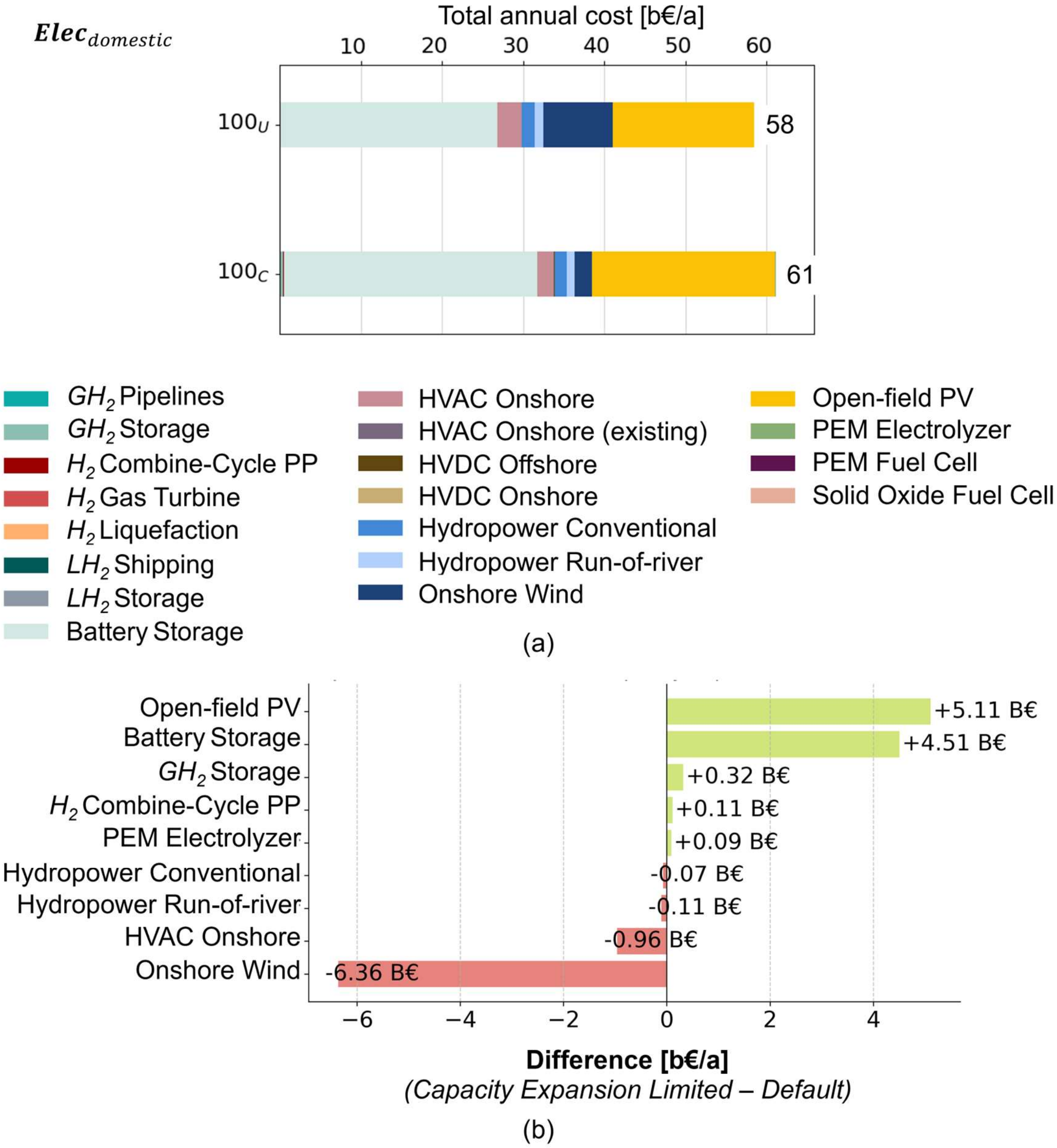

*Figure S11. Electricity-only scenario: total annual regional system costs (bn EUR/a) and technology-level cost shifts comparing unconstrained cooperation (100_U) and capacity-constrained cooperation (100_C).*

In the scenario with added domestic hydrogen demand, the constraint has the same effects: regional costs rise from about 62 to 65 bn EUR/a, and onshore wind investment falls by about 6.3 bn EUR/a, again replaced mainly by open-field PV and battery storage.

## Reference scenario

In the reference scenario, energy leaves the region as hydrogen, so electricity generated for export is consumed domestically by electrolyzers, and generation-to-consumption ratios understate how export-oriented a country is (Figure S12). Senegal, which supplies about 41% of the hydrogen exports, keeps a ratio close to unity and an almost unchanged average production cost, because its export-driven expansion consists mainly of low-cost PV. The largest increase occurs in Mali, from about 28 to 30 EUR/MWh, driven by export-oriented onshore wind; the capacity constraint again keeps average production costs at or below their isolated-case values.

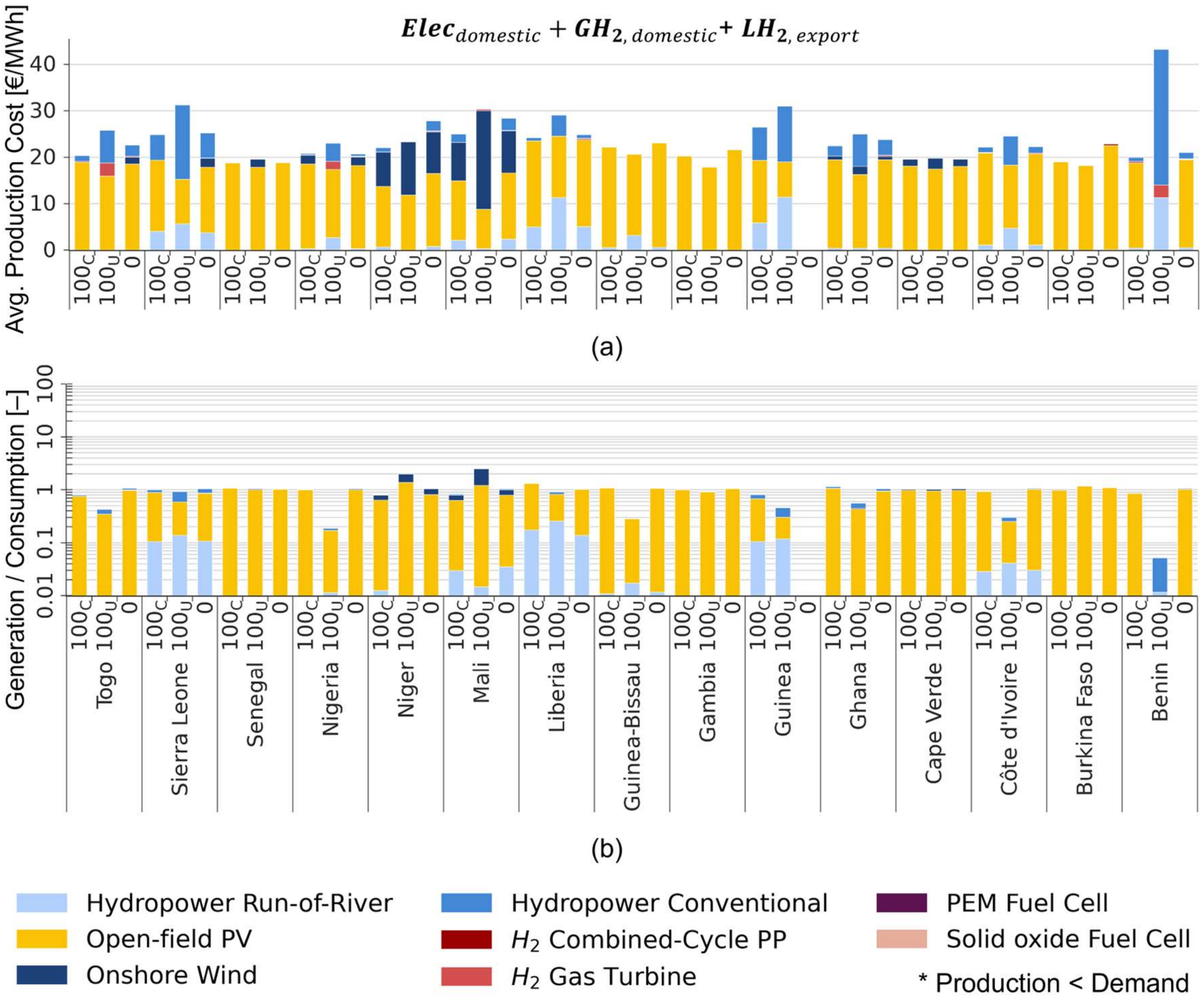

*Figure S12. Reference scenario: per-country weighted-average electricity production costs (EUR/MWh) and electricity generation-to-consumption ratios for the isolated (0%), unconstrained cooperation (100_U), and capacity-constrained cooperation (100_C) cases.*

The constraint raises regional costs from 156 to 162 bn EUR/a, about twice the increase in the two domestic scenarios (Figure S13). Onshore wind investment falls by about 21.9 bn EUR/a and is replaced by open-field PV (+14.8 bn EUR/a) and battery storage (+15.8 bn EUR/a), and electrolyzer investment rises by about 1.9 bn EUR/a as hydrogen production moves from the wind-rich hubs to PV-based production in countries such as Nigeria and Burkina Faso (Figure S14). Under unconstrained cooperation, Niger's investment is dominated by PV, onshore wind, and PEM electrolyzers, whereas Senegal, which hosts the Port of Dakar, additionally carries $H_2$ liquefaction and $LH_2$ shipping; under the constraint, both revert toward their isolated-case levels.

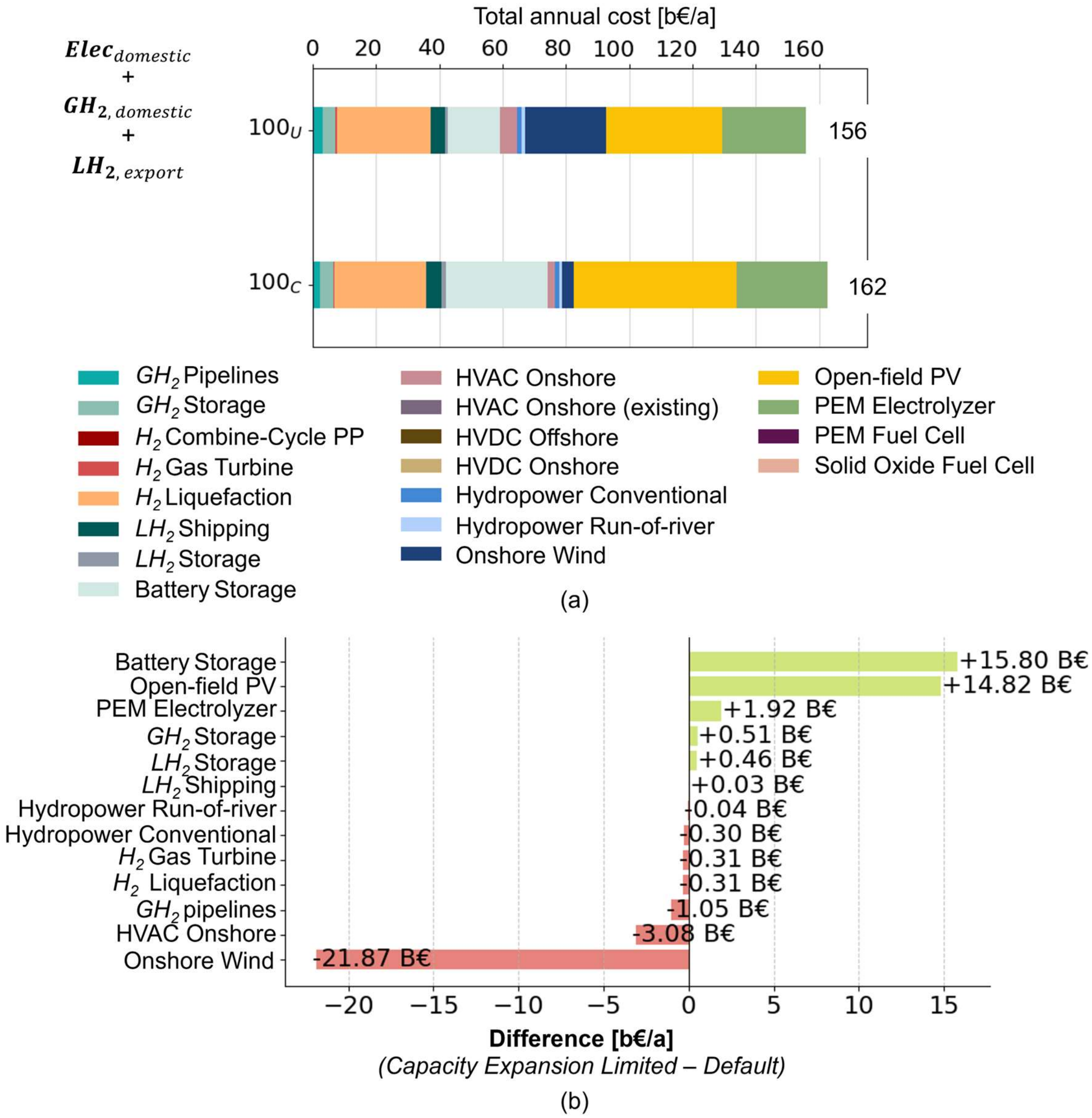

*Figure S13. Reference scenario: total annual regional system costs (bn EUR/a) and technology-level cost shifts comparing unconstrained cooperation (100_U) and capacity-constrained cooperation (100_C).*

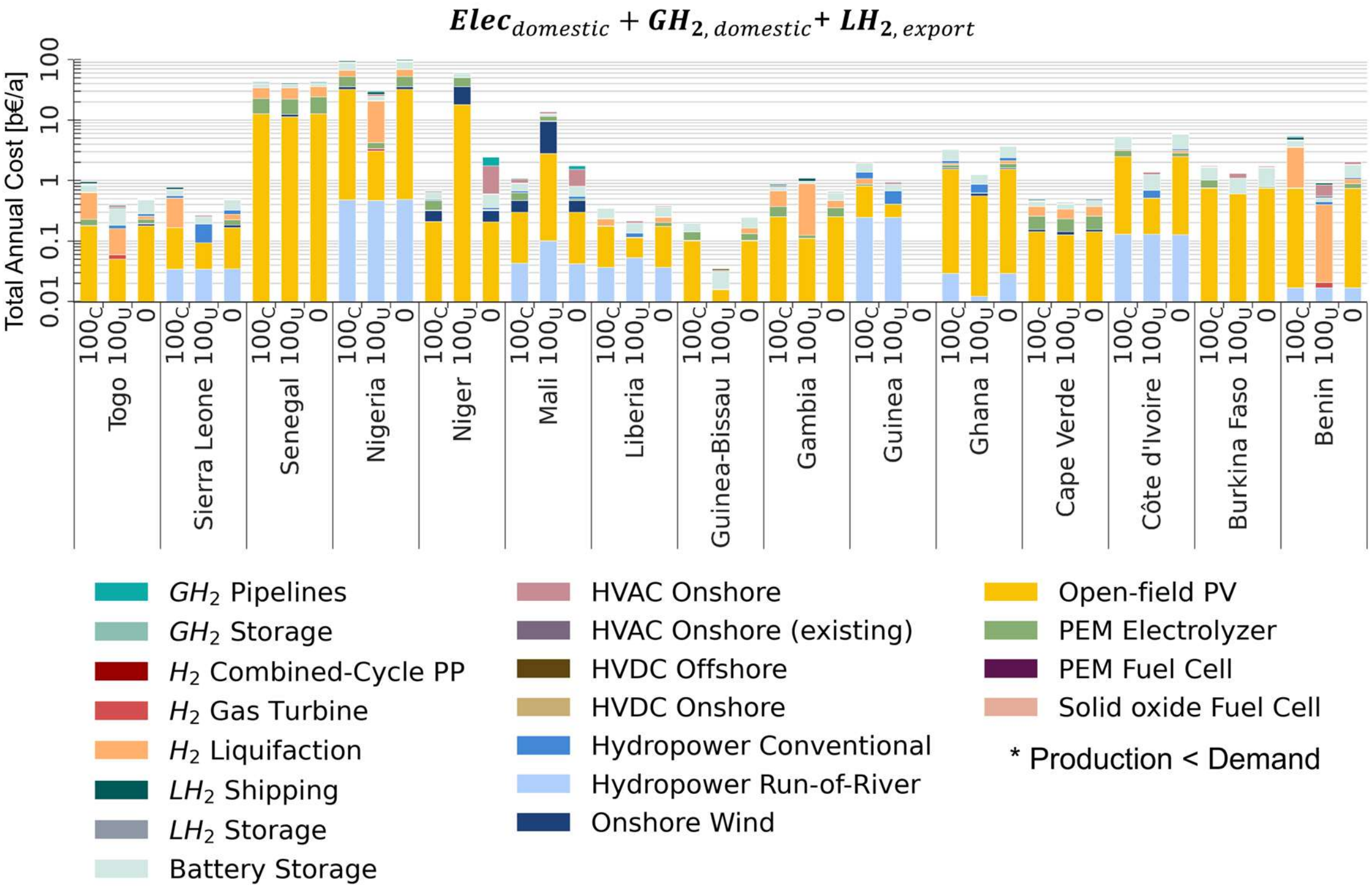

*Figure S14. Reference scenario: total annual infrastructure investment costs per country (bn EUR/a) for the isolated (0%), unconstrained cooperation (100_U), and capacity-constrained cooperation (100_C) cases, broken down by system component.*

## *Note S2.2. Energy flow-based cost compensation*

This section shows the gross cross-border flows on which the energy flow-based cost compensation is based and the resulting per-country costs, first for the electricity-only scenario at 55% and then for the reference scenario at 65% cross-border transmission.

### Electricity-only scenario

Figure S15 shows the gross directed cross-border flows on which the compensation is based, at 55% cross-border transmission. Exchange is dominated by Niger's supply to Nigeria (about 359 TWh/a) and Benin (about 54 TWh/a), followed by Mali's exports to Burkina Faso (about 19 TWh/a). Transit countries such as Benin both receive and forward energy, which is why the allocation uses gross rather than net flows.

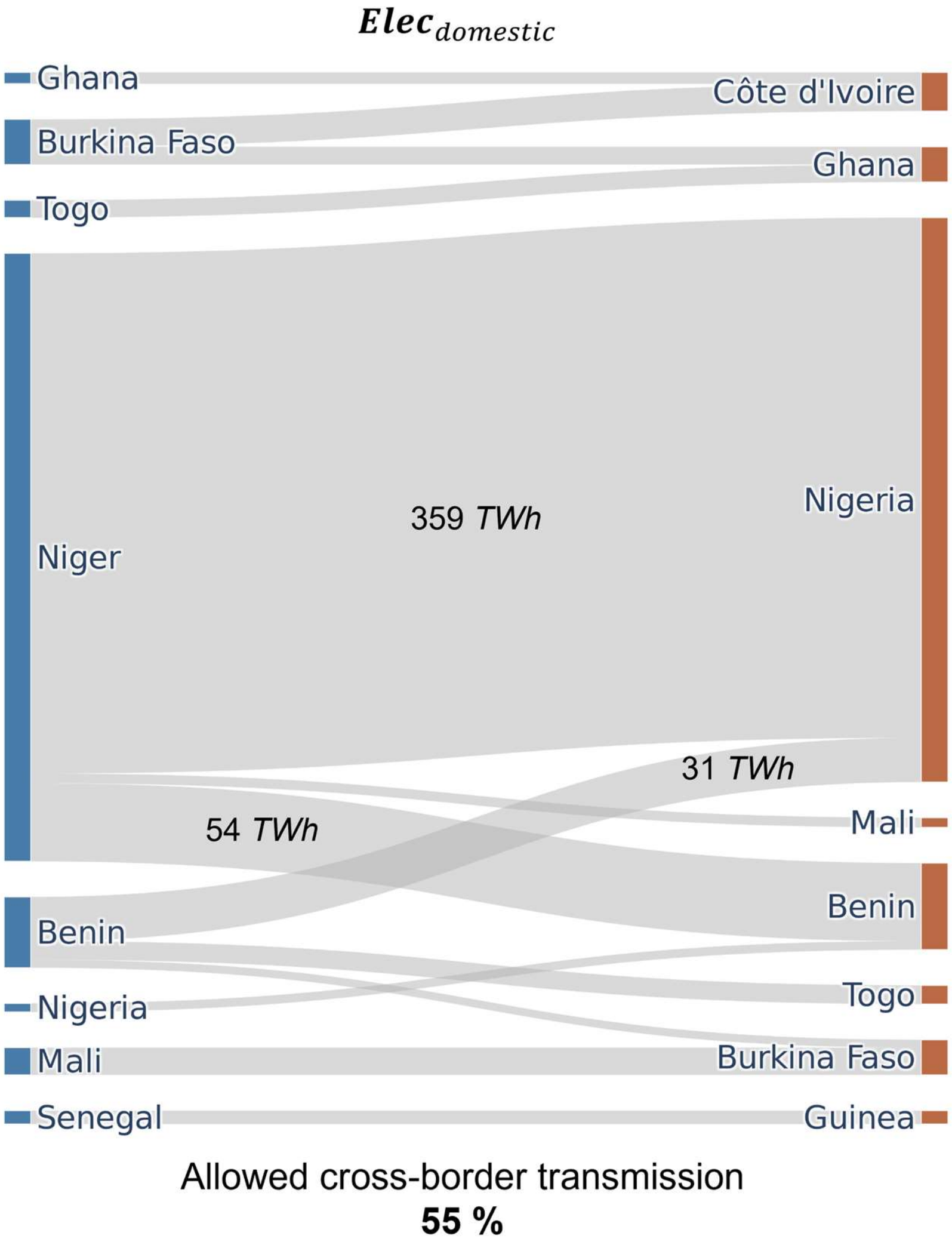

*Figure S15. Electricity-only scenario: simplified Sankey diagram of gross directed cross-border energy exchange in Western Africa at 55% cross-border transmission. Flows combine electricity and hydrogen transfers converted to electricity equivalents (TWh/a). Only flows exceeding 4.5 TWh/a are shown, retaining at least 97% of total exchange.*

After compensation, every country with a feasible stand-alone baseline ends up below its isolated cost (Figure S16), while total regional cost is unchanged at 59.1 bn EUR/a. Niger's location-based cost of 21.8 bn EUR/a falls to an adjusted 0.5 bn EUR/a and Mali's from 1.7 to 0.8 bn EUR/a; Nigeria's rises from 22.2 to 40.9 bn EUR/a but remains 3.3 bn EUR/a below its stand-alone cost of 44.2 bn EUR/a. Per unit of domestic demand, the largest reductions occur in Senegal (about 25%, to about 43 EUR/MWh), Niger, Guinea-Bissau, and The Gambia (Figure S17).

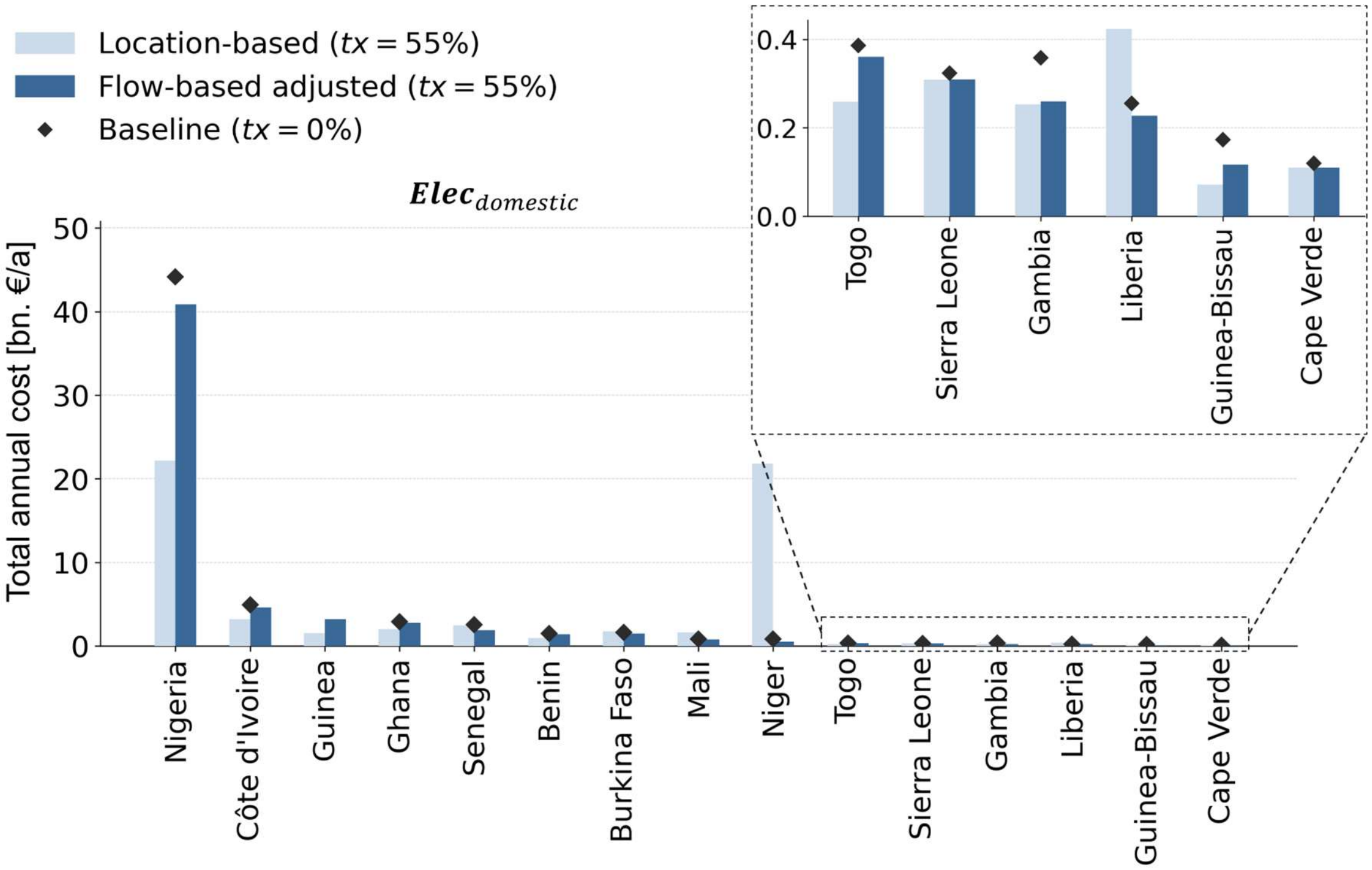

*Figure S16. Electricity-only scenario: total annual system costs per country (bn EUR/a) at 55% cross-border transmission, comparing location-based costs and energy flow-based adjusted costs. The no-cooperation baseline (0% transmission) serves as the individual rationality threshold.*

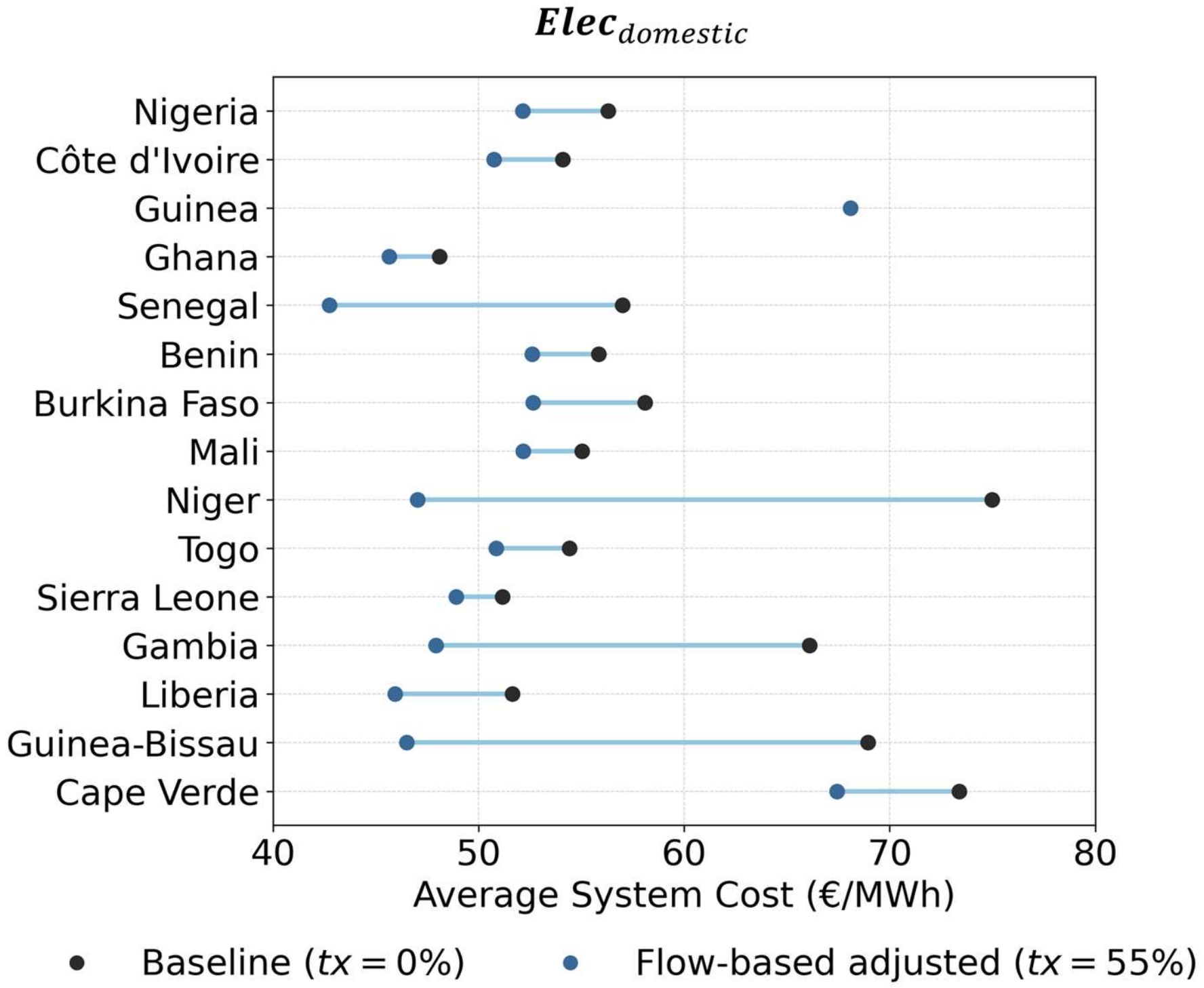

*Figure S17. Electricity-only scenario: per-unit cost of meeting domestic electricity demand (EUR/MWh) per country at 55% cross-border transmission, comparing the no-cooperation baseline and the energy flow-based*

*adjusted cost. Guinea (GIN) is shown without a baseline due to system infeasibility (production < demand) at zero transmission.*

In the scenario with added domestic hydrogen demand (65% cross-border transmission), the results are similar: Niger's cost falls from 27.4 to 0.5 bn EUR/a, Nigeria's rises from 19.6 to 43.9 bn EUR/a and remains 3.1 bn EUR/a below its stand-alone cost, and the regional average cost of serving domestic demand falls from 54.2 to 49.7 EUR/MWh (from 55.9 to 51.2 EUR/MWh in the electricity-only scenario).

## Reference scenario

In the reference scenario, hydrogen exports to Europe continue at 0% cross-border transmission and are supplied almost entirely by Nigeria (about 709 TWh/a) and Senegal (about 524 TWh/a) (Figure S18). At 65% cross-border transmission, Niger becomes the dominant upstream supplier, sending about 928 TWh/a to Nigeria and 71 TWh/a to Benin, while Nigeria and Senegal remain the hubs that liquefy hydrogen and ship it to Europe.

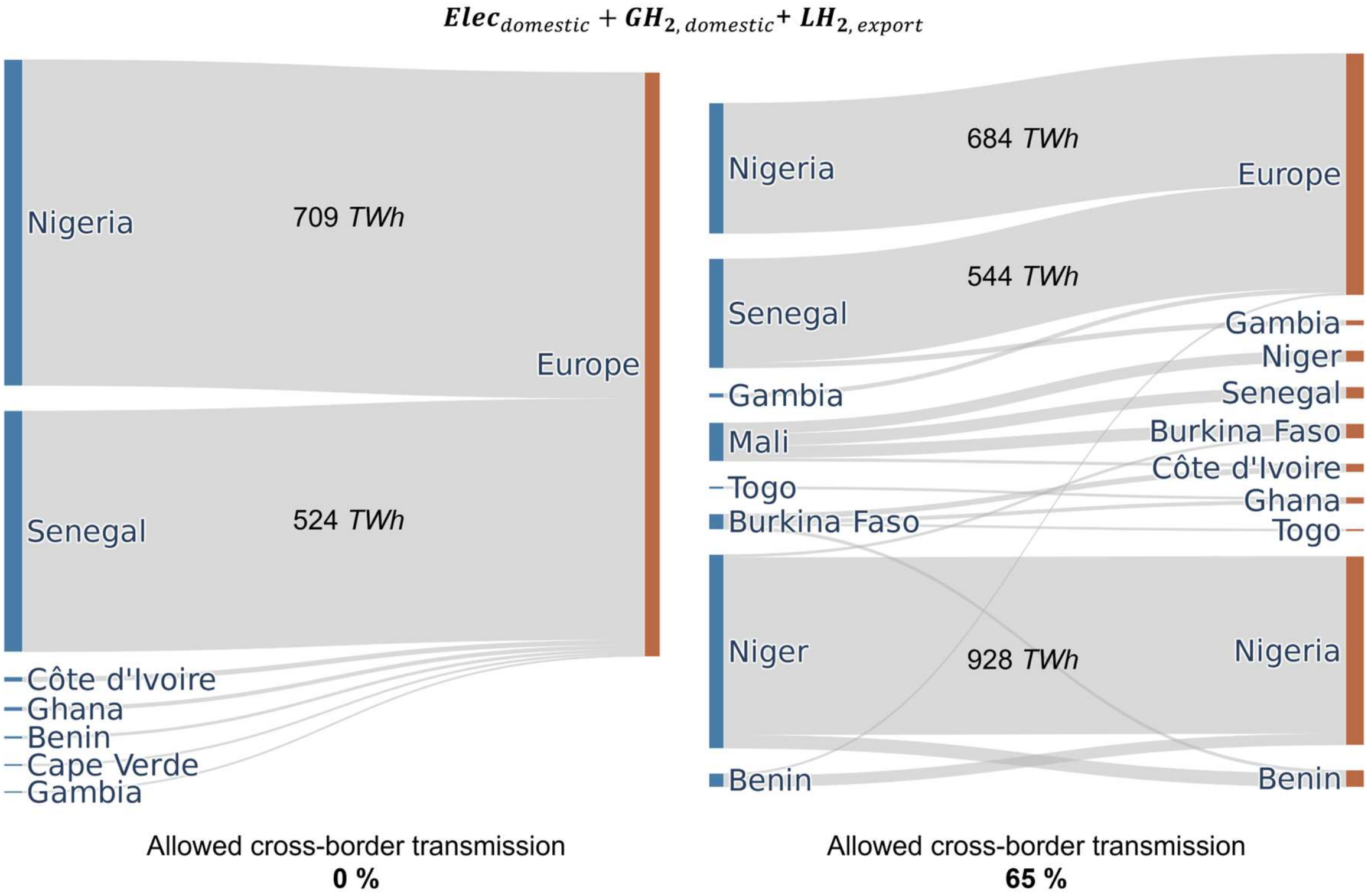

*Figure S18. Reference scenario: simplified Sankey diagrams of gross directed cross-border energy exchange in Western Africa at 0% (left) and 65% (right) cross-border transmission. Flows combine electricity and hydrogen transfers converted to electricity equivalents (TWh/a).*

Per unit of domestic demand, compensation lowers costs relative to isolation in every country with a feasible baseline (Figure 6a of the main text), most in Niger (from 71.6 to 42.3 EUR/MWh, −41%), Burkina Faso (−21%), Côte d'Ivoire (−14%), and Mali (−13%), and less in Senegal (−8%) and Nigeria (−7%). In absolute terms (Figure S19), Niger's location-based cost of 41.7 bn EUR/a at 65% cross-border transmission falls to 0.5 bn EUR/a, Senegal's from 42.5 to 2.5 bn EUR/a, and Mali's from 10.3 to 0.8 bn EUR/a. Nigeria pays for its imports from Niger but is itself compensated by European importers for its export infrastructure, so its adjusted cost falls from 52.3 to 43.9 bn EUR/a, 3.1 bn EUR/a below its stand-alone cost.

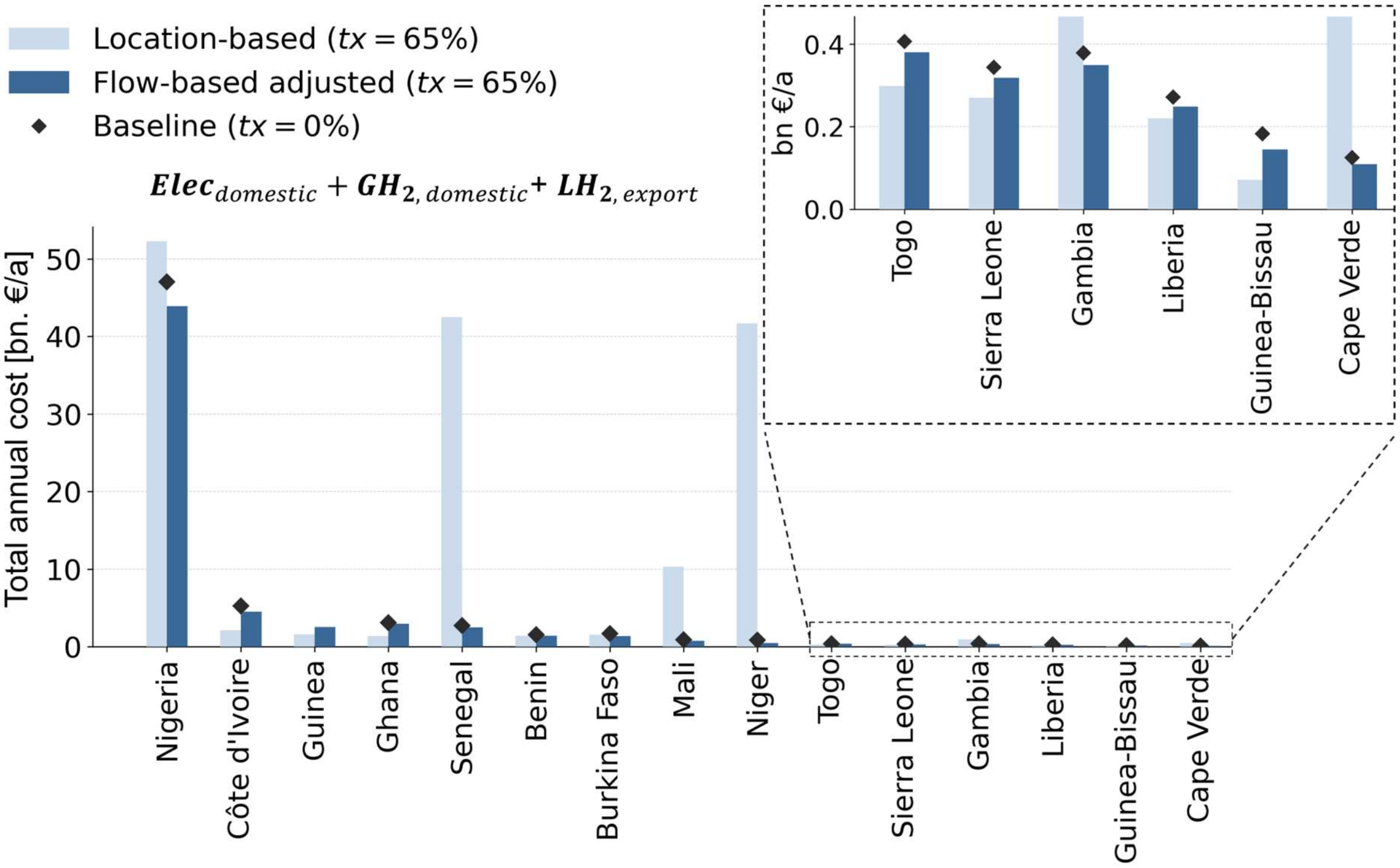

**Figure S19.** Reference scenario: total annual system costs per country (bn EUR/a) at 65% cross-border transmission, comparing location-based costs and energy flow-based adjusted costs, with the no-cooperation baseline (0%) as the individual rationality threshold. The inset enlarges the six countries with the smallest costs.

Figure 6b of the main text shows the per-unit cost of hydrogen delivered to the Hamburg import port, obtained by assigning the European import node its flow-based share of regional costs plus the dedicated export infrastructure; it is a post-processing estimate rather than an endogenous model output. The cost falls from about 112 EUR/MWh (3.75 EUR/kg) at 0% to about 107 EUR/MWh (3.55 EUR/kg) at 65% cross-border transmission, entirely through the upstream component (73 to 67 EUR/MWh), while liquefaction (about 33 EUR/MWh) and storage and shipping (about 6 EUR/MWh) remain unchanged; for 893 TWh/a (26.8 Mt/a) of delivered hydrogen, this corresponds to about 4.5 bn EUR/a. Port charges and regasification are not included, so the shipping cost is optimistic.

# Techno-economic parameters

This note lists the techno-economic parameters used in the energy system model for generation, conversion, storage, and transmission technologies, including conversion efficiencies, cost assumptions, and system performance characteristics (Tables S4–S9).

## Table S4. Techno-economic assumptions: renewable generation components

| Parameter | Onshore wind* | Open-field PV | Hydropower (conventional) | Hydropower (run-of-river) |
|---|---|---|---|---|
| Investment [€/kWe] | 1000 | 320 | 1700.0 | 1000.0 |
| Fix O&M [€/kWe] | 25 | 5.44 | 42.5 | 25.0 |
| Fix O&M [% of CAPEX] | 2.5 | 1.7 | 2.5 | 2.5 |
| Variable O&M [€/MWh] | – | – | 5.0 | 5.0 |
| Economic lifetime [years] | 20 | 20 | 40.0 | 40.0 |

*Onshore wind, open-field PV, and hydropower cost and performance assumptions are sourced from Caglayan et al. (2021), Ryberg et al. (2019), and the IRENA report “Renewable Power Generation Costs in 2020” (IRENA, 2021).

## Table S5. Techno-economic assumptions: conversion components

| Parameter | PEM electrolyzer | H2 GT | H2 CCPP | PEMFC | SOFC | H2 liquefaction |
|---|---|---|---|---|---|---|
| Investment [€/kWe] | 350 | 504.0 | 760.0 | 1210 | 1000 | 1500 |
| Fix O&M [€/kWe] | 10.5 | 5.04 | 10.64 | 8 | 60 | 120 |
| Fix O&M [% of CAPEX] | 3.0 | 1.0 | 1.4 | 0.66 | 6.0 | 8.0 |
| Variable O&M [€/MWh] | – | 7 | 2 | – | – | – |
| Efficiency [%] | 70 | 40 | 63 | 51 | 70 | 98 |
| Economic lifetime [years] | 10 | 20 | 20 | 10 | 20 | 20 |

Conversion technology parameters are sourced from Groß et al. (2023), Reuß et al. (2017), and Welder et al. (2022). Input data for the modeled conversion components are location-independent, meaning all regions are assumed to experience the same investment costs and efficiencies.

## Table S6. Techno-economic assumptions: storage components

| Parameter | Li-ion battery storage | GH2 storage | LH2 storage |
|---|---|---|---|
| Investment [€/kWh] | 131.0 | 18.0 | 0.75 |
| Roundtrip efficiency* | 0.95 · 0.95 | 1.0 · 1.0 | 1.0 · 1.0 |
| Lifetime [years] | 15 | 40 | 20 |
| Self-discharge [%/day] | 0.1 | – | 0.03 |
| Fixed O&M [% of CAPEX] | 2.5 | 2.0 | 2.0 |
| Variable O&M [€/kWh] | – | 0.1 | – |

*The roundtrip storage efficiency consists of charging and discharging efficiencies η1·η2. Li-ion batteries provide high roundtrip efficiency but a comparatively limited lifetime; GH2 storage offers a lower investment cost and longer lifetime, at the expense of round-trip losses incurred when re-electrifying hydrogen; LH2 storage has the lowest investment cost among the three and full roundtrip efficiency in the storage phase itself, but is subject to boil-off losses (reflected in its self-discharge rate) and incurs conversion losses when

reconverting hydrogen to electricity. Storage technology parameters are sourced from Caglayan et al. (2021), Groß et al. (2023), and Reuß et al. (2017).

## Table S7. Techno-economic assumptions: electricity and gaseous hydrogen transmission

| Parameter | HVAC onshore | HVDC onshore | HVDC offshore | GH2 pipelines |
| --- | --- | --- | --- | --- |
| Investment [€/MWkm] | 400 | 1000 | 2000 | 185 |
| Fix O&M [% of CAPEX] | 2.0 | 1.5 | 1.5 | 5.41 |
| Fix O&M [€/kWkm] | 8.0 | 15.0 | 30.0 | 1.00 |
| Variable O&M [€/kWh] | 0.018 | 0.025 | 0.05 | – |
| Economic lifetime [years] | 40 | 40 | 40 | 40 |

Electricity transmission is modeled using high-voltage alternating current (HVAC) and high-voltage direct current (HVDC) lines, both onshore and offshore; gaseous hydrogen (GH2) is transmitted via pipelines. The electricity grid topology is reconstructed from raw OpenStreetMap (OSM) data, since no comprehensive dataset of existing cross-border transmission capacities between sub-national (GADM Level 1) regions in Africa was available at the time of writing.

## Table S8. Techno-economic assumptions: liquid hydrogen (LH2) shipping

| Parameter | Value | Unit |
| --- | --- | --- |
| Ship capacity | 160,000 | $m^3$ |
| Total investment | 238.72 | million EUR |
| Maintenance | 4.0 | % |
| Boil-off rate | 0.2 | % |
| Ship fuel | H2 | – |
| Ship fuel consumption | 35 | t H2/day |
| WACC | 8.0 | % |
| Lifetime | 20 | years |
| Investment (per volume-distance) | 42,288 | €/GWkm |
| Fix O&M | 846 | €/GWkm |
| Variable O&M | 1,059 | €/GWh |

## Table S9. Shipping distances for liquid hydrogen export from Western Africa

| Origin port | Destination | Distance [nm] | Distance [km] |
| --- | --- | --- | --- |
| Port of Abidjan | Port of Hamburg | 4132 | 7652 |
| Port of Monrovia | Port of Hamburg | 3667 | 6790 |
| Port of Apapa | Port of Hamburg | 4599 | 8517 |
| Port of Cotonou | Port of Hamburg | 4526 | 8381 |
| Port of Praia | Port of Hamburg | 2964 | 5489 |
| Port of Tema | Port of Hamburg | 4380 | 8111 |
| Port of Banjul | Port of Hamburg | 2982 | 5523 |
| Port of Conakry | Port of Hamburg | 3350 | 6204 |
| Port of Freetown | Port of Hamburg | 3393 | 6285 |
| Port of Dakar | Port of Hamburg | 2886 | 5344 |
| Port of Lomé | Port of Hamburg | 4464 | 8267 |
| Port of Bissau | Port of Hamburg | 3611 | 6688 |

Shipping distances are used to compute liquid hydrogen (LH2) transport costs to the reference European import hub (Port of Hamburg) for each Western African export port considered in the model.

## ***Supplemental references***

S1. Caglayan, D. G., Heinrichs, H. U., Robinius, M. & Stolten, D. Robust design of a future 100% renewable European energy supply system with hydrogen infrastructure. Int. J. Hydrogen Energy 46, 29376–29390 (2021).

S2. Groß, T. M., Kukla, P. & Stolten, D. Multiregionales Energiesystemmodell mit Fokus auf Infrastrukturen. (Forschungszentrum Jülich GmbH, Zentralbibliothek, Verlag, 2023).

S3. IRENA. Renewable Power Generation Costs in 2020. (International Renewable Energy Agency, Abu Dhabi, 2021).

S4. Reuß, M. et al. Seasonal storage and alternative carriers: A flexible hydrogen supply chain model. Appl. Energy 200, 290–302 (2017).

S5. Ryberg, D. S. et al. The future of European onshore wind energy potential: Detailed distribution and simulation of advanced turbine designs. Energy 182, 1222–1238 (2019).

S6. Welder, L., Stolten, D. & Görner, K. Optimizing Cross-Linked Infrastructure for Future Energy Systems. (2022).